\documentclass[11pt]{article}
\usepackage[margin=1in]{geometry}
\usepackage[T1]{fontenc}
\usepackage{amsmath,amssymb,amsthm,mathtools}
\usepackage{newtxtext,newtxmath}
\usepackage{microtype}
\usepackage{xspace}

\usepackage{enumitem}
\setlist[enumerate]{nosep, topsep=1ex}
\setlist[itemize]{nosep, topsep=1ex}
\setlist[description]{nosep}

\usepackage{hyperref}
\usepackage[nameinlink,capitalise]{cleveref}
\definecolor{darkblue}{rgb}{0.0,0.0,0.45}
\hypersetup{
    colorlinks=true,
    citecolor=darkblue,
    linkcolor=darkblue,
    urlcolor=darkblue,
    linktoc=page
}

\newtheorem{theorem}{Theorem}[section]
\newtheorem{lemma}[theorem]{Lemma}
\newtheorem{proposition}[theorem]{Proposition}
\newtheorem{corollary}[theorem]{Corollary}
\newtheorem{fact}[theorem]{Fact}
\newtheorem{claim}[theorem]{Claim}
\newtheorem{definition}[theorem]{Definition}

\crefname{fact}{Fact}{Facts}
\Crefname{fact}{Fact}{Facts}

\newcommand{\1}{\mathbf{1}}
\DeclarePairedDelimiter{\ceil}{\lceil}{\rceil}
\newcommand{\Var}{\operatorname{Var}}
\newcommand{\poly}{\operatorname{poly}}
\newcommand{\polylog}{\operatorname{polylog}}
\newcommand{\bE}{\mathbb{E}}
\newcommand{\bF}{\mathbb{F}}
\newcommand{\bR}{\mathbb{R}}
\newcommand{\bZ}{\mathbb{Z}}
\newcommand{\cA}{\mathcal{A}}
\newcommand{\cD}{\mathcal{D}}
\newcommand{\cE}{\mathcal{E}}
\newcommand{\cF}{\mathcal{F}}
\newcommand{\cG}{\mathcal{G}}
\newcommand{\cH}{\mathcal{H}}
\newcommand{\cJ}{\mathcal{J}}
\newcommand{\cL}{\mathcal{L}}
\newcommand{\cO}{\mathcal{O}}
\newcommand{\cP}{\mathcal{P}}
\newcommand{\cR}{\mathcal{R}}
\newcommand{\cS}{\mathcal{S}}
\newcommand{\cW}{\mathcal{W}}

\newcommand{\tcO}{\widetilde{\cO}}
\newcommand{\E}{\bE}
\newcommand{\eps}{\varepsilon}
\newcommand{\kap}{\kappa}
\newcommand{\lam}{\lambda}
\newcommand{\Sol}{\Omega}

\title{A Nearly Linear-Time FPRAS for Counting Knapsack}
\author{
    Ce Jin\thanks{University of California Berkeley.
        \textbf{\texttt{cejin@berkeley.edu}}.
        Supported by the Miller Research Fellowship at the Miller Institute for
        Basic Research in Science, UC Berkeley.}
    \and
    Jaewoo Park\thanks{University of California San Diego.
        \textbf{\texttt{pjaewoo@ucsd.edu}}.
        Supported by NSF HDR TRIPODS Phase II grant 2217058 (EnCORE Institute).}
    \and
    Barna Saha\thanks{University of California San Diego.
        \textbf{\texttt{bsaha@ucsd.edu}}.
        Supported by NSF HDR TRIPODS Phase II grant 2217058 (EnCORE Institute).}
}
\date{\vspace{-5ex}}

\begin{document}
\pagenumbering{roman}

\maketitle
\begin{abstract}
Given nonnegative integers $w_1, w_2, \ldots, w_n$ and $T$, the Counting Knapsack problem asks for the number of subsets $X \subseteq \{1, 2, \dots, n\}$ such that $\sum_{i \in X} w_i \le T$. We give a fully polynomial-time randomized approximation scheme (FPRAS) for this problem that runs in $\widetilde{\mathcal{O}}(n/\varepsilon^2)$ time, improving the previous $\widetilde{\mathcal{O}}(n^{3/2}/\varepsilon^2)$ bound of Feng and Jin (SODA 2025). Our algorithm refines Feng and Jin's algorithm by using exponential tilting, a common technique in numerical analysis, to reduce the precision required for the FFT computations.

\paragraph*{AI Disclosure.}
We prompted GPT Astra 6 to attack the main problem by combining the techniques
from Feng and Jin (SODA 2025) and Jin, Park, and Saha (SODA 2027).
With little human input, the model developed an algorithm that uses some
techniques along with other ideas.
We then verified and simplified the proposed algorithm, and extensively edited
the paper to improve readability.
The writing and editing process was assisted by Codex.
\end{abstract}

\thispagestyle{empty}
\clearpage

\tableofcontents
\thispagestyle{empty}
\clearpage

\pagenumbering{arabic}
\section{Introduction}
\label{sec:intro}
Given nonnegative integer weights $w_1,\ldots,w_n$ and a nonnegative integer
capacity $T$, define the family of \emph{feasible subsets} by
\begin{equation}
    \Sol := \{X \subseteq [n]\mbox{\footnotemark} : w(X) \le T\},
    \qquad \text{where } w(X) := \sum_{i \in X} w_i.
    \label{eq:feasible-subsets}
\end{equation}
\footnotetext{For each nonnegative integer $m$, we write
    $[m]:=\{1,\ldots,m\}$, with $[0]=\varnothing$.}
The \emph{counting knapsack problem} (\#Knapsack) asks for $|\Sol|$,
the number of feasible subsets.

Equivalently, \#Knapsack asks how many points of $\{0,1\}^n$ lie in the
halfspace $\sum_{i=1}^n w_i x_i \le T$. Halfspaces and their associated
linear threshold functions are fundamental objects in theoretical computer
science, including learning theory~\cite{KKMS08,OS11,DDFS14}, property
testing~\cite{MORS10}, pseudorandomness~\cite{DGJSV10,RS10}, and circuit
complexity~\cite{PS90,HG91,Sherstov09,KW16}.

A standard dynamic program solves \#Knapsack in \emph{pseudopolynomial} time
(polynomial in $n$ and $T$), but an exact algorithm running in time polynomial
in the input size is unlikely to exist, as \#Knapsack is well known to be
\#P-complete. Hence, a long line of work has studied \emph{fully polynomial-time
    randomized approximation schemes (FPRASes)} for \#Knapsack:
randomized algorithms that compute a multiplicative $(1\pm\eps)$ approximation
to $|\Sol|$ with
probability at least $2/3$ and run in time polynomial in the input size
and $1/\eps$.

Early randomized approximation algorithms for \#Knapsack were based on
Markov chain Monte Carlo~\cite{DFKKPV93,MS99} and the reduction from
approximate counting to almost-uniform sampling~\cite{JVV86}. In particular,
Morris and Sinclair~\cite{MS99} gave the first FPRAS for \#Knapsack using
a Markov chain with mixing time $O(n^{9/2+\delta})$ for every fixed
$\delta>0$.

Dyer~\cite{Dyer03} later developed a simpler FPRAS that avoids Markov
chains. It runs in $\tcO(n^{5/2}+n^2/\eps^2)$ time by combining randomized
rounding, dynamic programming, and a simple Monte Carlo estimator.\footnote{Here
    and throughout, $\tcO(\cdot)$ suppresses factors polynomial in $\log(n/\eps)$.}
For constant $\eps$, Dyer's algorithm remained the fastest known for over
twenty years. Feng and Jin~\cite{FJ25} then refined Dyer's framework to
obtain an FPRAS running in $\tcO(n^{3/2}/\eps^2)$ time.

Feng and Jin asked whether \#Knapsack admits an FPRAS running in
$\tcO(n\poly(1/\eps))$ time. We answer their question affirmatively by
giving an FPRAS running in $\tcO(n/\eps^2)$ time:
\begin{theorem}
    \label[theorem]{thm:knapsack-fpras}
    There is a randomized algorithm that, given nonnegative integers
    $w_1,\ldots,w_n,T$ and an error parameter $0<\eps<1$, returns a number
    $\widetilde F$ satisfying
    \[
        \Pr\!\left[(1-\eps)|\Sol| \le \widetilde F \le (1+\eps)|\Sol|\right]
        \ge \frac{2}{3}
    \]
    in $\tcO(n/\eps^2)$ time in the word RAM model with
    $\cO(\log(n/\eps)+b)$-bit words, where $b$ is the maximum bit length
    of the input integers.
\end{theorem}

For constant $\eps$, this gives a near-linear-time algorithm for
\#Knapsack.
More broadly, there has been growing interest in designing approximate counting
algorithms that run in subquadratic or even near-linear
time~\cite{CGPSSW23,AFFGW24,CHLP24,CLP25,LPY25,BMS26,HH26,CCLZ26,ABG26,LY26,BE26}.
The study of such algorithms can reveal
structural properties of the underlying problems and lead to techniques
that may find further applications.

Although it is not the focus of this work, a parallel line of work on \#Knapsack
studies \emph{deterministic}
fully polynomial-time approximation schemes (FPTASes). The first FPTAS was given
by
Gopalan, Klivans, Meka, \v{S}tefankovi\v{c}, Vempala, and
Vigoda~\cite{SVV10,GKM10,GKRSVV11},
with time complexity $\tcO(n^3\eps^{-1})$;
see \cite{RT14,RT19,Halman16} for later simplifications and logarithmic
improvements.
Gawrychowski, Markin, and Weimann~\cite{GMW18} improved the running time to
$\tcO(n^{5/2}/\eps^{3/2})$, and Jin, Park, and Saha~\cite{JPS27} further
improved it to $\tcO(n^{12/5}/\eps^{7/5})$. These improvements rely on
sparsifying dynamic programs. It remains open whether a deterministic
scheme can achieve quadratic or even subquadratic dependence on $n$.

An interesting question left open by our work is whether \#Knapsack has an
FPRAS in $\tcO(n/\eps)$ time.\footnote{After an earlier version of this
    manuscript became publicly
    available through a conference submission, Chen et al.~\cite{CMMZ26}
    posted a preprint giving an FPRAS that runs in
    $\cO_\delta(n+\eps^{-(1+\delta)})$ time
    for every fixed $\delta>0$.}
In our algorithm, as in earlier sampling-based FPRASes, the $\eps^{-2}$
factor comes from the number of samples needed for error reduction.
Known deterministic algorithms use different methods and often achieve
subquadratic dependence on $1/\eps$.

\subsection{Technical overview}
\label{sec:overview}
We next outline the proof of \cref{thm:knapsack-fpras}. Our algorithm for
\#Knapsack
refines the FPRAS of Feng and Jin~\cite{FJ25}, which in turn builds on Dyer's
framework~\cite{Dyer03}. Recall that \#Knapsack can be solved exactly in
pseudopolynomial time by dynamic programming. For an item set $I\subseteq[n]$,
define
its counting table by
\[
    N_I(t) := |\{X\subseteq I : w(X)=t\}|, \qquad t\in\{0,1,\dots,T\},
\]
where $w(X)$ denotes the total weight of $X$ as in \cref{eq:feasible-subsets}.
The
dynamic program computes the counting tables $N_{[i]}$ for $i=0,1,\dots,n$ in
order.
This requires $\cO(nT)$ arithmetic operations, which is prohibitive for large
$T$.

Dyer's FPRAS overcomes this issue by first \emph{rounding} the input weights to
much
smaller nonnegative integers bounded by $\poly(n/\eps)$ and then running the
dynamic
program on the rounded instance. This yields the counting tables for the rounded
instance. To correct for the error introduced by the rounding, it uses Monte
Carlo
estimation, as we describe later in more detail. For constant $\eps$, the main
bottleneck in Dyer's algorithm is the dynamic programming step.

To compute the counting tables faster, Feng and Jin~\cite{FJ25} used a
divide-and-conquer approach with convolution. This technique is standard in
algorithms
for decision versions of knapsack-type problems such as Subset Sum (see, e.g.,
Koiliaris
and Xu~\cite{KX19} and Bringmann~\cite{Bringmann17}). More specifically, for
disjoint
item groups $I,J\subseteq[n]$, every subset of $I\sqcup J$ splits uniquely into
a subset
of $I$ and a subset of $J$. Thus, the counting table for $I\sqcup J$ is the
\emph{convolution} of the two tables:
\[
    N_{I\sqcup J}(t) = \sum_{x+y=t} N_I(x)N_J(y).
\]
The fast Fourier transform (FFT) allows us to compute this convolution in
near-linear
time:
\begin{lemma}[see, e.g., \cite{BZ10}]
    \label[lemma]{lem:integer-convolution}
    Given integer arrays $(f_i)_{i=0}^{L-1}$ and $(g_j)_{j=0}^{L-1}$ with $0\le
    f_i,g_j\le 2^b$, their convolution $\big ((f \star g)_t\big )_{t=0}^{2L-2}$
    defined
    by $(f \star g)_t:=\sum_{i+j=t}f_i g_j$ can be computed in
    $\cO(Lb\,\polylog(Lb))$
    time.
\end{lemma}
As a direct corollary, when the entries $f_i,g_j\in[0,2^b]$ need not be
integers, one
can compute $(f \star g)$ with entry-wise $1/2^b$ additive error in the same
runtime.

When extending convolution-based techniques from decision to counting, Feng and
Jin
faced a major challenge: the size of the table entries. In the decision setting,
each
entry is Boolean. In the counting setting, an entry can be as large as $2^n$, so
an
exact FFT-based convolution using \cref{lem:integer-convolution} can require
$b=\Omega(n)$ bits of precision, and this limits the speedup from FFT. Even for
approximate counting, it is unclear how little precision suffices to approximate
the
final count within a small relative error.

Feng and Jin partly overcame this difficulty by ``monotonizing'' the counting
tables
using the technique of~\cite{GMW18} and then applying bounded monotone
$(\max,+)$-convolution (see, e.g.,~\cite{CDXZ22,BringmannDPesa24}). This gave a
nontrivial speedup, although the running time remained far from near-linear.

Our algorithm takes a different approach based on \emph{exponential tilting},
also known
as \emph{exponential shifting}. This is a standard technique in probability and
numerical analysis that has been used to control numerical errors in FFT
computations
(see, e.g.,~\cite{CW97,GH99,TW14}). Given nonnegative arrays $f,g$ and a
parameter
$\lambda$, we tilt their entries by multiplying $f_i$ by $e^{-\lambda i}$ and
$g_j$ by
$e^{-\lambda j}$. This tilting commutes with convolution:
\[
    e^{-\lambda t}(f \star g)_t
    = \sum_{i+j=t}
    \bigl(e^{-\lambda i}f_i\bigr)\bigl(e^{-\lambda j}g_j\bigr).
\]
Note that the tilting changes the relative magnitudes of the array entries. By
choosing
$\lambda$ appropriately, we may therefore be able to convolve the tilted arrays
by FFT
at much lower precision than the original arrays would require while still
achieving
small relative error at the entries of interest. Undoing the tilt preserves this
relative error.

Exponential tilting is closely related to Gibbs distributions and partition
functions.
In computational statistics, researchers have combined exponential tilting with
FFT and
Fourier inversion to compute probabilities, partition functions, and other
quantities
more quickly or accurately (see,
e.g.,~\cite{CW97,GH99,NJK05,KN06,Bornemann11,WK17,PLK21}).

We use tilting in a similar way, with additional ideas to achieve near-linear
time. For
$\lam\ge 0$, let $Q_w^\lam$ be the tilted distribution (Gibbs distribution) that
includes each item $i\in[n]$ independently with probability $1/(1+e^{\lam
    w_i})$. Under
this distribution, the probability of sampling a given subset $X\subseteq[n]$ is
\[
    Q_w^\lam(X) = \frac{e^{-\lam w(X)}}{Z_w^\lam},
\]
where
\[
    Z_w^\lam := \sum_{Y\subseteq[n]} e^{-\lam w(Y)}
    = \prod_{i=1}^n (1+e^{-\lam w_i})
\]
is the partition function. For each $t\in\{0,\ldots,T\}$, there are $N_{[n]}(t)$
subsets
of weight $t$, and each has probability $e^{-\lam t}/Z_w^\lam$. Thus,
\[
    \Pr_{X\sim Q_w^\lam}[w(X)=t]
    = \frac{e^{-\lam t}N_{[n]}(t)}{Z_w^\lam}.
\]
Now, the \emph{tilted counting table} stores $e^{-\lam t}N_{[n]}(t)/Z_w^\lam$ at
each
weight $t$. Thus, each entry gives the total probability mass of all subsets of
the
corresponding weight under $Q_w^\lam$.

To see the benefit of exponential tilting, recall from
\cref{eq:feasible-subsets} that
$\Sol$ is the collection of feasible subsets. Define $\Lambda_w^\lam:=e^{\lam
    T}Z_w^\lam$, so
that any $X\in \Omega$ has probability $Q_w^\lam(X) = e^{-\lambda
    w(X)}/Z_w^\lam\ge
1/\Lambda_w^\lam$. In particular, $\Lambda_w^\lam \ge |\Omega|$. Crucially, our algorithm
chooses
the parameter $\lambda\ge 0$ so that this inequality is close to tight. In
\cref{lem:tilt-normalizer-bound}, we show that $\Lambda_w^\lam\le4n|\Sol|$ for some
$\lambda
\ge 0$, and in \cref{lem:tilt-computation} we use the convexity of $\ln
\Lambda_w^\lam$ to
efficiently find a nearly optimal $\lambda$ satisfying
\begin{equation}
    |\Sol| \le \Lambda_w^\lam \le 16n|\Sol|.
    \label{eq:overview-tilt-bound}
\end{equation}
For this choice of $\lam$, we can bound the relative size of any family of
feasible
subsets in terms of its total tilted probability. More specifically, since
$Q_w^\lam(X)\ge 1/\Lambda_w^\lam$ for every
$X\in\Sol$, \cref{eq:overview-tilt-bound} implies that every $\cD\subseteq\Sol$
satisfies
\begin{equation}
    \frac{|\cD|}{|\Sol|} \le 16n\,Q_w^\lam(\cD).
    \label{eq:overview-mass-to-count}
\end{equation}

\Cref{eq:overview-mass-to-count} explains the main benefit of working with
tilted
counting tables. Suppose we count only some of the feasible subsets. If the
subsets we
omit have total probability mass at most $\eps_0$ under $Q_w^\lam$, then we
still count
at least a $(1-16n\eps_0)$ fraction of all feasible subsets. We use this bound
in two
ways to speed up convolution.

\begin{itemize}
    \item \emph{Lower FFT precision.}
        We set all masses in the tilted counting table below a threshold
        $\zeta=\poly(\eps/n)$ to zero. We call this step \emph{pruning}. We choose
        $\zeta$
        so that the total tilted mass lost to pruning is at most $(\eps/n)^c$ for a
        sufficiently large constant $c$. By \cref{eq:overview-mass-to-count},
        pruning
        therefore loses at most an $\cO(\eps)$ fraction of the feasible subsets.

        Since each surviving mass is at least $\zeta$, an additive error of at most
        $\psi$
        gives relative error at most $\psi/\zeta$ on that mass. Undoing the tilt and
        summing
        the resulting nonnegative counts also preserve the same relative error bound
        on the
        total number of surviving feasible subsets. We choose $\psi=\poly(\eps/n)$
        small
        enough that accumulated numerical error contributes only $\cO(\eps)$
        relative error
        to the surviving feasible subset count. We show later that each FFT input
        has
        magnitude at most $\poly(n/\eps)$. For inputs of this magnitude, the
        additive-error
        bound following \cref{lem:integer-convolution} shows that
        $\cO(\log(n/\eps))$ bits
        of precision suffice to achieve additive error at most $\psi$.

    \item \emph{Smaller counting tables.}
        Using concentration under the tilted distribution, we choose a small window
        in the
        counting table that contains most of its probability mass and restrict the
        FFT
        computations to this window. We choose this window so that the total tilted
        mass
        lost to window restriction is at most $(\eps/n)^c$ for a sufficiently large
        constant
        $c$. By \cref{eq:overview-mass-to-count}, this restriction therefore loses
        at most
        an $\cO(\eps)$ fraction of the feasible subsets. Previous work has also used
        concentration to speed up dynamic programs for \#Knapsack~\cite{JPS27} and
        for
        decision and optimization versions of knapsack-type
        problems~\cite{DJM23,HeX24,BringmannDPesa24,ChenLMZfocs24}. Here,
        concentration is
        easier to establish because the tilted distribution selects items
        independently.
\end{itemize}

So far, we have alluded to the idea that exponential tilting could improve the
convolution steps of Feng and Jin~\cite{FJ25}, without actually describing what
their
algorithm does. We next provide more details on the framework developed
in~\cite{Dyer03,FJ25},
explain how we apply tilting within this framework, present the additional ideas
we
need, and derive the running time.

For simplicity, we first sketch an $\tcO(n/\eps^2)$-time algorithm for the
\emph{bounded-ratio} case, in which all item weights $w_i$ are within a constant
factor
of one another. Even for this special case, the fastest previously known
algorithm ran
in $\tcO(n^{3/2}/\eps^2)$ time. We then extend our algorithm to the general case
using the popular weight scale technique of Feng and Jin~\cite{FJ25} and several
further
optimizations.

\subsubsection{The bounded-ratio case}
\label{sec:overview-bounded-ratio}

We begin with the more restricted case in which $T/n<w_i\le 10T/n$ for all
$i\in[n]$, assuming constant $\eps$ for simplicity. We develop the algorithm
incrementally, starting with Dyer's framework using standard dynamic
programming,
which runs in $\tcO(n^{5/2})$ time. Replacing dynamic programming with divide
and
conquer using high-precision FFT convolution reduces the running time to
$\tcO(n^2)$. Exponential tilting then allows low-precision FFT, further reducing
the running time to $\tcO(n^{3/2})$. Finally, window restriction based on
concentration, together with a simple grouping trick for the lower levels of the
recursion tree, yields $\tcO(n)$ time. At the end of this subsection, we explain
how to extend from $w_i = \Theta(T/n)$ to the $w_i =\Theta(T/\ell)$ case, where
$2\le\ell\le n$.

\paragraph{Warm-up: rounding and DP.}
Recall the assumption $T/n<w_i\le 10T/n$.
Let $S=T/(n\,\polylog(n/\eps))$, and define $s_n=S/\sqrt n$.
Following~\cite{Dyer03,FJ25}, we independently round each input weight $w_i$ to
an
adjacent integer multiple $a_i$ of $s_n$, choosing the rounding probabilities so
that $\E[a_i]=w_i$. For any fixed subset $X\subseteq[n]$, let
$a(X):=\sum_{i\in X}a_i$. Concentration gives
$|a(X)-w(X)|=\tcO(\sqrt{|X|}\cdot s_n)=\tcO(S)$ with high probability.
Thus, with a suitable tolerance $\Delta=\tcO(S)$
and enlarged capacity $T':=T+\Delta$, the candidate family
\[
    \cF:=\{X\subseteq[n]:a(X)\le T'\}
\]
satisfies
\begin{equation}
    |\cF\cap\Sol|\ge(1-\eps/100)|\Sol|
    \label{eq:overview-feasible-survival}
\end{equation}
with sufficiently high constant probability.

We first estimate $|\cF|$ using a standard DP on the rounded instance. In its
counting table, each rounded weight $t$ has integer index $t/s_n$, so the table
length is
$\cO(T'/s_n)=\tcO(n^{3/2})$.
Since the DP only adds nonnegative counts, $\cO(\log(n/\eps))$ bits of
floating-point precision suffice to keep the accumulated relative error within
$\cO(\eps)$. With this precision, the DP takes
$n\cdot\tcO(n^{3/2})=\tcO(n^{5/2})$ total time.

Rounding may introduce infeasible subsets into $\cF$, so $|\cF|$ need not
$(1\pm\eps)$-approximate $|\Sol|$. To obtain such an approximation, we use Monte
Carlo estimation as in~\cite{Dyer03}. We generate approximately uniform samples
from $\cF$ by
backtracking through the DP counting tables and test each sample's original
weight
to determine whether it belongs to $\Sol$. This estimates the feasible fraction
$p:=|\cF\cap\Sol|/|\cF|$. Multiplying this estimate by the estimate of $|\cF|$
approximates $|\cF\cap\Sol|$, which in turn approximates $|\Sol|$ by
\cref{eq:overview-feasible-survival}.

For a $(1\pm\eps)$-approximation, we need
$\cO(p^{-1}/\eps^2)$ samples. To bound $p^{-1}$, we use a refinement of Dyer's
argument~\cite{Dyer03} by Feng and Jin~\cite{FJ25}, which shows that
$|\cF|/|\Sol|=\tcO(1)$ with sufficiently high constant probability in this
$w_i=\Theta(T/n)$ regime. Their argument relies on $\Delta\le w_i$ for every
$i$,
which our choices of $S$ and $\Delta$ ensure. Together with
\cref{eq:overview-feasible-survival}, this bound gives $p^{-1}=\tcO(1)$, so
$\tcO(1/\eps^2)$ samples suffice. Each sample takes $\tcO(n)$ time to generate
and
test. Hence, the total running time is $\tcO(n^{5/2}+n/\eps^2)$, with the DP
step
being the bottleneck for constant $\eps$.

\paragraph{Warm-up: divide-and-conquer with re-rounding.}
To improve the DP part in the algorithm above, we follow the divide-and-conquer
approach from Feng and Jin~\cite{FJ25}. Consider a balanced binary recursion
tree with leaves corresponding to the $n$ input items.
Focus on the tree level with $R$ nodes, each representing a group of
$\cO(n/R)$ input items.
For each node $u$ at this level, recursively compute its counting table by
convolving the counting tables returned by the two children $u_L,u_R$ of $u$
using FFT.

To shorten the counting table of $u$, we apply the re-rounding idea
from~\cite{FJ25}.
The \emph{represented weight} of a subset is its current weight after the
rounding steps performed so far.
Independently at each node, we round each represented weight $t$ to an adjacent
integer multiple of $s_R:=S/\sqrt R$, choosing the probabilities so that the
expected rounded value is $t$.
Equivalently, this means transporting the count of the table entry for $t$ to
the entry for $\lceil t/s_R \rceil s_R$ or for $\lfloor t/s_R \rfloor s_R$
randomly.
For a fixed subset $X\subseteq [n]$, the total rounding error incurred by the
$R$ independent nodes at this level has variance at most $Rs_R^2=S^2$, so the
accumulated rounding error over all
levels is still $\tcO(S)$ with high probability.
We finally redefine the candidate family $\cF$ to consist of $X\subseteq [n]$
whose final represented weight at the root node (rather than $a(X)$) is at most
$T'$. Then the same analysis from \cite{FJ25} as before still applies to this
construction, and the required random samples from $\cF$ can still be generated
by randomly backtracking the recursion tree.

To analyze the time complexity, note that each node $u$'s counting table should
cover subset weights ranging from $0$ to $\cO(T/R)$,
so at spacing $s_R$ its length is
$\tcO((T/R)/s_R)=\tcO(n/\sqrt R)$.
Each entry in this table is a count as large as $2^{\cO(n/R)}$, so exact FFT
requires $\cO(n/R)$-bit precision.
The total time for FFT at this level is therefore
\[
    R\cdot\tcO(n/\sqrt R)\cdot\tcO(n/R)
    =\tcO(n^2/\sqrt R),
\]
giving $\tcO(n^2)$ total time for table construction.\footnote{Applying Feng and
    Jin's monotonization approach would effectively replace the precision factor
    $n/R$ here by $\sqrt{n/R}$, giving $\tcO(n^{3/2})$ time per level, which
    explains the time complexity of their main algorithm.}

\paragraph{Tilted counting tables.}
We now apply exponential tilting to reduce the precision required by FFT.

For a tree node $u$ representing an item set $I_u\subseteq [n]$, write $N_u(t)$
for the count of subsets of $I_u$ stored at represented weight $t$ in its
counting table.
Using $\lam$ from \cref{eq:overview-tilt-bound}, we replace each counting table
by its tilted version,
\[
    q_u(t):=\frac{e^{-\lam t}}{Z_u}N_u(t),
    \qquad Z_u:=\prod_{i\in I_u}(1+e^{-\lam a_i}).
\]
Before re-rounding at $u$, its tilted table is the convolution of the tilted
tables at its two children $u_L,u_R$:
$q_u(t)=\sum_{i+j=t}q_{u_L}(i)q_{u_R}(j)$.
Before any re-rounding or pruning, these entries give the probabilities of the
total rounded weight in $I_u$ under $Q_a^\lam$, the tilted distribution defined
using the rounded weights $a_i$, and therefore sum to one.
When re-rounding an entry from represented weight $t$ to $t'$, we also multiply
the entry by $e^{-\lam(t'-t)}$ to remain consistent with the definition of
$q_u(t')$.

To compute the tilted tables by convolution, we use FFT with
$\cO(\log(n/\eps))$-bit precision and perform \emph{pruning} by setting entries
below a small $\poly(\eps/n)$ threshold to zero and discarding the subsets they
represent from $\cF$. The surviving entries have small relative error as we discussed earlier.
In this way, each convolution takes time nearly linear in its input array
length, so a tree level with $R$ nodes takes
$R\cdot\tcO(n/\sqrt R)=\tcO(n\sqrt R)$ time.
Summing over all levels gives $\tcO(n^{3/2})$ total time for table construction.
The final estimate of $|\cF|$ can still be computed by undoing the tilt at the
root counting table.

To justify pruning, we use \cref{eq:overview-mass-to-count}, which shows that
discarding a small amount of probability mass under $Q_w^\lam$ leads to
negligible relative error in the final count.
Note that we must account for the difference between $Q_w^\lam$ and $Q_a^\lam$, as well as
the fact that later re-rounding steps change the numerators of $q_u(t)$ but
leave the normalization $Z_u$ unchanged.
For subsets $X\subseteq[n]$ with small initial rounding error, we bound
$Q_w^\lam(X)$ by a constant multiple of $Q_a^\lam(X)$
(\cref{lem:rounded-normalizer-bound}).
Feasible subsets with large initial rounding error constitute a negligible
fraction of $\Sol$ and can be safely neglected
(see the proof of \cref{lem:feasible-survival}).
We also use concentration to bound the total mass of each tilted table by
$\poly(n/\eps)$ after re-rounding, so that the $\cO(\log (n/\eps))$-bit
precision of FFT can be justified
(\cref{lem:computed-table-bounds,lem:discarded-mass}).

\paragraph{Concentration windows.}
To further reduce the $\tcO(n^{3/2})$ table construction time, we apply window
restrictions based on concentration.
At a tree level with $R$ nodes, each node represents
$\cO(n/R)$ items of weight $\cO(T/n)$.
Under the distribution $Q_a^\lam$, concentration inequalities imply that the
total rounded weight of selected items at each node lies in a window of width
$\tcO((T/n)\sqrt{n/R})$ with overwhelming probability.
By the same argument as before, restricting to this window loses only a
negligible fraction of feasible subsets.
At spacing $s_R=S/\sqrt R$, the table length after restriction is thus
$\tcO\left((T/n)\sqrt{n/R}/s_R\right)=\tcO(\sqrt n)$.
Hence, the convolutions at this level take $\tcO(R\sqrt n)$ total time.
At levels with $R\le\sqrt n$, this is already near-linear, as desired.

The following simple grouping trick makes table construction near-linear.
After the initial rounding from $w_i$ to $a_i$, we group items with the same
rounded weight $a_i$ at a single leaf node.
The number of leaf nodes is
$R_0=\cO\left((T/n)/s_n\right)=\tcO(\sqrt n)$.
For a leaf node whose items have rounded weight $a$, its counting
table has entries indexed by cardinality $k$, representing weight $ka$.

These entries can be computed directly using binomial coefficients.
We then build a binary recursion tree of depth $\cO(\log R_0)$ with these
$R_0=\tcO(\sqrt n)$ leaf nodes and apply the same algorithm as above.
Although the leaf nodes may represent different numbers of items, one can still
show that the total table construction time is $\tcO(R_0\sqrt n)=\tcO(n)$, as desired
(by an argument similar to that in the proof of \cref{lem:coarse-tree-size}).

\paragraph{Extending to $w_i=\Theta(T/\ell)$.}
We have sketched an algorithm that runs in near-linear time for the
$w_i=\Theta(T/n)$ regime.
The same idea extends to the bounded-ratio case $w_i=\Theta(T/\ell)$, for any
$2\le\ell\le n$, with only minor modifications.

Since each feasible subset now has $\cO(\ell)$ items, we can use coarser
rounding and hence shorter counting tables.
We set $S=T/(\ell\,\polylog(n/\eps))$
and round item weights to multiples of $S/\sqrt\ell$.
This yields $R_0=\cO \left((T/\ell)/(S/\sqrt\ell) \right)=\tcO(\sqrt\ell)$
distinct rounded weights.

We use the same divide-and-conquer algorithm to construct the counting tables.
The analysis uses one additional property of the $\lam$ chosen in
\cref{eq:overview-tilt-bound}:
$\E_{X\sim Q_w^\lam}[w(X)]\le 2T$
(\cref{lem:tilt-computation}).
Since each item weighs $\Omega(T/\ell)$, the expected cardinality of a sample
from $Q_w^\lam$ is $\cO(\ell)$.
This expectation remains $\cO(\ell)$ under $Q_a^\lam$ after the initial
rounding (see the proof of \cref{lem:rounded-class-size}).
Since item selections are independent, this expectation bound controls the
variance of the selected weight at each node and hence the window width.
Using these windows, one can show that the algorithm takes $\tcO(R\sqrt\ell)$
time at a tree level with $R$ nodes.
The same grouping trick gives $R\le R_0=\tcO(\sqrt\ell)$, so the total table
construction time is $\tcO(n+\ell)$, including preprocessing.

For the sampling stage, Feng and Jin~\cite{FJ25} showed that
\begin{equation}
    |\cF|\le\tcO(n/\ell)|\Sol|,
    \label{eq:overview-candidate-bound}
\end{equation}
with sufficiently high constant probability in this regime.
Hence, $N_s=\tcO(n/(\ell\eps^2))$ samples suffice.
One can show that each sample contains $\tcO(\ell)$ items
(by an argument similar to that in the proof of \cref{lem:heavy-sampling-time}).
Backtracking, selecting these items, and testing their total original weight
take $\tcO(\ell)$ time per sample (\cref{lem:backtracking-sampler}).
The total running time is therefore
$\tcO(n+\ell+N_s\ell)=\tcO(n/\eps^2)$.

\subsubsection{The general case}
\label{sec:overview-general}

When the input instance does not satisfy the bounded-ratio assumption, we
follow Feng and Jin~\cite{FJ25} to find a \emph{popular scale} $T/\ell$ at which
the instance behaves like a bounded-ratio instance in several respects.
More specifically, they show that one can find a power of two
$\ell\in[2,8n)$ such that $\sum_{i:w_i\le T/\ell}w_i<T/2$ and the number of
subsets with total weight in
$(T,T+T/\ell]$ is at most $\tcO(n/\ell)|\Sol|$
(\cref{lem:popular-weight-class}).
The first property will help us test the feasibility of samples later.
The second property gives $|\cF|\le\tcO(n/\ell)|\Sol|$ with high constant
probability when combined with the rounding-error analysis
(\cref{prop:candidate-guarantees}).
Here, as before, we choose $S=T/(\ell\,\polylog(n/\eps))$ and $\Delta=\tcO(S)$
so that $\Delta$ is well below $T/\ell$.

Taking $T/S$ to be a power of two, we define the \emph{ordinary weight classes}
\[
    I_m:=\{i\in[n]:T/m<w_i\le2T/m\},
    \qquad m\in\{2,4,8,\ldots,(T/S)^2\}.
\]
For each class $I_m$, we round each item weight to an adjacent integer multiple
of $s_m:=S/\sqrt m$.
All remaining items, of weight at most $\tau:=S^2/T$, form a single
\emph{tiny class}; we round each item weight in this class to $0$ or $\tau$.
As before, all rounding choices are independent and unbiased.
In both cases, the rounding error for item $i$ has variance at most $S^2w_i/T$,
so the total rounding error of every feasible subset has variance at most $S^2$.

\paragraph{Counting tables.}
We construct the counting tables for $I_m$ by performing divide and conquer
in two stages: the \emph{fine stage} at the
bottom of the recursion tree, followed by the \emph{coarse stage} at the top.
The fine stage sorts the items by rounded weight $a_i$, groups items with the same
rounded weight at a single leaf node as before, and repeatedly merges
the tables at adjacent nodes without re-rounding the represented weights.
At the start of the coarse stage, we re-round the represented weights to a
coarser common spacing, then merge the tables at this spacing in a manner
similar to the bounded-ratio case.
We switch to the coarse stage once $\cO(\sqrt m)$ nodes remain at a level.
If there are already that few leaf nodes initially, we skip the fine-stage merges.

In the fine stage, we use the two-dimensional idea
from~\cite{KX19,DJM23,ChenLMZ25} to reduce the number of relevant weights.
At each fine-stage level, the nodes cover disjoint intervals of consecutive
weight indices $a_i/s_m$, all of the same width.
Consider a node covering $[b,b+d)$.
We index its counting table by the cardinality and weight offset $(k,\sigma)$
of a subset $X$, where $k:=|X|$ and $\sigma:=\sum_{i\in X}(a_i/s_m-b)$.
This pair represents the weight $s_m(bk+\sigma)=\sum_{i\in X}a_i$.
For fixed $k$, the range of $\sigma$ has width $\cO(kd)$,
notably independent of $b$.
At each node, after expressing both child tables relative to the same base $b$,
we may convolve the tables using 2D FFT.

For a node $u$ with item set $I_u$, let
$\bar k_u:=\E_{X\sim Q_a^\lam}[|X\cap I_u|]$.
As in the bounded-ratio case, $\sum_u\bar k_u=\cO(m)$ at each level
(\cref{lem:rounded-class-size}).
By concentration, we may restrict $k$ and $\sigma$ to windows of widths
$\tcO(\sqrt{\bar k_u+1})$ and $\tcO(d\sqrt{\bar k_u+1})$, respectively.
The resulting table has $\tcO(d(\bar k_u+1))$ entries.
The convolution arrays satisfy the same size bound
(\cref{fact:fine-merge-size}).
Suppose this level has $R$ nodes.
Since the weight indices $a_i/s_m$ for $i\in I_m$ lie in an interval of length
$\cO((T/m)/s_m)$, we have $Rd=\cO((T/m)/s_m)=\tcO(\ell/\sqrt m)$.
The total number of entries processed at this level is therefore
\[
    \tcO\left(d\sum_u(\bar k_u+1)\right)
    =\tcO\bigl(d(m+R)\bigr)
    =\tcO\left(\frac{\ell\sqrt m}{R}+\frac{\ell}{\sqrt m}\right).
\]
This is $\tcO(\ell)$ as long as $R=\Omega(\sqrt m)$, which explains when we
stop the fine stage.
The leaf tables, whose entries are computed directly using binomial
coefficients, also have $\tcO(\ell)$ entries in total
(\cref{lem:fine-tree-size}).

Once $r_0=\cO(\sqrt m)$ tables remain, we start the coarse stage by converting
them into one-dimensional tables: we re-round their represented weights to
integer multiples of the common spacing $t_m=S/\sqrt{r_0}$.
For any fixed subset, the total error introduced by this re-rounding has variance
at most $r_0t_m^2=S^2$.
The fine-stage windows ensure that, before re-rounding, the represented weights
at node $u$ lie in an interval of width
$\tcO((T/m)\sqrt{\bar k_u+1})$
(see the proof of \cref{lem:coarse-tree-size}).
By Cauchy--Schwarz and $\sum_u\bar k_u=\cO(m)$, the total table length after
re-rounding is
\[
    \tcO\left(\sum_u\left(\frac{T}{mt_m}\sqrt{\bar k_u+1}+1\right)\right)
    =\tcO\left(\frac{T}{S}\frac{r_0}{\sqrt m}+r_0\right)
    =\tcO(\ell),
\]
where we use $r_0=\cO(\sqrt m)$ and $\sqrt m\le T/S$ for ordinary classes.
At this spacing, the coarse-stage convolutions take $\tcO(\ell)$ total time
(\cref{lem:coarse-tree-size}).
Finally, we re-round the represented weights in the root table to multiples
of $S$ before merging it with the tables for other classes.

We group all tiny items rounded to $\tau$ at a single leaf node.
Since the tiny items have total original weight less than $T/2$, only
$\cO(T/\tau)$ of them round to $\tau$ with high probability.
After window restriction, its counting table has
$\tcO(\sqrt{T/\tau})=\tcO(\ell)$ entries (\cref{lem:tiny-table}).
We re-round the represented weights in this table to multiples of $S$.
Items rounded to $0$ contribute a factor of $2$ each to the candidate count
and are handled implicitly.

Merging the $\cO(\log(n/\eps))$ class tables at spacing $S$ takes
$\tcO(\ell)$ time.
Including preprocessing, the entire tree construction takes $\tcO(n+\ell)$ time
(\cref{prop:tree-time}).
Recall that $\cF$ consists of subsets that survive all window restrictions and
pruning and whose represented weight at the root is at most $T'=T+\Delta$.
As before, with high constant probability, $\cF$ contains
almost all feasible subsets and satisfies
\cref{eq:overview-candidate-bound} (\cref{prop:candidate-guarantees}).

\paragraph{Batched sampling.}
Following Dyer's framework, it remains to draw
$N_s=\tcO(n/(\ell\eps^2))$ near-uniform samples from the candidate family $\cF$
and estimate the fraction of them belonging to $\Omega$.
The main difficulty is that each sample may contain up to $n$ items, so even
writing down all samples could take superlinear total time.
Feng and Jin~\cite{FJ25} also encountered this issue and used a second-layer
\#Knapsack instance to estimate this fraction.
We take a different approach to improve the running time.

The key observation is that we only need the total weight of each sample,
which in principle could be computed faster without explicitly listing its items:
we compute the weights of the required $N_s$ samples in a batch.
To that end, for each sample, we backtrack the tree as before to sample the cardinality
vector $(k_g)_g$ in $\tcO(\ell)$ time, where $k_g$ specifies how many items
to select from the item set $I_g$ of leaf node $g$.
We call $(k_g)_g$ a \emph{compressed sample}.
Items of weight greater than $T/\ell$ are called \emph{heavy};
the remaining items are \emph{light}.
Each sample has only $\tcO(\ell)$ heavy items, so we can choose
them and sum their weights in $\tcO(\ell)$ time
(see \cref{lem:heavy-sampling-time}).
On the other hand, a sample may contain many more light items.
For the light items, we first compute the weights of $N_s$ \emph{uniformly random}
subsets in a batch, without imposing cardinality constraints or explicitly listing
their items. We then adjust each of those subsets to contain exactly $k_g$ items from each
light leaf $g$, updating its weight only for the items added or removed.

More precisely, \emph{pairwise-independent} samples suffice to estimate the
fraction of feasible subsets accurately (see the proof of \cref{thm:knapsack-fpras}).
Let $N_s=2^D$, and index these subsets by $u\in\bF_2^D$.
Independently of the backtracking, we assign each light item $i$ independent
uniform seeds $A_i\in\bF_2^D$ and $c_i\in\bF_2$, and we include it in sample $u$
exactly when $\langle A_i,u\rangle+c_i=1$.
We first sum the signed weights $(-1)^{c_i}w_i$ over items with the same
seed $A_i$, forming an array indexed by $\bF_2^D$.
Applying a Walsh--Hadamard transform (\cref{lem:walsh-hadamard}) to this array gives the weighted parity
sums for all $N_s$ subsets, from which we recover their original weights in
$\tcO(n+N_s)$ total time (\cref{lem:batch-weight-sums}).
For each light leaf, we apply the same transform with unit weights to its items
to count how many are selected in each of the $N_s$ uniformly random subsets.
There are only $\tcO(\sqrt\ell)$ light leaves with positive rounded weight, so
computing all these cardinalities takes
$\tcO(n+N_s\sqrt\ell)$ time
(\cref{lem:batch-weight-sums,lem:light-leaf-bounds}).

For a light leaf $g$ with positive rounded weight, let $H_g$ be the number of
items from $I_g$ in the uniformly random subset before adjustment, and let $k_g$
be the cardinality requested by the compressed sample.
If $H_g>k_g$, delete $H_g-k_g$ uniformly chosen selected items;
if $H_g<k_g$, add $k_g-H_g$ uniformly chosen unselected items.
The result is a uniform subset of $I_g$ of size $k_g$
(\cref{lem:uniform-subset-repair}).
Items rounded to zero need no changes.
The expected number of changes per sample is $\tcO(\ell)$
(\cref{lem:light-repair-time}).
Indeed, by the triangle inequality, the number of changes
$\sum_g|H_g-k_g|$ is at most the sum of the absolute deviations from the two
means and the gaps between those means.
The absolute deviations of $k_g$ from the tilted leaf mean $\bar{k_g}$ and of
$H_g$ from the uniform mean sum to $\tcO(\ell)$ in expectation, since the leaf
windows in \cref{eq:leaf-window} restrict $k_g$ and the item-set sizes
$M_g:=|I_g|$ satisfy
$\sum_g\sqrt{M_g}=\tcO(\ell)$ over light leaves with positive rounded weight
(\cref{lem:light-leaf-bounds}).
The total gap between the tilted and uniform means is also
$\tcO(\ell)$ (see the proof of \cref{lem:light-repair-time}).
Hence, we can find the items to change and update the previously computed weight in
$\tcO(\ell)$ expected time (\cref{lem:light-repair-time}).

Combining the batch computation with backtracking, heavy-item sampling, and
these adjustments, we compute the weights of all $N_s$ samples in
$\tcO(n+N_s\ell)$ expected time. We prove in \cref{prop:candidate-sampling}
that the computed weights are jointly close in distribution to the weights of
pairwise-independent uniform samples from $\cF$.

\paragraph{Total running time.}
Constructing the counting tables takes $\tcO(n+\ell)$ time, and testing
$N_s=\tcO(n/(\ell\eps^2))$ samples takes
$\tcO(n+N_s\ell)$ expected time. The total expected running time is therefore
\[
    \tcO(n+\ell)+\tcO(n+N_s\ell)
    =\tcO\!\left(n+\frac{n}{\ell\eps^2}\,\ell\right)
    =\tcO(n/\eps^2).
\]

\subsection*{Paper organization}
\Cref{sec:prelim} reviews the probabilistic and numerical tools we use
and states the popular-weight lemma of Feng and Jin~\cite{FJ25}.
\Cref{sec:tilt} describes how we choose the tilt parameter and proves
the main properties of the resulting distribution.
\Cref{sec:local-tables} shows how to construct the counting table at each node.
\Cref{sec:final-table} assembles these tables into a tree of counting tables
and bounds its size, its construction time, and the numerical error in its
tables.
\Cref{sec:candidate-family} formally defines the candidate family using the
root table, bounds its size, and shows that it contains almost all feasible
subsets.
\Cref{sec:candidate-sampling} describes how to draw nearly uniform samples
from the candidate family using the tree and compute their weights in batches.
Finally, \cref{sec:main-proof} combines these results to prove the main theorem.
The appendices contain auxiliary probability proofs and numerical implementation
details.

\section{Preliminaries}
\label{sec:prelim}
We use the notation $w(X)$, $\Sol$, and $T$ introduced in
\cref{eq:feasible-subsets}.
After preprocessing to handle trivial cases, we may assume that
\begin{equation}
    1\le w_i\le T, \qquad \sum_{i=1}^n w_i>T.
    \label{eq:input-assumptions}
\end{equation}
We also assume $n\ge2$ and $0<\eps<1$.
We use $\log$ and $\ln$ for the base-two and natural logarithms, respectively.
We write $\tcO(g):=\cO\!\bigl(g\,\polylog(n/\eps)\bigr)$.

Let $\kap:=\ceil{\log(100n/\eps)}$.
We use $\cO(\kap)$ bits of precision for floating-point arithmetic and
elementary-function evaluations, with error tolerances $0<\eta<1$ satisfying
$\log(1/\eta)=\cO(\kap)$.
As noted after \cref{lem:integer-convolution}, FFT computes the convolution of two
length-$L$ nonnegative arrays with entries at most $2^b$ to additive error
at most $2^{-b}$ per entry in $\cO(Lb\,\polylog(Lb))$ time.
For $b=\cO(\kap)$ and $L=\poly(n/\eps)$, this takes $\tcO(L)$ time.
The same approach applies to two-dimensional arrays.

\subsection{Probability tools}
\label{sec:prob-tools}

We use standard concentration bounds; see, e.g., \cite[Chapter~2]{BLM13}.

\begin{theorem}[Bernstein's inequality]
    \label[theorem]{thm:bernstein}
    Let $Y_1,\ldots,Y_m$ be independent random variables with $\E Y_i=0$ and
    $|Y_i|\le R$.
    Let $V:=\sum_{i=1}^m\E[Y_i^2]$ denote their total variance.
    Then, for every $t>0$,
    \[
        \Pr\!\left[\left|\sum_iY_i\right|\ge t\right] \le
        2\exp\!\left(-\frac{t^2}{2(V+Rt/3)}\right).
    \]
    Moreover, there are absolute constants $c_0,C>0$ such that the
    moment-generating function (MGF) of $\sum_iY_i$ satisfies
    $\E e^{\theta\sum_iY_i}\le e^{C\theta^2V}$ for every real $\theta$ with
    $|\theta|R\le c_0$.
\end{theorem}

\begin{theorem}[Hoeffding's lemma]
    \label[theorem]{thm:hoeffding-mgf}
    Let $X$ be a random variable that takes values in an interval of length $L$
    and satisfies $\E X=0$. Then, for every real $\theta$,
    $\E e^{\theta X} \le e^{\theta^2L^2/8}$.
\end{theorem}

The next corollary combines a sum of independent random variables with
an additional, possibly dependent error satisfying a conditional MGF bound.

\begin{corollary}
    \label[corollary]{cor:mixed-concentration}
    Let $Y=\sum_{i=1}^mY_i$, where $Y_1,\ldots,Y_m$ are independent random
    variables with $\E Y_i=0$ and $|Y_i|\le R$ for some $R>0$.
    Let $V:=\sum_{i=1}^m\E[Y_i^2]$ denote their total variance.
    Let $\sigma\ge0$ be fixed, and let $D$ be a random variable such that,
    for every real $\theta$,
    \[
        \E[e^{\theta D}\mid Y] \le e^{\theta^2\sigma^2/2}.
    \]
    Then, for every $t>0$,
    \[
        \Pr\!\left[|Y+D|\ge t\right] \le 2\exp\!\left(
        -\frac{c t^2}{V+\sigma^2+Rt} \right)
    \]
    for an absolute constant $c>0$.
\end{corollary}

\begin{proof}
    See \cref{app:mixed-rounding}.
\end{proof}

\subsection{Popular weight class}
\label{sec:popular-weight}

We recall a structural lemma of Feng and Jin~\cite{FJ25}.
It identifies a parameter $\ell$, defining the scale $T/\ell$, with two
useful properties: items of weight at most $T/\ell$ have total weight less
than $T/2$, and the number of subsets with total weights in
$(T,T+T/\ell]$ is at most $\tcO(n/\ell)|\Sol|$.
\begin{lemma}[Popular weight class]
    \label[lemma]{lem:popular-weight-class}
    Let $L:=\ceil{\log(4n)}$. In $\tcO(n)$ time one can find a power of two
    $\ell\in[2,8n)$ such that
    \[
        \sum_{i:w_i\le T/\ell}w_i<T/2.
    \]
    For every integer $d\ge1$, define the excess layer
    \[
        \Sol_{d}:= \left\{ X\subseteq[n]: T+(d-1)\frac{T}{\ell}<w(X)\le
        T+d\frac{T}{\ell} \right\}.
    \]
    Then $|\Sol_d|\le n^d|\Sol|$ for every $d\ge1$, and
    $|\Sol_1|\le 15000nL^2|\Sol|/\ell$.
\end{lemma}
\begin{proof}
    This follows from Feng and Jin~\cite[Lemmas~3.1--3.3 and Eq.~(6)]{FJ25}, using
    $\log n\le L$ in their first-layer bound.
\end{proof}

\subsection{Walsh--Hadamard transform}
\begin{lemma}[Walsh--Hadamard transform]
    \label[lemma]{lem:walsh-hadamard}
    Let $d$ be a nonnegative integer, let $N:=2^d$, and let
    $A:\bF_2^d\to\bR$.
    Define the Walsh--Hadamard transform $\widehat{A}$ of $A$ by
    \[
        \widehat{A}(u)
        :=
        \sum_{a\in\bF_2^d}
        (-1)^{\langle a,u\rangle}A(a),
        \qquad
        u\in\bF_2^d,
    \]
    where $\langle a,u\rangle$ denotes the inner product over $\bF_2$.
    All $N$ entries of $\widehat{A}$ can be computed in $\cO(N\log N)$ arithmetic
    operations.
\end{lemma}

\section{Exponential tilting}
\label{sec:tilt}

In this section, we define the exponentially tilted distribution with
parameter $\lam\ge0$ and show how to choose $\lam$ in $\tcO(n)$ time
to obtain the guarantees needed for the counting and sampling procedures.

\subsection{The tilted distribution}
\label{sec:tilted-distribution}
We define the \emph{exponentially tilted distribution} $Q_w^{\lam}$ over
subsets of $[n]$ by including each item $i$ independently with probability
\[
    p_{i}^{w}:=\frac{1}{1+e^{\lam w_i}}.
\]
Note that when $\lam=0$, each item is included with probability $1/2$, so
$Q_w^0$ is the uniform distribution over all subsets of $[n]$.
Let
\[
    Z_w^{\lam}:=\sum_{X\subseteq[n]}e^{-\lam w(X)}
    =\prod_{i=1}^n(1+e^{-\lam w_i}).
\]
The identity follows by choosing $1$ or $e^{-\lam w_i}$ from the factor
$(1+e^{-\lam w_i})$ according to whether item $i$ is excluded or included.
Then, for every subset $X\subseteq[n]$,
\[
    Q_w^{\lam}(X)
    =\prod_{i\in X}p_i^w\prod_{i\notin X}(1-p_i^w)
    =\prod_{i\in X}\frac{e^{-\lam w_i}}{1+e^{-\lam w_i}}
    \prod_{i\notin X}\frac{1}{1+e^{-\lam w_i}}
    =\frac{\prod_{i\in X}e^{-\lam w_i}}{\prod_{i=1}^n(1+e^{-\lam w_i})}
    =\frac{e^{-\lam w(X)}}{Z_w^{\lam}}.
\]

The important quantity is the following rescaled normalizer:
\[
    \Lambda_w^{\lam}:=e^{\lam T}Z_w^{\lam}
    =\sum_{X\subseteq[n]}e^{\lam(T-w(X))}.
\]
Observe that, for every subset $X\subseteq[n]$,
\[
    \Lambda_w^{\lam}Q_w^{\lam}(X)=e^{\lam(T-w(X))}.
\]
Hence, when $\lam>0$,
\[
    X\in\Sol
    \quad\Longleftrightarrow\quad
    \Lambda_w^{\lam}Q_w^{\lam}(X)\ge1
    \quad\Longleftrightarrow\quad
    Q_w^{\lam}(X)\ge\frac{1}{\Lambda_w^{\lam}}.
\]
When $\lam=0$, we have
$Q_w^{0}(X)=1/\Lambda_w^{0}$ for every subset $X\subseteq[n]$.
In particular, every feasible subset has probability at least $1/\Lambda_w^{\lam}$
under the tilted distribution.
This means that for every family $\cD\subseteq\Sol$, we have
$|\cD|\le \Lambda_w^{\lam}Q_w^{\lam}(\cD)$.
Now, once $\Lambda_w^{\lam}=\cO(n|\Sol|)$, we have
\[
    \frac{|\cD|}{|\Sol|}
    \le\frac{\Lambda_w^{\lam}}{|\Sol|}Q_w^{\lam}(\cD)
    =\cO(n)Q_w^{\lam}(\cD).
\]
Therefore, if we lose only $\cO(\eps/n)$ tilted probability
mass among feasible subsets, then we lose only an $\cO(\eps)$ fraction of
the feasible subsets.
Hence, our goal is to compute $\lam$ so that $\Lambda_w^{\lam}=\cO(n|\Sol|)$.

\subsection{Choosing the tilt}
We first show that there exists $\lam\ge0$ such that
$\Lambda_w^{\lam}=\cO(n|\Sol|)$.
We then show how to compute such a parameter efficiently, with additional
bounds on the expected subset weight under $Q_w^{\lam}$ and on $\lam T$.

\begin{lemma}
    Under the assumptions in \cref{eq:input-assumptions}, we have
    $|\Sol| \le \min_{\lam\ge0}\Lambda_w^{\lam} \le 4n|\Sol|$.
    \label[lemma]{lem:tilt-normalizer-bound}
\end{lemma}
\begin{proof}
    For every $\lam\ge0$, each feasible subset has probability at least
    $1/\Lambda_w^{\lam}$ under the tilted distribution. Therefore, we obtain the lower
    bound $|\Sol|\le \Lambda_w^{\lam}Q_w^{\lam}(\Sol)\le \Lambda_w^{\lam}$.

    We prove the upper bound.
    Consider the probability that a subset drawn from the tilted distribution
    is feasible:
    $q_\lam:=Q_w^{\lam}(\Sol)$. At $\lam=0$, the tilted distribution is uniform, so
    $q_0=|\Sol|/2^n$. If
    $q_0\ge1/2$, then $\Lambda_w^{0}=2^n\le2|\Sol|$, and the claim follows.
    Suppose instead that $q_0<1/2$.
    Since all item weights are positive,
    $p_{i}^{w}=1/(1+e^{\lam w_i})\to0$ as $\lam\to\infty$
    for every item $i$. Hence the probability of selecting no item tends to $1$.
    Since the empty subset is feasible, it follows that $q_\lam\to1$.
    Then, by continuity of $q_\lam$, there exists $\lam>0$ for which
    $q_\lam=1/2$.

    We next claim that $\Lambda_w^{\lam}\le4n|\Sol|$.
    Draw two independent subsets $A,B\sim Q_w^{\lam}$, and let $A_i,B_i\in\{0,1\}$
    be their item membership indicators. Starting from $A$, replace its indicators
    by those of $B$ one at a time. Identifying subsets with their membership
    vectors, this gives
    $H^i:=(B_1,\ldots,B_i,A_{i+1},\ldots,A_n)$, with $H^0=A$ and $H^n=B$.
    Since $q_\lam=1/2$, the event $A\notin\Sol$ and $B\in\Sol$ has probability
    $1/4$. On this event, there is an $i\in[n]$ such that
    $H^{i-1}\notin\Sol$ and $H^i\in\Sol$.
    Since all weights are positive, this transition must delete item $i$: for some
    $Y\in\Sol$ with $i\notin Y$,
    $H^{i-1}=Y\sqcup\{i\}\notin\Sol$ and $H^i=Y$.
    For a fixed pair $(i,Y)$ of this form, $H^{i-1}$ has distribution
    $Q_w^{\lam}$ and is independent of $B_i$. Therefore, the probability of
    this transition is
    \[
        \Pr[H^{i-1}=Y\sqcup\{i\},\,H^i=Y]
        =Q_w^{\lam}(Y\sqcup\{i\})(1-p_{i}^{w})
        \le\frac{e^{-\lam w(Y\sqcup\{i\})}}{Z_w^{\lam}}
        \le\frac{e^{-\lam T}}{Z_w^{\lam}}
        =\frac1{\Lambda_w^{\lam}}.
    \]
    There are at most $n|\Sol|$ such pairs, so a union bound gives
    $1/4\le n|\Sol|/\Lambda_w^{\lam}$, which proves the claim.
\end{proof}

We next compute a tilt $\lam\ge0$ satisfying the upper bound in
\cref{lem:tilt-normalizer-bound} up to a constant factor, using the convex
function $f(y)=\ln \Lambda_w^{y/T}$.
A binary search over a bounded interval suffices.
\begin{lemma}
    \label[lemma]{lem:tilt-computation}
    Let $\ell$ be the parameter returned by \cref{lem:popular-weight-class}.
    There is an $\tcO(n)$-time algorithm that,
    using $\cO(\log(n/\eps))$ bits of numerical precision, returns a rational
    number $\lam^*=y^*/T$, where $y^*$ is a number with
    $\cO(\log(n/\eps))$ bits, such that
    \begin{equation*}
        |\Sol|\le \Lambda_w^{\lam^*}\le16n|\Sol|,
        \qquad
        \E_{X\sim Q_w^{\lam^*}}[w(X)]\le2T,
        \qquad
        \lam^*T\le8\ell\kap=\tcO(\ell).
    \end{equation*}
\end{lemma}
\begin{proof}
    Set $v_i:=w_i/T\in(0,1]$ and $y:=\lam T$, and define
    \[
        f(y):=\ln \Lambda_w^{y/T}=y+\sum_{i=1}^n\ln(1+e^{-yv_i}).
    \]
    Direct differentiation gives
    \begin{equation}
        f'(y)=1-\sum_{i=1}^n\frac{v_i}{1+e^{yv_i}}.
        \label{eq:tilt-derivative}
    \end{equation}
    The derivative is increasing and at most $1$, so $f$ is convex.
    The derivative also determines the expected subset weight. Indeed,
    \begin{equation}
        1-f'(y)
        =\sum_{i=1}^n\frac{v_i}{1+e^{yv_i}}
        =\E_{X\sim Q_w^{y/T}}[w(X)]\big/T.
        \label{eq:tilted-mean-weight}
    \end{equation}
    We next bound the location of a minimizer of $f$.
    Set $Y:=8\ell\kap$.
    By \cref{lem:popular-weight-class},
    \[
        \sum_{i:v_i\le1/\ell}v_i<\frac12.
    \]
    Hence, at $y=Y$, the items with $v_i\le1/\ell$ contribute less than $1/4$
    to the sum in \cref{eq:tilt-derivative}.
    For the remaining items, we have
    $v_i/(1+e^{Yv_i})\le v_i e^{-Yv_i}\le e^{-8\kap}/\ell$,
    where the last inequality follows because
    $ve^{-Yv}$ is decreasing in $v$ for $v\ge1/\ell$.
    Since $\kap\ge\log(100n)$, their total contribution is also less
    than $1/4$. Therefore $f'(Y)>1/2>0$.
    Since $f$ is convex, a global minimizer $y_{\min}$ of $f$ over
    $y\ge0$ lies in $[0,Y]$.

    Since $f$ is convex and $f'\le1$, standard binary search on $f'$
    over $[0,Y]$, with absolute evaluation error $1/(32(Y+1))$, finds
    $y^*\in[0,Y]$ such that
    \[
        f(y^*)\le f(y_{\min})+1,
        \qquad f'(y^*)\ge-1.
    \]

    Now, set $\lam^*=y^*/T$.
    Since $f'(y^*)\ge-1$, \cref{eq:tilted-mean-weight} gives
    $\E_{X\sim Q_w^{\lam^*}}[w(X)]\le2T$.
    Also, $f(y^*)-f(y_{\min})\le1$ and \cref{lem:tilt-normalizer-bound} give
    \[
        \Lambda_w^{\lam^*}
        =e^{f(y^*)}
        \le e\,e^{f(y_{\min})}
        \le4en|\Sol|
        <16n|\Sol|.
    \]
    The lower bound follows from \cref{lem:tilt-normalizer-bound}, and
    $\lam^*T=y^*\le Y=8\ell\kap=\tcO(\ell)$.

    Binary search takes $\cO(\log(Y+1))=\cO(\log(n/\eps))$ iterations.
    By \cref{app:tilt-derivative}, each derivative evaluation takes $\tcO(n)$ time
    using $\cO(\log(n/\eps))$ bits of precision. Thus the total running time is
    $\tcO(n)$, and $y^*$ has $\cO(\log(n/\eps))$ bits.
\end{proof}

\subsection{Counting loss and expected subset size}

From now on, let $\ell$ be the parameter returned by
\cref{lem:popular-weight-class}, and let $\lam$ be the tilt returned by
\cref{lem:tilt-computation}. We simplify the notation, writing
$Q_w$, $Z_w$, and $\Lambda_w$ in place of $Q_w^\lam$, $Z_w^\lam$, and
$\Lambda_w^\lam$, respectively. The subscript $w$ indicates that these quantities
are defined with respect to the original item weights. Later, we define the
corresponding quantities with respect to the rounded weights.

We now record two consequences of the tilt guarantees.
First, a bound on tilted probability mass lost among feasible subsets
gives a bound on the fraction of feasible subsets lost.
Second, the tilt bounds the expected number of items selected from any collection
of items whose weights differ by at most a constant factor.

\begin{corollary}
    \label[corollary]{cor:mass-to-count}
    Every feasible subset $X\in\Sol$ satisfies $Q_w(X)\ge1/(16n|\Sol|)$.
    Consequently, for every family $\cD\subseteq\Sol$,
    \[
        |\cD|\big/|\Sol| \le16nQ_w(\cD).
    \]
\end{corollary}

\begin{proof}
    For $X\in\Sol$, the tilt guarantee gives
    $Q_w(X)=e^{\lam(T-w(X))}/\Lambda_w\ge1/\Lambda_w\ge1/(16n|\Sol|)$,
    where the last inequality follows from \cref{lem:tilt-computation}.
    Summing over $X\in\cD$ proves the corollary.
\end{proof}

\begin{corollary}
    \label[corollary]{cor:tilted-class-size}
    For $m\ge1$, let $I_m:=\{i:T/m<w_i\le2T/m\}$.
    Then
    \[
        \E_{X\sim Q_w}[|X\cap I_m|]\le2m.
    \]
\end{corollary}
\begin{proof}
    Since every item in $I_m$ has weight greater than $T/m$,
    \[
        \frac{T}{m}\E_{X\sim Q_w}[|X\cap I_m|]
        \le\sum_{i\in I_m}w_ip_{i}^{w}
        \le\E_{X\sim Q_w}[w(X)]\le2T,
    \]
    where the final inequality follows from \cref{lem:tilt-computation}.
\end{proof}

\section{Local counting tables}
\label{sec:local-tables}

In this section, we introduce the main primitive used by our algorithm, which we
call a \emph{counting table}. Later, we assemble these tables into a tree, where
each node stores a counting table. The root table will be used to define a
family of subsets. The tree then allows us to approximate the size of this
family and draw samples from it. These two operations will later be combined to
approximate the total number of feasible subsets of the original knapsack
instance. We start by defining the common ingredients of a counting table and
then describe the local constructions used at the different types of nodes.

\subsection{Construction parameters}
\label{sec:construction-parameters}

Recall that $\ell\in[2,8n)$ is the popular-weight parameter from
\cref{lem:popular-weight-class} and $\kap=\ceil{\log_2(100n/\eps)}$. Let
$\lam\ge0$ be the tilt returned by \cref{lem:tilt-computation}. Fix a
sufficiently large integer $C_B$. Let $B$ be the smallest power of two
satisfying
\begin{equation}
    B\ge \ell\kap^{C_B}.
    \label{eq:rounding-resolution}
\end{equation}
Set
\[
    S:=T/B,
    \qquad
    \tau:=T/B^2,
    \qquad
    \Delta:=C_B^2 S\kap^2.
\]
The parameters $S$ and $\tau$ determine how finely the weights are rounded:
$\tau$ is the finest rounding spacing used in the construction, while $S$ is the
final rounding spacing. We use $\Delta$ as the threshold for the total rounding
error in the correctness analysis. The following bounds will be used throughout
the construction and analysis. By \cref{lem:tilt-computation}, we have
$\lam T\le 8\ell\kap$. The choice of $B$ gives
\[
    B=\ell\,\poly(\kap)=\tcO(\ell),
    \qquad
    \log B=\cO(\kap).
\]
For sufficiently large $C_B$, these parameter choices also ensure
\begin{equation}
    \frac{\Delta\ell}{T}\le\kap^{-10},
    \qquad
    \lam\Delta\le\kap^{-10},
    \qquad
    \lam S\le\kap^{-10}.
    \label{eq:rounding-scale-bounds}
\end{equation}

\subsection{Weight classes and rounding}
\label{sec:item-rounding}
For each power of two $m\in\{2,4,\ldots,B^2\}$, define the \emph{ordinary weight
    class} $I_{m}$ and its \emph{rounding spacing} $s_m$ by
\[
    I_{m}:=\left\{i\in[n]:\frac{T}{m}<w_i\le\frac{2T}{m}\right\},
    \qquad
    s_m:=\frac{S}{2^{\ceil{(\log_2m)/2}}}.
\]
For each item $i\in I_{m}$, write
\[
    \frac{w_i}{s_m}
    =
    \left\lfloor \frac{w_i}{s_m} \right\rfloor
    +\theta_i,
    \qquad
    \theta_i\in[0,1).
\]
We independently round each ordinary weight $w_i$ to $a_i$ by setting
\[
    a_i=
    \begin{cases}
        s_m\left\lfloor \dfrac{w_i}{s_m} \right\rfloor,
        & \text{with probability }1-\theta_i,\\[1ex]
        s_m\left(\left\lfloor \dfrac{w_i}{s_m} \right\rfloor+1\right),
        & \text{with probability }\theta_i.
    \end{cases}
\]
Thus $a_i=s_m v_i$ for an integer $v_i$. We call $v_i$ the \emph{weight index}
of item $i$.

Items with $w_i\le\tau$ are called \emph{tiny}; let
\[
    I_{\mathrm{tiny}}:=\{i\in[n]:w_i\le\tau\}.
\]
The tiny class together with the ordinary weight classes partitions $[n]$. We
round tiny-item weights independently in a similar way. For each
$i\in I_{\mathrm{tiny}}$, set
\[
    a_i=
    \begin{cases}
        \tau, & \text{with probability } w_i/\tau,\\
        0, & \text{otherwise}.
    \end{cases}
\]
Define
\[
    I_{0}:=\{i\in I_{\mathrm{tiny}}:a_i=0\},
    \qquad
    I_{+}:=\{i\in I_{\mathrm{tiny}}:a_i=\tau\}.
\]
Thus $I_{0}$ and $I_{+}$ partition the tiny items.

All item roundings can be generated in $\tcO(n)$ time. For $X\subseteq[n]$,
define its \emph{rounded subset weight} by
\[
    a(X):=\sum_{i\in X}a_i.
\]
\begin{lemma}
    \label[lemma]{lem:item-rounding}
    The rounded weights satisfy the following properties.
    \begin{enumerate}
        \item Every ordinary item $i\in I_{m}$ satisfies $|a_i-w_i|\le s_m\le S$
            and $a_i\le2w_i$.

        \item Every $a_i$ is a nonnegative integer multiple of $\tau$.

        \item For every fixed $X\subseteq[n]$, the rounding error
            $a(X)-w(X)=\sum_{i\in X}(a_i-w_i)$ is a sum of independent mean-zero
            random variables, each of magnitude at most $S$, and satisfies
            $\Var(a(X)-w(X))\le S^2w(X)/T$.
    \end{enumerate}
\end{lemma}

\begin{proof}
    First consider an ordinary item $i\in I_{m}$. The rounding rule and the
    definition of $s_m$ give $|a_i-w_i|\le s_m\le S$. Moreover, since
    $m\le B^2$, we have
    $s_m=T/(B\,2^{\ceil{(\log_2m)/2}})\le T/(B\sqrt m)\le T/m<w_i$. Therefore,
    $a_i\le w_i+s_m\le2w_i$, proving the first claim.

    For the second claim, since $B$ and $m$ are powers of two with $m\le B^2$,
    we have that $s_m/\tau=B/2^{\ceil{(\log_2m)/2}}$ is a positive integer. Thus
    every ordinary rounded weight is an integer multiple of $\tau$. For tiny
    items, this follows directly from the rounding rule, proving the second
    claim.

    It remains to prove the third claim. For an ordinary item $i\in I_{m}$, the
    rounding rule gives $\E[a_i]=w_i$ and $|a_i-w_i|\le S$. Moreover,
    \[
        \Var(a_i-w_i)
        =
        s_m^2\theta_i(1-\theta_i)
        \le
        \frac{s_m^2}{4}
        \le
        \frac{S^2}{4m}
        \le
        S^2\frac{w_i}{T},
    \]
    where the last inequality uses $w_i>T/m$. For a tiny item
    $i\in I_{\mathrm{tiny}}$, the rounding rule gives $\E[a_i]=w_i$ and
    $|a_i-w_i|\le\tau\le S$. Moreover,
    \[
        \Var(a_i-w_i)
        =
        w_i(\tau-w_i)
        \le
        \tau w_i
        =
        S^2\frac{w_i}{T}.
    \]
    Since all item-rounding choices are independent, for every fixed
    $X\subseteq[n]$, the variables $a_i-w_i$ for $i\in X$ are independent and
    mean zero. Therefore,
    \[
        \Var(a(X)-w(X))
        =
        \sum_{i\in X}\Var(a_i-w_i)
        \le
        S^2\sum_{i\in X}\frac{w_i}{T}
        =
        S^2\frac{w(X)}{T}.
    \]
\end{proof}

\paragraph{Exponential tilting of the rounded instance.}
For a fixed outcome of the item rounding, use the same tilt $\lam$ to define
\[
    Z_a:=\prod_{i=1}^n(1+e^{-\lam a_i}),
    \qquad
    Q_a(X):=\frac{e^{-\lam a(X)}}{Z_a}.
\]
Then $Q_a$ is the exponentially tilted distribution for the rounded weights. As
in \cref{sec:tilted-distribution}, each item $i$ is included independently with
probability $p_{i}^{a}:=1/(1+e^{\lam a_i})$. For any item set $I_u\subseteq[n]$,
define
\[
    \bar k_u
    :=
    \sum_{i\in I_u}p_{i}^{a}
    =
    \E_{X\sim Q_a}[|X\cap I_u|].
\]
Thus $\bar k_u$ is the expected number of items selected from $I_u$ under $Q_a$.
The following bound for ordinary weight classes will help keep the counting
tables compact.
\begin{lemma}
    \label[lemma]{lem:rounded-class-size}
    For every ordinary weight class $I_{m}$, we have $\bar k_m=\cO(m)$.
\end{lemma}

\begin{proof}
    For every ordinary item $i\in I_{m}$, we have
    $p_{i}^{a}\le e^{1/10}p_{i}^{w}$. Indeed, if $a_i\ge w_i$, then
    $p_{i}^{a}\le p_{i}^{w}$. Otherwise, by \cref{lem:item-rounding}, we have
    $w_i-a_i\le S$, which implies
    \[
        \frac{p_{i}^{a}}{p_{i}^{w}}
        =\frac{1+e^{\lam w_i}}{1+e^{\lam a_i}}
        \le e^{\lam(w_i-a_i)}
        \le e^{\lam S}
        \le e^{1/10},
    \]
    where we used $\lam S<1/10$, which follows from
    \cref{eq:rounding-scale-bounds}. By \cref{cor:tilted-class-size}, we have
    $\sum_{i\in I_{m}}p_{i}^{w}\le2m$. Therefore,
    \[
        \bar k_m
        =\sum_{i\in I_{m}}p_{i}^{a}
        \le2e^{1/10}m
        =\cO(m).
    \]
\end{proof}

The counting tables use the rounded weights $a_i$, whereas $\lam$ is chosen
using the original weights $w_i$. To translate bounds under $Q_a$ into bounds on
the number of feasible subsets, we need to compare the normalizers $Z_a$ and
$Z_w$. The next two lemmas give this comparison and the resulting bound on
counting loss.

\begin{lemma}
    \label[lemma]{lem:rounded-normalizer-bound}
    For a sufficiently large absolute constant $C_Z$, we have $Z_a\le C_ZZ_w$
    with probability at least $1-5\cdot10^{-5}$ over the initial item rounding.
\end{lemma}

\begin{proof}
    Let $\delta_i:=a_i-w_i$. By \cref{lem:item-rounding}, the variables
    $\delta_i$ are independent and mean zero, satisfy $|\delta_i|\le S$, and
    have $\E[\delta_i^2]=\Var(\delta_i)\le S^2w_i/T$. For each item $i \in [n]$,
    we have
    \[
        \frac{1+e^{-\lam a_i}}{1+e^{-\lam w_i}}
        =
        \frac{e^{\lam w_i}+e^{\lam(w_i-a_i)}}{1+e^{\lam w_i}}
        =
        (1-p_{i}^{w})+p_{i}^{w}e^{-\lam\delta_i}.
    \]
    Multiplying over all items and using the independence of the rounding gives
    \[
        \E_a\frac{Z_a}{Z_w}
        =
        \prod_i
        \left(
        (1-p_{i}^{w})+p_{i}^{w}\E_a[e^{-\lam\delta_i}]
        \right).
    \]
    By our choice of parameters, \cref{eq:rounding-scale-bounds}, we have
    $|\lam\delta_i|\le\lam S<1/10$. Using $e^x\le1+x+x^2$ for $|x|\le1$ and
    $\E[\delta_i]=0$, we obtain
    $\E_a[e^{-\lam\delta_i}]\le1+\lam^2\E[\delta_i^2]$. Therefore,
    $(1-p_{i}^{w})+p_{i}^{w}\E_a[e^{-\lam\delta_i}] \le1+\lam^2p_{i}^{w}\E[\delta_i^2]$.
    Using $1+x\le e^x$, we conclude
    \[
        \E_a\frac{Z_a}{Z_w}
        \le
        \exp\left(
        \lam^2\sum_ip_{i}^{w}\E[\delta_i^2]
        \right)
        \le
        \exp\left(
        \frac{\lam^2S^2}{T}
        \sum_i w_ip_{i}^{w}
        \right)
        \le
        \exp(2\lam^2S^2)
        \le 2,
    \]
    where the third inequality uses
    $\sum_i w_ip_{i}^{w} =\E_{X\sim Q_w}[w(X)]\le2T$ from
    \cref{lem:tilt-computation}, and the last uses $\lam S<1/10$. Now Markov's
    inequality gives $\Pr[Z_a>C_ZZ_w] \le 2/C_Z$. Choosing $C_Z$ to be a
    sufficiently large absolute constant proves the desired probability bound.
\end{proof}

\begin{lemma}
    \label[lemma]{lem:rounded-mass-to-count}
    Suppose that $ Z_a\le C_ZZ_w$ for some $C_Z\ge1$. Let $\delta\ge0$, and let
    $\cD\subseteq\Sol$ satisfy $a(I)\le T+\delta$ for every $I \in \cD$. Then
    \[
        \frac{|\cD|}{|\Sol|}
        \le
        16C_Z e^{\lam\delta}n\,Q_a(\cD).
    \]
\end{lemma}

\begin{proof}
    Note that $\lam \ge 0$. Hence, for every $I\in\cD$, we have
    $Q_a(I)=e^{-\lam a(I)}/Z_a\ge e^{-\lam(T+\delta)}/Z_a$. Summing over
    $I\in\cD$ gives $|\cD|\le Z_a e^{\lam(T+\delta)}Q_a(\cD)$. Using
    $Z_a\le C_ZZ_w$ and $\Lambda_w=e^{\lam T}Z_w$, we obtain
    $|\cD|\le C_Z e^{\lam\delta}\Lambda_wQ_a(\cD)$. Finally, by
    \cref{lem:tilt-computation}, we have $\Lambda_w\le16n|\Sol|$. Therefore,
    dividing the bound for $|\cD|$ by $|\Sol|$ proves the claim.
\end{proof}

\subsection{Table definitions}
\label{sec:table-definitions}

We first give a high-level overview of the tree construction to provide
intuition for the table definitions. We build the tree of counting tables from
bottom to top. First, we divide the items into weight classes. Within each
ordinary weight class, the construction has two stages: the \emph{fine stage}
and the \emph{coarse stage}.
\begin{itemize}
    \item In the fine stage, we create leaf tables for groups of items with the
        same rounded weight, then repeatedly merge neighboring tables until we
        reach a level with a prescribed number of tables. The tables in this
        stage use two-dimensional indices.
    \item In the coarse stage, we first convert these two-dimensional tables
        into one-dimensional tables with a common spacing for that weight class,
        then continue merging them into a single root table.
\end{itemize}
Once we obtain a root table for each ordinary weight class, we convert each
table to spacing $S$. We also construct a leaf table for $I_{+}$ and convert it
to spacing $S$. Finally, we merge all these tables into a single root table. The
items rounded to zero ($I_{0}$) are kept implicit throughout the construction.

Each node $u$ in the tree corresponds to an item set $I_{u}\subseteq[n]$. The
node also implicitly defines an index-space $\cS_{u}$, an index-mapping
$\pi_{u}:2^{I_{u}}\to\cS_{u}$, and a represented-weight map
$r_{u}:\cS_{u}\to\tau\bZ_{\ge0}$. The precise definitions of these objects
depend on the type of node, and we define them explicitly later. Their roles,
however, are the same throughout the construction. The index-mapping assigns
each subset to an index in the index-space, and the counting table is indexed by
these indices. The represented-weight map assigns a weight to each index, which
serves as the represented weight of every subset assigned to that index. For a
subset $X\subseteq I_{u}$, we denote its represented weight by
\[
    \rho_u(X):=r_u(\pi_u(X))
\]
and denote the difference between its represented weight and its initially
rounded weight by
\[
    E_u(X):=\rho_u(X)-a(X).
\]
At every fine-stage node, we have $\rho_u(X)=a(X)$ and hence $E_u(X)=0$. At
coarse-stage nodes, $\rho_u(X)$ may differ from $a(X)$, but for each fixed
subset $X\subseteq I_u$, we will show that $|E_u(X)|\le\Delta$ with high
probability.

\paragraph{Counting tables.}
To define the entries of the counting table of a node $u$, we consider the
rounded tilted distribution restricted to $I_{u}$: For each subset
$X\subseteq I_{u}$, its probability under the restricted distribution is
\[
    Q_a^u(X)
    :=
    \frac{e^{-\lam a(X)}}{Z_a^u},
    \qquad
    \text{where}
    \qquad
    Z_a^u
    :=
    \prod_{i\in I_{u}}(1+e^{-\lam a_i}).
\]
For a family $\cF\subseteq2^{I_{u}}$ and an index $z\in\cS_{u}$, we denote the
number of subsets in $\cF$ that are mapped to index $z$ at node $u$ by
\[
    N_u^{\cF}(z)
    :=
    \bigl|\{X\in\cF:\pi_{u}(X)=z\}\bigr|.
\]
We then define the \emph{normalized count} of each index $z$ at node $u$ by
\begin{equation}
    \label{eq:normalized-count}
    q_u^{\cF}(z)
    :=
    \frac{e^{-\lam r_u(z)}}{Z_a^u}N_u^{\cF}(z)
    =
    \sum_{\substack{X\in\cF\\ \pi_{u}(X)=z}}
    Q_a^u(X)e^{-\lam E_u(X)}.
\end{equation}

We store the normalized count $q_u^{\cF}(z)$ rather than the exact count
$N_u^{\cF}(z)$. This allows us to directly analyze the $Q_a^u$-probability mass
of the subsets assigned to each index. Indeed, when the errors $E_u(X)$ are
small for the subsets assigned to index $z$, the normalized count $q_u^{\cF}(z)$
is close to their $Q_a^u$-probability mass. This allows us to later bound the
count loss caused by discarding certain indices using the probability-to-count
conversion in \cref{lem:rounded-mass-to-count}.

Notice that the quantity $q_u^{\cF}(z)$ need not have an exact finite
representation. Therefore, each counting table stores a multiplicative
approximation $\widetilde q_u(z)$ to this quantity. The following definition
formalizes this approximation.
\begin{definition}[Counting table]
    For a node $u$, a family $\cF\subseteq2^{I_{u}}$, and $h\ge0$, an
    $(h,\cF)$-counting table is a data structure indexed by $\pi_u(\cF)$, with
    nonnegative $\cO(\kap)$-bit entries $\widetilde q_u(z)$ satisfying
    \begin{equation*}
        e^{-h}q_u^{\cF}(z)
        \le
        \widetilde q_u(z)
        \le
        e^h q_u^{\cF}(z),
        \qquad
        \forall z\in\pi_u(\cF).
    \end{equation*}
\end{definition}
Throughout the construction, let $\nu\le \eps/1000$ be a sufficiently small
inverse-polynomial quantity, whose precise value is specified in
\cref{app:numerical-parameters}. We use $\nu$ as an upper bound on the
accumulated multiplicative error parameter $h$ of the counting tables.

\paragraph{Window restriction and pruning.}
To keep the counting tables compact, we do not keep every index that reaches a
node. After forming the table at a node, we select only a prescribed set of
indices and discard the others. We call this process \emph{restriction}, and
there are two types of restriction:
\begin{itemize}
    \item \emph{Pruning}: Let $C_A>0$ be a sufficiently large constant and set
        $\zeta:=(\eps/n)^{C_A}$. At every node, we select only indices
        $z \in \cS_u$ whose computed normalized count $\widetilde q_u(z)$ is at
        least $2\zeta$. This prevents small exact normalized counts from causing
        large relative errors when the table entries are computed with finite
        precision. We discuss this in more detail below.
    \item \emph{Window restriction}: Given a prescribed index window
        $\cW_u \subseteq \cS_u$ for node $u$, we keep only the indices in that
        window. Each window is chosen to contain the corresponding indices of
        almost all feasible solutions. We apply this restriction only at
        fine-stage nodes and at the leaf for $I_+$\footnote{One could further
            use window restriction at other nodes and thereby reduce the size of
            some intermediate convolutions. This could improve the running time, but
            does not change the asymptotic running-time bound proved here, so we do
            not optimize this step further.}.
\end{itemize}
These restrictions are chosen so that the subsets discarded during the
construction have only a small total probability mass under $Q_a$ (see
\cref{lem:discarded-mass}). We distinguish the subsets before and after
restriction as follows:
\begin{itemize}
    \item The \emph{input family} $\cG_u\subseteq2^{I_{u}}$ consists of the
        subsets that survive up to node $u$ \emph{before} the restriction at
        $u$.

    \item The \emph{selected family} $\cF_u\subseteq\cG_u$ consists of the
        subsets that remain \emph{after} the restrictions. We also call
        $\cR_{u}=\pi_u(\cF_{u})\subseteq\cS_{u}$ the set of \emph{selected
            indices}.
\end{itemize}
Their explicit definitions depend on the type of node and will be provided
later. However, in all cases,
\[
    \cR_{u}:=\{z\in\cJ_u:\widetilde q_u(z)\ge2\zeta\},
    \qquad
    \cF_{u}:=\{X\in\cG_{u}:\pi_u(X)\in\cR_{u}\},
\]
where, as we discussed above, $\cJ_u=\cW_u$ at nodes with window restriction,
and $\cJ_u=\pi_u(\cG_u)$ otherwise.

We discuss pruning in more detail. Let $\psi\le\zeta/4$ be a sufficiently small
inverse-polynomial quantity, whose precise value is specified in
\cref{app:numerical-parameters}. The parameter $\psi$ serves as the additive
numerical tolerance when computing each counting-table entry. The following
lemma shows that pruning converts this additive error into a small
multiplicative error for every selected index. It also shows that discarded
indices have small exact normalized counts and therefore contribute only a small
$Q_a^u$-mass.

\begin{lemma}
    \label[lemma]{lem:table-pruning}
    Fix a node $u$ and a finite index set $\cJ_u\subseteq\cS_u$. Suppose that,
    for every $z\in\cJ_u$, we have entries $b_u(z)$ and $\widetilde q_u(z)$
    satisfying $e^{-h}q_u^{\cG_{u}}(z) \le b_u(z) \le e^h q_u^{\cG_{u}}(z)$,
    where $0\le h\le1/4$, and $|\widetilde q_u(z)-b_u(z)|\le\psi$. Let
    \[
        \cR_{u}:=\{z\in\cJ_u:\widetilde q_u(z)\ge2\zeta\},
        \qquad
        \cF_{u}:=\{X\in\cG_{u}:\pi_u(X)\in\cR_{u}\}.
    \]
    Then $\cR_{u}=\pi_u(\cF_{u})$, and the entries $\widetilde q_u(z)$ indexed
    by $\cR_u$ form an $(h+4\psi/\zeta,\cF_u)$-counting table. Moreover,
    \begin{enumerate}
        \item \label{item:pruning-count-bounds}
            Every selected index $z\in\cR_{u}$ satisfies
            $q_u^{\cF_{u}}(z)\ge\zeta$, while every $z\in\cJ_u\setminus\cR_{u}$
            satisfies $q_u^{\cG_{u}}(z)<6\zeta$.

        \item \label{item:pruning-mass-loss}
            For any $\delta>0$, the $Q_a^u$-mass removed by pruning among
            subsets $X$ with $|E_u(X)|\le\delta$ is at most
            $6e^{\lam\delta}|\cJ_u|\zeta$.
    \end{enumerate}
\end{lemma}
\begin{proof}
    We first show $\cR_{u}=\pi_u(\cF_{u})$ and the first part of
    \cref{item:pruning-count-bounds}. Note that $\cR_{u}\supseteq\pi_u(\cF_{u})$
    is immediate by the definition of $\cF_{u}$. Consider a selected index
    $z\in\cR_{u}$. Since $\widetilde q_u(z)\ge2\zeta$ and
    $|\widetilde q_u(z)-b_u(z)|\le\psi\le\zeta/4$, we have $b_u(z)\ge7\zeta/4$.
    Using $b_u(z)\le e^h q_u^{\cG_{u}}(z)$ and $h\le1/4$, we have
    \[
        q_u^{\cG_{u}}(z)\ge e^{-1/4}(7\zeta/4)> \zeta >0.
    \]
    Hence every selected index is attained by some subset in $\cG_{u}$, so
    $\cR_{u} \subseteq \pi_u(\cF_{u})$. Moreover, the restriction keeps all
    subsets assigned to a selected index, and therefore
    $q_u^{\cF_{u}}(z)=q_u^{\cG_{u}}(z)>\zeta$.

    We next prove the multiplicative approximation guarantee. Since
    $b_u(z)\ge7\zeta/4$, we have
    \[
        \left|
        \frac{\widetilde q_u(z)}{b_u(z)}-1
        \right|
        \le
        \frac{4\psi}{7\zeta}.
    \]
    Since $4\psi/(7\zeta)\le1/7$ and $e^{-7x}\le1-x\le1+x\le e^{7x}$ for
    $0\le x\le1/7$, we have
    $e^{-4\psi/\zeta}b_u(z)\le\widetilde q_u(z) \le e^{4\psi/\zeta}b_u(z)$.
    Combining this with the multiplicative approximation guarantee for $b_u(z)$
    and the identity $q_u^{\cF_u}(z)=q_u^{\cG_u}(z)$ gives
    $e^{-(h+4\psi/\zeta)}q_u^{\cF_{u}}(z)\le\widetilde q_u(z) \le e^{h+4\psi/\zeta}q_u^{\cF_{u}}(z)$.
    Thus the selected entries form the desired counting table.

    For the remaining part of \cref{item:pruning-count-bounds}, fix an index
    $z\in\cJ_u\setminus\cR_{u}$ discarded by pruning. Then
    $\widetilde q_u(z)<2\zeta$, so $b_u(z)<2\zeta+\psi\le9\zeta/4$. Hence,
    $q_u^{\cG_{u}}(z)\le e^h b_u(z)<e^{1/4}(9\zeta/4)<6\zeta$.

    Finally, for \cref{item:pruning-mass-loss}, fix an index
    $z\in\cJ_u\setminus\cR_{u}$ discarded by pruning and consider subsets $X$
    assigned to $z$ with $|E_u(X)|\le\delta$. Since $E_u(X)=r_u(z)-a(X)$, we
    have $a(X)\ge r_u(z)-\delta$, and therefore
    $Q_a^u(X)=e^{-\lam a(X)}/Z_a^u \le e^{\lam\delta}e^{-\lam r_u(z)}/Z_a^u$.
    Summing $Q_a^u(X)$ over all such subsets gives
    \[
        \sum_{\substack{X\in\cG_{u}\\
                \pi_u(X)=z,\ |E_u(X)|\le\delta}}
        Q_a^u(X)
        \le
        e^{\lam\delta}
        \frac{e^{-\lam r_u(z)}}{Z_a^u}
        N_u^{\cG_{u}}(z)
        =
        e^{\lam\delta}q_u^{\cG_{u}}(z)
        <
        6e^{\lam\delta}\zeta,
    \]
    by the bound $q_u^{\cG_u}(z)<6\zeta$ proved above. There are at most
    $|\cJ_u|$ discarded indices, so their total $Q_a^u$-mass is at most
    $6e^{\lam\delta}|\cJ_u|\zeta$.
\end{proof}

\subsection{Shared preprocessing}
\label{sec:table-preprocessing}

All tables use the same tilted inclusion probabilities
$p_{i}^{a}=1/(1+e^{\lam a_i})$. Once the initial item rounding is fixed, we
therefore precompute approximations to these probabilities. We also prepare
several query routines needed to construct the tables efficiently. These
procedures are not part of the main algorithmic ideas, so we defer their proofs
to the appendix.

Let $\eta\le\psi$ be a sufficiently small inverse-polynomial quantity that
bounds the numerical error in the preprocessing probabilities. Its precise value
is specified in \cref{app:numerical-parameters}. The first preprocessing
computes approximations to the tilted inclusion probabilities $p_{i}^{a}$ and to
$\ln Z_a$. The preprocessing also supports efficient evaluation of the binomial
probabilities needed at the leaf nodes.

\begin{lemma}
    \label[lemma]{lem:tilt-preprocessing}
    In $n\poly(\kap)$ time, we can compute an $\cO(\kap)$-bit nonnegative number
    $\widetilde p_i^a$ such that $|\widetilde p_i^a-p_{i}^{a}|\le\eta$ for every
    $i\in[n]$. We can also compute an $\cO(\kap)$-bit number $\widetilde L_a$
    satisfying $|\widetilde L_a-\ln Z_a|\le\eta$. All computations use
    $\cO(\kap)$-bit arithmetic.
\end{lemma}

\begin{proof}
    The proof is given in \cref{app:bernoulli-evaluation}.
\end{proof}

\begin{lemma}
    \label[lemma]{lem:binomial-evaluation}
    After \cref{lem:tilt-preprocessing}, for any $i\in[n]$ and integers
    $0\le k\le M\le n$, we can compute in $\poly(\kap)$ time a nonnegative
    $\cO(\kap)$-bit number $\widetilde q$ satisfying
    \[
        \left|
        \widetilde q-
        \binom{M}{k}(p_{i}^{a})^k(1-p_{i}^{a})^{M-k}
        \right|
        \le\eta.
    \]
\end{lemma}

\begin{proof}
    The proof is given in \cref{app:bernoulli-evaluation}.
\end{proof}

The second preprocessing allows us to efficiently approximate some means used to
compute the windows. Fix a nonempty ordinary class $I_{m}$. For an interval
$[b,b+d)$ of weight indices $v_i = a_i/s_m$, define
\[
    \bar k(b,d)
    :=
    \sum_{\substack{i\in I_{m}\\ b\le v_i<b+d}}
    p_i^a,
    \qquad
    \bar\sigma(b,d)
    :=
    \sum_{\substack{i\in I_{m}\\ b\le v_i<b+d}}
    (v_i-b)p_i^a.
\]
These quantities serve as the centers of the windows. The following prefix-sum
preprocessing allows us to approximate them without rescanning the items.

\begin{lemma}
    \label[lemma]{lem:window-center-queries}
    Fix a nonempty ordinary class $I_{m}$, and let $U_m$ be the smallest integer
    interval containing all weight indices $v_i = a_i/s_m$ for $i\in I_{m}$,
    possibly extended so that $|U_m|$ is a power of two. After
    \cref{lem:tilt-preprocessing}, in $\tcO(|I_{m}|+|U_m|)$ additional
    preprocessing time, we can support queries for any interval
    $[b,b+d)\subseteq U_m$. Each query computes $\cO(\kap)$-bit numbers
    $\widetilde{k}(b,d)$ and $\widetilde{\sigma}(b,d)$ in $\poly(\kap)$ time
    such that $|\widetilde{k}(b,d)-\bar k(b,d)| \le \eta |I_{m}|$ and
    $|\widetilde{\sigma}(b,d)- \bar\sigma(b,d)| \le \eta d|I_{m}|$.
\end{lemma}
\begin{proof}
    The proof is given in \cref{app:window-centers}.
\end{proof}

\subsection{Window approximation}
The index windows introduced in this section are centered using the expectations
$\bar k(b,d)$ and $\bar\sigma(b,d)$ under $Q_a$. These expectations need not
have exact finite representations. To simplify the presentation, we define the
windows using the exact expectations, as if they were available exactly. In the
implementation, we instead use mean approximations obtained from
\cref{lem:tilt-preprocessing} at leaves and \cref{lem:window-center-queries} at
nonleaf fine-stage nodes, and round the window endpoints outward. The following
lemma shows that this changes each window by only a constant number of indices
in each coordinate and does not affect the asymptotic window-size or
concentration bounds.

\begin{lemma}
    \label[lemma]{lem:window-approximation}
    For each prescribed window, using the approximations from
    \cref{lem:tilt-preprocessing} at leaves and \cref{lem:window-center-queries}
    at nonleaf fine-stage nodes, we can compute an approximate window in
    $\poly(\kap)$ time using $\cO(\kap)$-bit arithmetic. The computed window
    contains the corresponding prescribed window and differs from it by only a
    constant number of indices in each coordinate.
\end{lemma}
\begin{proof}
    The proof is given in \cref{app:window-endpoints}.
\end{proof}

\subsection{Local table construction}

We now discuss how the counting table at each type of node is constructed. For
each construction at a node $u$, we specify the input family $\cG_u$,
index-space $\cS_u$, index-mapping $\pi_u$, and represented-weight map $r_u$;
derive the corresponding exact normalized counts $q_u^{\cG_u}$; specify the
restrictions and selected family $\cF_u$; and show that the resulting table can
be computed with the required accuracy and running time.

\subsubsection{Leaf tables}
\label{sec:leaf-tables}
Within each nonempty ordinary weight class, we group items with the same rounded
weight to form the leaves. Fix an ordinary weight class $I_m$ and a leaf $g$ in
this class, and let $I_g\subseteq I_m$ be its item set. All items in $I_{g}$
have the same rounded weight $a_g=s_mv$ for some weight index $v$.

At a leaf, we regard every subset of $I_{g}$ as initially available and define
the input family $\cG_g:=2^{I_{g}}$. We define the index-space, index-mapping,
and represented-weight map by
\[
    \cS_g:=\{0,\ldots,|I_g|\},
    \qquad
    \pi_g(X)=|X|,
    \qquad
    r_g(k)=ka_g.
\]
By \cref{lem:item-rounding}, $a_g$ is a multiple of $\tau$, so
$r_g(k)\in\tau\bZ_{\ge0}$ as required. Note that the counting table is indexed
by subset size, and the represented weight of each subset is exactly its rounded
weight; that is, $\rho_g(X) = a(X)$.

With these definitions, we analyze the exact normalized counts of the input
family $\cG_g$. For every index $k\in\cS_g$, the number of subsets in $\cG_g$
that are mapped to index $k$ is
\[
    N_g^{\cG_g}(k)
    =
    |\{X\subseteq I_{g}:\pi_g(X)=k\}|
    =
    \binom{|I_g|}{k}.
\]
Moreover, every item $i\in I_{g}$ has the same inclusion probability under
$Q_a$, namely $p_i^a=1/(1+e^{\lam a_i})=1/(1+e^{\lam a_g})=:p_g$. Since
$Z_a^g=(1+e^{-\lam a_g})^{|I_g|}$, the normalized count of $k \in \cS_g$ is thus
\[
    q_g^{\cG_g}(k)
    =
    \frac{e^{-\lam r_g(k)}}{Z_a^g}N_g^{\cG_g}(k)
    =
    \frac{e^{-\lam ka_g}}
    {(1+e^{-\lam a_g})^{|I_g|}}
    \binom{|I_g|}{k}
    =
    \binom{|I_g|}{k}p_g^k(1-p_g)^{|I_g|-k}.
\]
Equivalently, it is exactly the probability that a binomial random variable with
parameters $|I_g|$ and $p_g$ takes value $k$.

\paragraph{Window.}
Since leaf indices correspond to subset sizes, we center the window at the
expected subset size $\bar k_g=|I_g|p_g$ under $Q_a^g$. Define the index window
for $g$ by
\begin{equation}
    \label{eq:leaf-window}
    \cW_{g}
    :=
    \left\{k\in\cS_{g}:
    |k-\bar k_g|\le \gamma_g\right\},
    \qquad
    \text{where}
    \qquad
    \gamma_g
    :=
    C_B^2\bigl(\sqrt{(\bar k_g+1)\kap}+\kap\bigr).
\end{equation}
The following lemma gives both the concentration guarantee and a bound on the
number of indices in the window.
\begin{lemma}
    \label[lemma]{lem:leaf-window-bounds}
    For $X\sim Q_a^g$, we have
    $\Pr[\pi_g(X)\notin\cW_{g}] \le e^{-\Omega(C_B^2\kap)}$. Moreover,
    $|\cW_{g}| = \tcO(1+\sqrt{\bar k_g})$.
\end{lemma}
\begin{proof}
    Let $K_g=\sum_{i\in I_{g}}X_i$, where the $X_i$ are independent Bernoulli
    random variables with success probability $p_g$. Then $\E [X_i - p_g] = 0$,
    $|X_i-p_g|\le1$, and $\Var(K_g)=\sum_{i\in I_{g}}p_g(1-p_g)\le\bar k_g$. By
    \cref{thm:bernstein}, we obtain
    \[
        \Pr[\pi_g(X)\notin\cW_g]
        =\Pr[|K_g-\bar k_g|>\gamma_g]
        \le e^{-\Omega(C_B^2\kap)}.
    \]
    Lastly, the number of integers in $\cW_{g}$ is at most $2\gamma_g+\cO(1)$,
    which is $\tcO(1+\sqrt{\bar k_g})$.
\end{proof}

\paragraph{Construction.}
We now construct the counting tables for \emph{all} leaves in the ordinary
weight classes. We first perform shared preprocessing to compute approximate
tilted inclusion probabilities $\widetilde p_i^a$. For each ordinary weight
class $I_m$ and each leaf $g$ in that class, we use $\widetilde p_g$ to
approximate its expected subset size $\bar k_g$ and compute the window
$\cW_{g}$. We then compute the approximations $\widetilde q_g(k)$ for all
$k\in\cW_{g}$ and apply pruning; that is, our selected indices are defined as
$\cR_g=\{k\in\cW_g:\widetilde q_g(k)\ge2\zeta\}$.

\begin{lemma}
    \label[lemma]{lem:leaf-table}
    After the shared preprocessing of \cref{lem:tilt-preprocessing}, for every
    leaf $g$, we can compute a $(4\psi/\zeta,\cF_g)$-counting table indexed by
    $\cR_g$ in $\tcO(1+\sqrt{\bar k_g})$ time.
\end{lemma}

\begin{proof}
    If $|I_g|=0$, we return the exact table with the single entry
    $\widetilde q_g(0)=1$. Indeed, $\cG_g=\{\varnothing\}$ and $\cW_g=\{0\}$.
    Since $1>2\zeta$, this entry survives pruning, so $\cF_g=\cG_g$ and the
    claim follows immediately.

    Suppose $|I_g|>0$. Let $\widetilde p_g$ be the approximation to $p_g$
    obtained from \cref{lem:tilt-preprocessing}. Set
    $\widetilde{k}_g:=|I_g|\widetilde p_g$. By \cref{lem:window-approximation},
    we can compute the implemented window $\cW_{g}$ from $\widetilde{k}_g$ in
    $\poly(\kap)$ time. It differs from the ideal window by only $\cO(1)$
    indices, so \cref{lem:leaf-window-bounds} gives
    $|\cW_{g}|=\tcO(1+\sqrt{\bar k_g})$. For each $k\in\cW_{g}$,
    \cref{lem:binomial-evaluation} computes $\widetilde q_g(k)$ in $\poly(\kap)$
    time with $|\widetilde q_g(k)-q_g^{\cG_g}(k)|\le\eta\le\psi$. Therefore,
    computing these entries and applying pruning takes
    $\cO(|\cW_g|\poly(\kap))=\tcO(1+\sqrt{\bar k_g})$ time. Finally,
    \cref{lem:table-pruning} with $\cJ_g=\cW_g$, $b_g(k)=q_g^{\cG_g}(k)$, and
    $h=0$ shows that the selected entries form a $(4\psi/\zeta,\cF_g)$-counting
    table.
\end{proof}

\subsubsection{Fine-stage tables}
\label{sec:fine-stage}

Fix a nonempty ordinary weight class $I_{m}$. Recall that, starting from the
leaf tables, we repeatedly merge two tables to form a parent table. Each
fine-stage node $u$ will correspond to an integer interval $[b,b+d)$ such that
every item in $I_{u}$ has weight index $v_i=a_i/s_m$ lying in this interval.
More specifically, a node covering an interval of width $1$ is a leaf, which may
be empty if there is no item with that weight index. A nonleaf fine-stage node
merges the tables of two children covering consecutive intervals: if the
children cover $[b,b+e)$ and $[b+e,b+d)$, then the parent covers their union
$[b,b+d)$. For a node $u$ that corresponds to the interval $[b,b+d)$, we say
that $u$ \emph{covers} $[b,b+d)$.

\paragraph{Fine-stage indices.}
Fine-stage nodes use two-dimensional indices that record the \emph{subset size}
and \emph{residual index}. Fix a fine-stage node $u$ that covers the interval
$[b,b+d)$. For every $X\subseteq I_{u}$, define
\[
    k(X):=|X|,
    \qquad
    \sigma(X):=\sum_{i\in X}(v_i-b).
\]
The index-space, index-mapping, and represented-weight map of $u$ are
\[
    \cS_u:= \bZ_{\geq 0}^2,
    \qquad
    \pi_u(X):=(k(X),\sigma(X)),
    \qquad
    r_u(k,\sigma):=s_m(bk+\sigma).
\]
The represented-weight map is well defined since
$s_m = S/2^{\lceil(\log_2 m)/2\rceil} = B\tau/2^{\lceil(\log_2 m)/2\rceil}$ is a
multiple of $\tau$. Note that the index $(k,\sigma)$ determines the integer
index $bk+\sigma$ of the represented weight at spacing $s_m$. Moreover, for
every $X\subseteq I_{u}$, the represented weight of $X$ is
\[
    \rho_u(X) = r_u(\pi_u(X))
    =
    s_m\left(b|X|+\sum_{i\in X}(v_i-b)\right)
    =
    s_m\sum_{i\in X}v_i
    =
    a(X).
\]

As mentioned above, we also regard each leaf as a fine-stage node. A leaf with
weight index $v$ covers the interval $[v,v+1)$, so $\sigma(X)=0$ for every
subset $X$. Thus, we identify its subset-size index $k$ with the fine-stage
index $(k,0)$, whose represented weight is $s_mvk$. Consequently, throughout the
fine stage, the error in the represented weight is zero:
$E_u(X)=\rho_u(X)-a(X)=0$.

\paragraph{Fine-stage merge rule.}
Suppose $u$ has children $L$ and $R$ that cover the intervals $[b,b+e)$ and
$[b+e,b+d)$, respectively. The input family at $u$ consists of all unions of
subsets selected by its two children:
\begin{equation*}
    \cG_u
    :=
    \{X_L\sqcup X_R:
    X_L\in\cF_L,\;
    X_R\in\cF_R\}.
\end{equation*}
The index definitions in fine-stage nodes induce the following merge rule: For
child indices $(k_L,\sigma_L)\in\cR_L$ and $(k_R,\sigma_R)\in\cR_R$, we merge
them into the parent index $(k,\sigma)\in\cS_u$ defined by
\begin{equation}
    \label{eq:fine-merge}
    k=k_L+k_R,
    \qquad
    \sigma=\sigma_L+\sigma_R+ek_R.
\end{equation}
Indeed, the subset sizes add. For the residual index, we note that the interval
covered by $R$ starts at $b+e$, whereas the interval covered by $u$ starts at
$b$. Hence each selected right-child item contributes an additional $e$ to the
parent residual index. Moreover, by the merge rule, the represented weights are
additive:
\[
    r_u(k,\sigma)
    =
    s_m\bigl(b(k_L+k_R)+\sigma_L+\sigma_R+ek_R\bigr)
    =
    r_L(k_L,\sigma_L)+r_R(k_R,\sigma_R).
\]

We now analyze the exact normalized counts of $u$ with respect to $\cG_u$. For
every $(k,\sigma)\in\cS_u$, we have
\begin{align}
    N_u^{\cG_u}(k,\sigma)
    &=\sum_{\substack{
            (k_L,\sigma_L)\in\cR_L,\,
            (k_R,\sigma_R)\in\cR_R\\
            k_L+k_R=k,\,
            \sigma_L+\sigma_R+ek_R=\sigma}}
    N_L^{\cF_{L}}(k_L,\sigma_L)
    N_R^{\cF_{R}}(k_R,\sigma_R),\notag\\
    q_u^{\cG_u}(k,\sigma)
    &=\sum_{\substack{
            (k_L,\sigma_L)\in\cR_L,\,
            (k_R,\sigma_R)\in\cR_R\\
            k_L+k_R=k,\,
            \sigma_L+\sigma_R+ek_R=\sigma}}
    q_L^{\cF_{L}}(k_L,\sigma_L)
    q_R^{\cF_{R}}(k_R,\sigma_R).
    \label{eq:fine-convolution}
\end{align}
The first identity follows from the definition of the input family at $u$ and
the disjointness of the child item sets. The second identity follows from
$Z_a^u=Z_a^LZ_a^R$, which holds by disjointness, and the additivity of
represented weights for every pair of child indices satisfying
\cref{eq:fine-merge}.

\paragraph{Fine-stage window.}
For a nonleaf fine-stage node $u$ covering $[b,b+d)$, recall that $\bar k_u$ is
the expected subset size in $I_u$ under $Q_a^u$. Define the expected residual
index by
\[
    \bar\sigma_u:=\sum_{i\in I_u}(v_i-b)p_i^a.
\]
We define the index window of $u$ by
\begin{equation}
    \label{eq:fine-window}
    \cW_{u}
    :=
    \{(k,\sigma)\in\cS_{u}:
    |k-\bar k_u|\le\gamma_u,\;
    |\sigma-\bar\sigma_u|\le d\gamma_u\},\qquad
    \text{where}\qquad
    \gamma_u:=C_B^2\bigl(\sqrt{(\bar k_u+1)\kap}+\kap\bigr).
\end{equation}
Leaves retain the cardinality window in \cref{eq:leaf-window}, with $k$
identified with $(k,0)$. The following lemma shows that the index lies in this
window with high probability and bounds the number of indices in the window.
\begin{lemma}
    \label[lemma]{lem:fine-window-bounds}
    For $X\sim Q_a^u$, we have
    $\Pr[\pi_u(X)\notin\cW_{u}] \le e^{-\Omega(C_B^2\kap)}$. Moreover,
    $|\cW_{u}|=\tcO(d(\bar k_u+1))$.
\end{lemma}
\begin{proof}
    Let $X\sim Q_a^u$. Under $Q_a^u$, each item is selected independently with
    probability $p_i^a$. The two coordinates $k(X)$ and $\sigma(X)$ have
    expectations $\bar k_u$ and $\bar\sigma_u$, respectively.

    For $k(X)$, each summand in $k(X)-\bar k_u$ has mean zero and absolute value
    at most $1$, and the sum of the variances is at most $\bar k_u$. Hence, by
    Bernstein's inequality in \cref{thm:bernstein},
    \[
        \Pr[|k(X)-\bar k_u|>\gamma_u]
        \le
        2\exp\left(
        -\Omega\left(
        \frac{\gamma_u^2}{\bar k_u+\gamma_u}
        \right)
        \right)
        =
        e^{-\Omega(C_B^2\kap)}.
    \]
    Indeed, since $\gamma_u\ge C_B^2\kap$ and $\gamma_u^2/\bar k_u\ge C_B^4\kap$
    when $\bar k_u>0$, we have
    \[
        \frac{\gamma_u^2}{\bar k_u+\gamma_u}
        \ge
        \frac12\min\left\{\frac{\gamma_u^2}{\bar k_u},\gamma_u\right\}
        =
        \Omega(C_B^2\kap).
    \]
    The case $\bar k_u=0$ is immediate.

    For $\sigma(X)$, each summand in $\sigma(X)-\bar\sigma_u$ has mean zero and
    absolute value at most $d$, and the sum of the variances is at most
    $d^2\bar k_u$. Hence, by Bernstein's inequality,
    \[
        \Pr[|\sigma(X)-\bar\sigma_u|>d\gamma_u]
        \le
        2\exp\left(
        -\Omega\left(
        \frac{d^2\gamma_u^2}
        {d^2\bar k_u+d^2\gamma_u}
        \right)
        \right)
        =
        e^{-\Omega(C_B^2\kap)}.
    \]

    A union bound gives $\Pr[\pi_u(X)\notin\cW_{u}]\le e^{-\Omega(C_B^2\kap)}$.
    Finally, the number of two-dimensional integer indices in the window
    satisfies
    $|\cW_{u}|\le(2\gamma_u+\cO(1))(2d\gamma_u+\cO(1)) =\tcO(d(\bar k_u+1))$.
\end{proof}

\paragraph{Fine-stage construction.}
We now construct the counting table for a nonleaf fine-stage node $u$ from the
tables of its children $L$ and $R$. Recall the normalized count identity in
\cref{eq:fine-convolution}. After reindexing each right-child index
$(k_R,\sigma_R)$ as $(k_R,\sigma_R+ek_R)$, the exact normalized counts of
$\cG_u$ are given by an ordinary two-dimensional convolution. Thus, we obtain
approximations to the normalized counts by convolving the two computed child
tables. Let $b_u$ be the two-dimensional convolution array of the left-child
table and the reindexed right-child table, using the smallest rectangular range
that contains all possible sums of their indices. If either child table is
empty, let $b_u$ be empty. Throughout, $|b_u|$ denotes the number of stored
entries in the array, including zero entries. Using the floating-point
convolution, we compute $\widetilde q_u(z)$ approximating $b_u(z)$ for every
index $z$ in the convolution array. We next use the shared prefix-sum
preprocessing to approximate $\bar k_u$ and $\bar\sigma_u$. These approximations
determine an implemented window $\cW_{u}$. Finally, we select only the indices
in $\cW_{u}$ whose computed normalized count is at least $2\zeta$; that is,
$\cR_{u} = \{ z\in\cW_{u} : \widetilde q_u(z) \ge 2\zeta \}$.
\begin{lemma}
    \label[lemma]{lem:fine-merge}
    Suppose the preprocessing of \cref{lem:window-center-queries} has been
    performed for $I_{m}$. Suppose we have $(h_L,\cF_L)$- and
    $(h_R,\cF_R)$-counting tables indexed by $\cR_L$ and $\cR_R$, respectively.
    Suppose $h_L+h_R\le1/4$ and $|b_u|=\poly(n/\eps)$. Then we can compute an
    $(h_L+h_R+4\psi/\zeta,\cF_u)$-counting table indexed by $\cR_{u}$ in
    $\tcO(1+|\cR_L|+|\cR_R|+|b_u|)$ time. Moreover,
    $|\cR_{u}|\le \min\{|b_u|,|\cW_{u}|\}$.
\end{lemma}
\begin{proof}
    If either child table is empty, then the corresponding selected family is
    empty, and hence $\cG_u=\varnothing$. In this case, we return the empty
    table, for which all claims hold trivially.

    Assume both child tables are nonempty. Since the represented weights equal
    the rounded subset weights throughout the fine stage, the total mass of the
    exact normalized counts over indices in $\cR_L$ satisfies
    $\sum_{x\in\cR_L}q_L^{\cF_L}(x) =Q_a^L(\cF_L)\le1$. By the approximation
    guarantee, the total mass of the left-child counting table satisfies
    $\sum_{x\in\cR_L}\widetilde q_L(x) \le e^{h_L}Q_a^L(\cF_L) \le e^{1/4}=\cO(1)$.
    Similarly, the total mass of the right-child counting table is $\cO(1)$ and
    $|b_u| = \poly(n/\eps)$ by assumption. Using FFT with additive error $\psi$,
    we can compute nonnegative $\cO(\kap)$-bit entries $\widetilde q_u(z)$ such
    that $|\widetilde q_u(z)-b_u(z)|\le\psi$ for every index $z$ in the
    convolution array in $\tcO(|b_u|)$ time. For every index $z$ outside the
    convolution array, no pair of selected child indices produces $z$. Thus
    $q_u^{\cG_u}(z)=0$, and we set $b_u(z)=\widetilde q_u(z)=0$.

    We next compute the window $\cW_{u}$. By \cref{lem:window-center-queries},
    the approximations $\widetilde{k}_u$ and $\widetilde{\sigma}_u$ to
    $\bar k_u$ and $\bar \sigma_u$ can be obtained in $\poly(\kap)$ time by
    querying the interval covered by $u$. Indeed, the interval covered by $u$ is
    the union of the two consecutive intervals covered by its children. By
    \cref{lem:window-approximation}, these approximations determine an
    implemented window in $\poly(\kap)$ time that contains the ideal window of
    \cref{eq:fine-window} and differs from it by only a constant number of
    integer values in each coordinate.

    Finally, we scan the convolution array, keeping only indices in $\cW_u$
    whose computed normalized counts are at least $2\zeta$. This applies both
    window restriction and pruning and yields $\cR_u$.

    For correctness, by the guarantees of the child counting tables and
    \cref{eq:fine-convolution}, the convolution array $b_u$ satisfies
    $e^{-(h_L+h_R)}q_u^{\cG_u}(z)\le b_u(z) \le e^{h_L+h_R}q_u^{\cG_u}(z)$ for
    every $z\in\cS_u$. By \cref{lem:table-pruning} with $\cJ_u=\cW_{u}$ and
    $h=h_L+h_R$, we conclude that the table indexed by selected indices $\cR_u$
    is an $(h_L+h_R+4\psi/\zeta,\cF_u)$-counting table. Moreover, every selected
    index lies both in $\cW_{u}$ and in the convolution array, so
    $|\cR_u|\le \min\{|b_u|,|\cW_{u}|\}$.

    For the running time, reindexing the child tables takes
    $\cO(|\cR_L|+|\cR_R|)$ time, computing the window takes $\poly(\kap)$ time,
    and computing the approximate entries $\widetilde q_u(z)$ by FFT and
    scanning them takes $\tcO(|b_u|)$ time. Thus the total running time is
    $\tcO(1+|\cR_L|+|\cR_R|+|b_u|)$.
\end{proof}

\subsubsection{Coarse-stage tables}
\label{sec:coarse-stage}
Coarse-stage nodes use one-dimensional indices that record the represented
weight divided by some spacing. For each nonempty ordinary weight class $I_{m}$,
let $1\le r_m\le B^2$ be the number of fine-stage roots in that
class.\footnote{We will specify this number in the final construction.} We
define the coarse-stage rounding spacing for $I_{m}$ by
\[
    t_m
    :=
    \frac{S}{2^{\ceil{(\log_2 r_m)/2}}}
    =
    \Theta\left(\frac{S}{\sqrt{r_m}}\right).
\]
In the coarse stage, we first convert each two-dimensional fine-stage index to a
one-dimensional index. This process is done by rounding represented weights from
spacing $s_m$ to spacing $t_m$. After this conversion, all tables in a weight
class use the same spacing $t_m$, and we repeatedly merge them until a single
root table remains for the class.

\paragraph{Random-shift rounding.}
To change the spacing of represented weights, we use random-shift rounding.
Suppose a value is an integer multiple of $s'$ and the new spacing is
$s=Js'\le S$, where $J$ is a power of two. Choose a shift $H\in\{0,\ldots,J-1\}$
uniformly at random and define
\begin{equation}
    \label{eq:random-shift-rounding}
    \alpha_s(s'j):=s\left\lfloor \frac{j+H}{J}\right\rfloor.
\end{equation}
Thus, $\alpha_s(s'j)$ is the rounded value of $s'j$ at the new spacing $s$. All
indices processed at the same node use the same shift $H$, while different nodes
use independent shifts.

We will show that the rounding error $\alpha_s(s'j)-s'j$ is unbiased. We will
also use the same technique to convert each coarse-stage root from spacing $t_m$
to spacing $S$. Since the input to the rounding may depend on shifts used at
earlier nodes, we need unbiasedness to hold after conditioning on those earlier
shifts. The following lemma establishes both properties.
\begin{lemma}
    \label[lemma]{lem:random-shift-bounds}
    For every fixed input value $x=s'j$ with $j\in\bZ$, we have
    $\E[\alpha_s(x)]=x$ and, for every real $t\in\bR$,
    \[
        \E\left[e^{t(\alpha_s(x)-x)}\right]
        \le e^{t^2s^2/8}.
    \]
    The same bounds hold conditionally when $x$ depends only on shifts used at
    earlier nodes.
\end{lemma}
\begin{proof}
    Write $j=Jz+t_0$, where $0\le t_0<J$. Then $\alpha_s(s'j)=sz$ for $J-t_0$
    choices of $H$ and $\alpha_s(s'j)=s(z+1)$ for the remaining $t_0$ choices.
    Hence, we obtain the desired expectation:
    $\E_H[\alpha_s(s'j)]=s(z+t_0/J)=s'j$. Moreover, the rounding error
    $\alpha_s(x)-x$ lies in an interval of length at most $s$. Thus
    \cref{thm:hoeffding-mgf} gives $\E[e^{t(\alpha_s(x)-x)}]\le e^{t^2s^2/8}$.

    Finally, conditioning on all earlier shifts fixes $x$, while the shift at
    the current node remains independent and uniform. The same argument
    therefore gives the conditional bounds.
\end{proof}

\paragraph{Fine-to-coarse conversion.}
We discuss how the conversion from fine-stage indices to coarse-stage indices is
performed. We describe the process slightly more generally, since the same
technique is also used to convert the root table of each ordinary weight class
to the common spacing $S$, and to convert the leaf node of $I_{+}$ to the same
spacing $S$.

Let $s'$ be a power-of-two multiple of $\tau$. Suppose $v$ is a node with
spacing $s'$ and we are constructing a node $u$ with the same item set and
spacing $s=Js'\le S$, where $J$ is a power of two. The input family of $u$ is
the output family of $v$; that is, $\cG_{u}:=\cF_{v}$. We define the table-index
space and represented-weight map for $u$ by $\cS_u:=\bZ_{\ge0}$ and
$r_u(j):=js$. Note that $s'$ is a power-of-two multiple of $\tau$ and $s=Js'$.
Hence, $r_u$ is well defined. We now define the table-index map. For each index
$z\in\cS_v$, define
\begin{equation}
    \phi_v(z):=\frac{\alpha_s(r_v(z))}{s},
    \label{eq:rounded-index}
\end{equation}
and for $X \subseteq I_{u}$, define the table-index map by
\[
    \pi_u(X)=\phi_v(\pi_v(X)).
\]
Since $\alpha_s(r_v(z))$ is a nonnegative multiple of $s$, we have
$\phi_v(z)\in\bZ_{\ge0}=\cS_u$, so $\pi_u$ is well defined. Moreover, these
definitions are consistent since $r_u(\phi_v(z))=\alpha_s(r_v(z))=\phi_v(z)s$.

We analyze the exact normalized counts at $u$ with respect to $\cG_{u}$. Since
$u$ and $v$ have the same item set, we have $Z_a^u=Z_a^v$. Moreover, all child
indices $z$ with $\phi_v(z)=j$ are mapped to the same parent index $j$. Hence,
\[
    N_u^{\cG_{u}}(j)
    =
    \sum_{\substack{z\in\cR_v\\\phi_v(z)=j}}
    N_v^{\cF_{v}}(z).
\]
Consequently, the corresponding normalized count is
\begin{equation}
    \label{eq:rounded-count-update}
    q_u^{\cG_{u}}(j)
    =
    \frac{e^{-\lam r_u(j)}}{Z_a^v}
    \sum_{\substack{z\in\cR_v\\\phi_v(z)=j}}
    N_v^{\cF_{v}}(z)
    =
    \sum_{\substack{z\in\cR_v\\\phi_v(z)=j}}
    e^{-\lam(r_u(j)-r_v(z))}
    q_v^{\cF_{v}}(z),
\end{equation}
where the last equality follows from
$N_v^{\cF_{v}}(z) =Z_a^v e^{\lam r_v(z)}q_v^{\cF_{v}}(z)$. Note that when a
child index $z\in\cR_v$ is mapped to the parent index $j=\phi_v(z)$, its
contribution to the parent normalized count is
$e^{-\lam(r_u(j)-r_v(z))}q_v^{\cF_{v}}(z)$. Hence, to obtain a counting table
for $u$, we multiply the child's table entries $\widetilde q_v(z)$ by an
approximation to the exponential factor and sum the resulting contributions for
each parent index $j$. To prevent small normalized counts from causing large
relative errors, we then apply pruning; that is,
$\cR_u:=\{j\in\pi_u(\cG_u):\widetilde q_u(j)\ge2\zeta\}$. The following lemma
formalizes this conversion.

\begin{lemma}
    \label[lemma]{lem:table-rounding}
    Assume that $s=Js'$ for some power-of-two integer $J$, and $s\le S$. Suppose
    that we have an $(h_v,\cF_{v})$-counting table indexed by $\cR_v$ such that
    $h_v\le1/4$. Suppose also that $|\cR_v|=\poly(n/\eps)$ and
    $\sum_{z\in\cR_v}\widetilde q_v(z)=\poly(n/\eps)$. Then we can construct an
    $(h_v+4\psi/\zeta,\cF_{u})$-counting table indexed by $\cR_u$ in
    $\tcO(1+|\cR_v|)$ time. Moreover, $|\cR_u|\le|\cR_v|$.
\end{lemma}

\begin{proof}
    If the child table is empty, we return the empty table. Otherwise, set
    $\cJ_u:=\phi_v(\cR_v)=\pi_u(\cG_u)$. For each $z\in\cR_v$, write
    $j_z:=\phi_v(z)$ and $t_z:=-\lam(r_u(j_z)-r_v(z))$. The random-shift
    rounding in \cref{eq:random-shift-rounding} changes the represented weight
    by less than the output spacing $s$, which is at most $S$. By our choice of
    parameters in \cref{eq:rounding-scale-bounds}, we thus have
    $|t_z| \le \lam S \le \kap^{-10} \le 1/10$. Define the grouped sums
    \[
        b_u(j)
        :=
        \sum_{\substack{z\in\cR_v\\\phi_v(z)=j}}
        e^{t_z}\widetilde q_v(z).
    \]
    The assumed polynomial bounds on the number and total mass of child entries
    ensure that $\cO(\kap)$ bits of precision suffice to approximate these sums
    to additive error $\psi$; see \cref{app:numerical-parameters}.
    The procedure computes nonnegative $\cO(\kap)$-bit
    entries $\widetilde q_u(j)$ satisfying $|\widetilde q_u(j)-b_u(j)|\le\psi$
    for every $j\in\cJ_u$. We apply pruning to the indices in $\cJ_u$ and obtain
    $\cR_u = \{j\in\cJ_u:\widetilde q_u(j)\ge2\zeta\}$.

    For correctness, we compare $b_u(j)$ with the exact normalized count. The
    child counting-table guarantee and the normalized count identity
    \cref{eq:rounded-count-update} give
    $e^{-h_v}q_u^{\cG_{u}}(j)\le b_u(j) \le e^{h_v}q_u^{\cG_{u}}(j)$. Then, by
    \cref{lem:table-pruning} with $h=h_v$ and $\psi$ as the additive tolerance,
    the table indexed by selected indices $\cR_u$ is an
    $(h_v+4\psi/\zeta,\cF_{u})$-counting table. Finally, since $\phi_v$ maps
    each child index to one parent index, $|\cJ_u|\le|\cR_v|$, and hence
    $|\cR_u|\le|\cR_v|$.

    Mapping the child indices and sorting them by parent index take
    $\tcO(|\cR_v|)$ time. Computing the grouped sums to the required precision
    and pruning their approximations take $\tcO(|\cR_v|)$ time as well.
    Including the empty-table case, the total running time is $\tcO(1+|\cR_v|)$.
\end{proof}

\paragraph{Merging tables with a common spacing.}
After converting the fine-stage tables to coarse-stage tables, we proceed to
merge the coarse-stage tables using the same spacing $t_m$. We now describe how
to merge two tables that use the same spacing $t_m$. As with the conversion from
fine-stage tables to coarse-stage tables, we describe this slightly more
generally, since we also merge tables across item classes at the common spacing
$S$.

Suppose $u$ is a merge node with children $L$ and $R$ whose tables use the same
spacing $s$. The item set of $u$ is $I_{u}:=I_{L}\sqcup I_{R}$, and its input
family is $\cG_{u}:=\{X_L\sqcup X_R:X_L\in\cF_{L},\,X_R\in\cF_{R}\}$. We define
the table-index space and represented-weight map by $\cS_{u}:=\bZ_{\ge0}$ and
$r_u(j):=sj$. For every $X\subseteq I_{u}$, we define the index-mapping by
\[
    \pi_u(X):=\pi_L(X\cap I_{L})+\pi_R(X\cap I_{R}).
\]
Thus, if the child indices are $x$ and $y$, the parent index is $j=x+y$, and its
represented weight $r_u(j)$ is exactly the sum of the two child represented
weights; that is, $r_u(j) = sj = sx + sy=r_L(x)+r_R(y)$.

We analyze the exact normalized counts for $\cG_{u}$. Since the child item sets
are disjoint, every subset in $\cG_{u}$ has a unique decomposition into one
subset from $\cF_{L}$ and one subset from $\cF_{R}$. Since the parent index is
the sum of the two child indices, for every parent index $j\in\cS_u$,
\[
    N_u^{\cG_{u}}(j)
    =
    \sum_{\substack{x\in\cR_L,\,
            y\in\cR_R\\
            x+y=j}}
    N_L^{\cF_{L}}(x)
    N_R^{\cF_{R}}(y).
\]
Moreover, their represented weights add exactly. Since $Z_a^u=Z_a^LZ_a^R$, for
every parent index $j\in\cS_u$, we have
\begin{equation}
    \label{eq:coarse-convolution}
    q_u^{\cG_{u}}(j)
    =
    \sum_{\substack{x\in\cR_L,\,
            y\in\cR_R\\
            x+y=j}}
    q_L^{\cF_{L}}(x)
    q_R^{\cF_{R}}(y).
\end{equation}
Thus, the parent normalized counts are given by the ordinary one-dimensional
convolution of the exact child normalized counts. Now, to construct the parent
table, let $b_u$ be the convolution array of the two child tables, indexed from
the smallest possible sum of two child indices to the largest possible sum. If
either child table is empty, let $b_u$ be empty. Using the floating-point array
convolution, we compute $\widetilde q_u(j)$ approximating $b_u(j)$ for every
index $j$ in the convolution array. Then, we apply pruning; that is,
$\cR_u = \{ j \in \pi_u(\cG_{u}) : \widetilde q_u(j) \ge 2\zeta \}$.

\begin{lemma}
    \label[lemma]{lem:coarse-merge}
    Suppose we have $(h_L,\cF_{L})$- and $(h_R,\cF_{R})$-counting tables indexed
    by $\cR_L$ and $\cR_R$, respectively, with $h_L+h_R\le1/4$. Assume also that
    $|b_u|=\poly(n/\eps)$, $\sum_{x\in\cR_L}\widetilde q_L(x)=\poly(n/\eps)$,
    and $\sum_{y\in\cR_R}\widetilde q_R(y)=\poly(n/\eps)$. Then we can construct
    an $(h_L+h_R+4\psi/\zeta,\cF_{u})$-counting table indexed by $\cR_u$ in
    $\tcO(1+|\cR_L|+|\cR_R|+|b_u|)$ time. Moreover, $|\cR_u|\le|b_u|$.
\end{lemma}
\begin{proof}
    If either child table is empty, then $\cG_{u}=\emptyset$, so we return the
    empty table. Assume both child tables are nonempty. Set
    $\cJ_u:=\pi_u(\cG_u)$. For every index $j$ in the convolution array, define
    \[
        b_u(j)
        :=
        \sum_{\substack{x\in\cR_L,\,
                y\in\cR_R\\
                x+y=j}}
        \widetilde q_L(x)\widetilde q_R(y).
    \]
    By the assumed polynomial bounds on the array size and the total masses of
    the child tables, FFT computes in $\tcO(|b_u|)$ time nonnegative
    $\cO(\kap)$-bit entries $\widetilde q_u(j)$ satisfying
    $|\widetilde q_u(j)-b_u(j)|\le\psi$ for every index $j$ in the convolution
    array. We apply pruning to the indices in this array. For an index $j$ in
    the array but outside $\cJ_u$, we have $b_u(j)=0$ and hence
    $\widetilde q_u(j)\le\psi<2\zeta$. Thus we obtain
    $\cR_u=\{j\in\cJ_u:\widetilde q_u(j)\ge2\zeta\}$.

    For correctness, we compare $b_u(j)$ with the exact normalized count. The
    exact normalized count identity in \cref{eq:coarse-convolution} and the two
    child counting-table guarantees give
    $e^{-(h_L+h_R)}q_u^{\cG_{u}}(j)\le b_u(j) \le e^{h_L+h_R}q_u^{\cG_{u}}(j)$.
    By \cref{lem:table-pruning} with $\cJ_u$ as above and $h=h_L+h_R$, the table
    indexed by the selected indices $\cR_u$ is an
    $(h_L+h_R+4\psi/\zeta,\cF_{u})$-counting table. Moreover, every selected
    index belongs to the convolution array, so $|\cR_u|\le|b_u|$.

    For the running time, forming the two input arrays, including their zero
    entries, takes $\tcO(|\cR_L|+|\cR_R|+|b_u|)$ time. Computing the approximate
    entries by FFT and applying pruning take $\tcO(|b_u|)$ time. Including the
    empty-table case, the total running time is $\tcO(1+|\cR_L|+|\cR_R|+|b_u|)$.
\end{proof}

\subsubsection{Tiny-item table}
\label{sec:tiny-table}

Recall the definition of the tiny-item class:
$I_{\mathrm{tiny}}:=\{i\in[n]:w_i\le\tau=T/B^2\}$. By our item rounding rule,
every item in $I_{\mathrm{tiny}}$ is rounded to either $0$ or $\tau$. We
partition $I_{\mathrm{tiny}}$ into $I_{+}:=\{i\in I_{\mathrm{tiny}}:a_i=\tau\}$
and $I_{0}:=\{i\in I_{\mathrm{tiny}}:a_i=0\}$.

We keep the table for $I_{0}$ implicit throughout the construction. Since
$a_i=0$ for every $i\in I_{0}$, it has a single index $0$ with represented
weight $0$. The exact count at this index is $2^{|I_{0}|}$, while the normalizer
is $Z_a^0=2^{|I_{0}|}$, so its normalized count is exactly $1$.

For each $i\in I_{\mathrm{tiny}}$, the rounding sets $a_i=\tau$ independently
with probability $w_i/\tau$. Thus $|I_+|$ is a sum of independent Bernoulli
random variables. Since $B^2\ge\ell$, we have $\tau=T/B^2\le T/\ell$, so
\cref{lem:popular-weight-class} gives
\[
    \E |I_+|
    =
    \sum_{i:w_i\le\tau}\frac{w_i}{\tau}
    =
    \frac{B^2}{T}\sum_{i:w_i\le\tau}w_i
    <
    \frac{B^2}{2}.
\]
A Chernoff bound gives $\Pr[|I_+|>2B^2]\le e^{-\Omega(B^2)}$. Since this event
has exponentially small probability, we abort the algorithm if $|I_{+}|>2B^2$.
Otherwise, we proceed with the construction of the counting table for $I_{+}$.

\paragraph{Construction.}
Assume henceforth that $|I_{+}|\le2B^2$. Since every item in $I_{+}$ has rounded
weight $\tau$, we first treat $I_{+}$ as a leaf $g$ with $I_{g}:=I_{+}$ and
rounded item weight $a_g=\tau$. Let $p_+:=(1+e^{\lam\tau})^{-1}$ and
$\bar k_+:=|I_{+}|p_+$. As in the leaf construction of \cref{sec:leaf-tables},
define $\cG_{g}:=2^{I_{+}}$,
\[
    \cS_{g}:=\{0,\ldots,|I_{+}|\},
    \qquad
    \pi_g(X):=|X|,
    \qquad
    r_g(k):=\tau k.
\]
Applying the leaf construction with the window centered at $\bar k_+$ gives a
selected index set $\cR_g$ and selected family $\cF_{g}$. We then convert this
table directly from spacing $\tau$ to the final spacing $S=B\tau$ using the same
random-shift rounding. Let $u$ be the resulting node, with $I_{u}:=I_{+}$ and
$\cG_{u}:=\cF_{g}$. Let $\alpha_S$ be the random-shift rounding map and define
$\phi_g(k):=\alpha_S(\tau k)/S$. The index-space, index-mapping, and
represented-weight map of $u$ are
\[
    \cS_{u}:=\bZ_{\ge0},
    \qquad
    \pi_u(X):=\phi_g(\pi_g(X))
    =\frac{\alpha_S(\tau|X|)}{S},
    \qquad
    r_u(j):=Sj.
\]
We compute the converted entries $\widetilde q_u(j)$ and apply pruning, setting
$\cR_u:=\{j\in\pi_u(\cG_u):\widetilde q_u(j)\ge2\zeta\}$.

\begin{lemma}
    \label[lemma]{lem:tiny-table}
    Assume $|I_{+}|\le2B^2$ and that the preprocessing of
    \cref{lem:tilt-preprocessing} has been performed. Then we can construct an
    $(8\psi/\zeta,\cF_{u})$-counting table indexed by $\cR_u$ in $\tcO(1+B)$
    time, with $|\cR_u|=\tcO(1+B)$.
\end{lemma}

\begin{proof}
    If $I_{+}=\varnothing$, we return the exact table with the single entry
    $\widetilde q_u(0)=1$. Otherwise, the leaf construction in
    \cref{lem:leaf-table} gives a $(4\psi/\zeta,\cF_{g})$-counting table indexed
    by $\cR_g$. By the window-size bound in \cref{lem:leaf-window-bounds} and
    $\bar k_+\le|I_{+}|\le2B^2$, we have $|\cR_g|\le|\cW_{g}|=\tcO(1+B)$.

    We next convert this table directly from spacing $\tau$ to spacing $S$.
    Since the represented weights at $g$ equal the rounded subset weights, the
    exact normalized counts have total mass at most $1$.
    By \cref{lem:numerical-precision}, we have
    $4\psi/\zeta\le1/4$, so the total mass of the computed leaf table is also
    bounded by a constant. Since $S=B\tau$ and $B$ is a power of two, all the
    assumptions of \cref{lem:table-rounding} are satisfied. Applying the lemma
    with input spacing $\tau$ and output spacing $S$ yields an
    $(8\psi/\zeta,\cF_{u})$-counting table. Moreover, each index in $\cR_g$ maps
    to one index at $u$, so $|\cR_u|\le|\cR_g|=\tcO(1+B)$.

    For the running time, the leaf construction takes
    $\tcO(1+\sqrt{\bar k_+})=\tcO(1+B)$ time, and the conversion takes
    $\tcO(1+|\cR_g|)=\tcO(1+B)$ time.
\end{proof}

\section{Tree of counting tables}
\label{sec:final-table}

We construct a tree of counting tables using the local constructions from
\cref{sec:local-tables} as follows.
\begin{enumerate}
    \item Compute $\ell$ as specified in \cref{lem:popular-weight-class} and
        compute $\lambda$ as specified in \cref{lem:tilt-computation}.
    \item Compute the rounded item weights $a_i$ using the randomized rounding
        in \cref{sec:item-rounding} and, if $|I_+|>2B^2$, abort and return $0$.
    \item Precompute approximations $\widetilde p_i^a$ to the probabilities
        $p_i^a$ using \cref{lem:tilt-preprocessing}.
    \item For each nonempty ordinary weight class $I_{m}$, let $U_m$ be the
        smallest integer interval containing all weight indices
        $\{v_i:i\in I_{m}\}$. Extend $U_m$ so that $|U_m|$ is the next power of
        two, if necessary. Perform the preprocessing in
        \cref{lem:window-center-queries} for $U_m$ to efficiently approximate
        the windows defined in \cref{sec:local-tables}.
        \begin{enumerate}
            \item For each $v\in U_m$, construct a leaf table for the items
                whose weight index is $v$ using \cref{lem:leaf-table}.

            \item Repeatedly merge the tables whose nodes cover two consecutive
                intervals using \cref{lem:fine-merge}, doubling the covered
                interval width at each level. We stop when the interval width
                reaches the smallest power of two
                $d_m\ge\max\{1,|U_m|/\sqrt m\}$. At this point,
                $r_m=|U_m|/d_m\le\sqrt m$ intervals (tables) remain. The
                corresponding nodes are the fine-stage roots, which are passed
                to the coarse stage.

            \item Convert each fine-stage root table to a one-dimensional coarse
                table with spacing $t_m$ using \cref{lem:table-rounding}.
                Starting with these $r_m$ tables, merge pairs of tables at each
                level using \cref{lem:coarse-merge}. Once one ordinary-class
                root table remains, convert it to spacing $S$ using
                \cref{lem:table-rounding}.
        \end{enumerate}

    \item Construct the table for $I_{+}$ with spacing $S$ using
        \cref{lem:tiny-table}.

    \item Merge all ordinary-class root tables and the table for $I_{+}$ to
        obtain a single root table with spacing $S$ using
        \cref{lem:coarse-merge}.
\end{enumerate}
During the construction, we store the computed counting table at every node,
together with the shifts used by the random-shift rounding steps in
\cref{eq:random-shift-rounding}. These are used later to backtrack through the
tables during the sampling phase. The items rounded to zero remain outside the
computed root table and are handled implicitly, as described earlier.

The construction above requires the assumptions of the local construction lemmas
to hold throughout the tree. In particular, we need sufficient numerical
precision and polynomial bounds on the sizes and total masses of the input
tables. For the rest of this section, we first bound the total number of indices
and nodes processed during the construction, then establish the required mass
and numerical-error bounds. Finally, we show that the tree can be constructed in
$\tcO(n+\ell)$ time.

\subsection{Table sizes}

We count all table and array indices read or computed by the local
constructions, including indices later discarded by pruning and zero entries in
convolution arrays. We call these the \emph{processed indices}.

\paragraph{Number of rounded weights.}
Fix a nonempty ordinary class $I_{m}$. We first bound the range of rounded
weight indices $v_i = a_i/s_m$ in $I_{m}$, and hence the number of leaves
$|U_m|$ in this class.

\begin{fact}
    \label[fact]{fact:class-index-range}
    For every nonempty ordinary class $I_{m}$, we have
    $|U_m|=\cO(B/\sqrt{m}+1)$.
\end{fact}

\begin{proof}
    For every $i\in I_{m}$, we have $T/m<w_i\le 2T/m$. By the rounding property
    in \cref{lem:item-rounding}, we have $|a_i-w_i|\le s_m$. Hence, the rounded
    weights $a_i$ lie in an interval of length $\cO(T/m+s_m)$. This implies that
    their weight indices $v_i=a_i/s_m$ lie in an interval of length
    $\cO(T/(ms_m)+1)=\cO(B/\sqrt{m}+1)$. Extending the interval to the next
    power-of-two length changes its length by less than a factor of two.
\end{proof}

\paragraph{Fine-stage table sizes.}
We next bound the total number of indices processed during the fine stage. For
any nonleaf fine-stage node $v$ covering an interval $[b,b+d)$, recall that the
table index of a subset $X\subseteq I_v$ is $(k(X),\sigma(X))$, where $k(X)=|X|$
and $\sigma(X)=\sum_{i\in X}(v_i-b)$. Let $\bar k_v$ and $\bar\sigma_v$ denote
the expected subset size and residual index, respectively, under the marginal
distribution $Q_a^v$. Recall that the index window for $v$ is
\[
    \cW_v
    =
    \left\{
    (k,\sigma)\in\bZ^2_{\geq 0}:
    |k-\bar k_v|\le \gamma_v,\quad
    |\sigma-\bar\sigma_v|\le d \gamma_v
    \right\},
    \qquad \text{where}\qquad
    \gamma_v :=C_B^2\bigl(\sqrt{(\bar k_v+1)\kap}+\kap\bigr).
\]
A leaf $g$ uses the same window definition with $\bar\sigma_g=0$, restricted to
indices $(k,0)$ with $0\le k\le |I_g|$. Recall that $b_v$ is the convolution
array before any restriction at $v$, and $|b_v|$ counts its stored entries,
including zero entries. We bound $|b_v|$ for a nonleaf fine-stage node $v$. We
then sum over nonleaf nodes and add the sizes of the leaf windows to bound the
total number of indices processed during the fine stage for an ordinary weight
class $I_{m}$.

\begin{fact}
    \label[fact]{fact:fine-merge-size}
    Let $u$ be a nonleaf fine-stage node covering an interval of width $d$, with
    children $L$ and $R$. Then $|b_u| = \tcO\bigl(d(\bar k_u+1)\bigr)$.
\end{fact}

\begin{proof}
    Since $L$ and $R$ each cover an interval of width $d/2$, their prescribed
    index windows have radii $\gamma_L$ and $\gamma_R$ in the subset-size
    coordinate $k$, and radii at most $(d/2)\gamma_L$ and $(d/2)\gamma_R$ in the
    residual-index coordinate $\sigma$, respectively. The fine-stage merge
    convolves the two child tables, which are restricted to these windows.
    Before the convolution, an index $(k_R,\sigma_R)$ of the right child is
    reindexed as $(k_R,\sigma_R+e k_R)$, where $e=d/2$. Hence, its
    residual-index center is shifted from $\bar\sigma_R$ to
    $\bar\sigma_R+e\bar k_R$, and its residual-index radius becomes at most
    $(d/2)\gamma_R+e\gamma_R=d\gamma_R$. The left child's residual-index radius
    remains at most $(d/2)\gamma_L$. Therefore, after reindexing, the
    convolution array lies in a rectangle of width $\cO(\gamma_L+\gamma_R)$ in
    the $k$-coordinate and $\cO(d(\gamma_L+\gamma_R))$ in the
    $\sigma$-coordinate. The $\cO(1)$ endpoint enlargements in
    \cref{lem:window-approximation} add only $\cO(1)$ and $\cO(d)$ to these
    widths, respectively. Since $I_L$ and $I_R$ partition $I_u$, we have
    $\bar k_L+\bar k_R=\bar k_u$. Hence, by Cauchy--Schwarz,
    \[
        \gamma_L+\gamma_R
        =
        \tcO\bigl(\sqrt{\bar k_L+1}+\sqrt{\bar k_R+1}\bigr)
        =
        \tcO\bigl(\sqrt{\bar k_u+1}\bigr)
    \]
    and the desired bound follows:
    $|b_u|=\cO\bigl(d(\gamma_L+\gamma_R)^2\bigr) =\tcO\bigl(d(\bar k_u+1)\bigr)$.
\end{proof}

\begin{lemma}
    \label[lemma]{lem:fine-tree-size}
    For each nonempty ordinary class $I_m$, the fine stage processes $\tcO(B)$
    indices in total.
\end{lemma}
\begin{proof}
    The fine stage starts with intervals of width $1$ and doubles the interval
    width at each merge level. Recall that $d_m$ is the smallest power of two
    satisfying $d_m\ge\max\{1,|U_m|/\sqrt m\}$. Thus the fine-stage interval
    widths are powers of two up to $d_m$.

    Let $\cL_d$ denote the set of nodes that cover intervals of width $d$. Since
    these intervals partition $U_m$, we have $|\cL_d|=|U_m|/d$, and the item
    sets $\{I_u:u\in\cL_d\}$ are disjoint. By the disjointness and
    \cref{lem:rounded-class-size}, we have
    \[
        \sum_{u\in\cL_d}\bar k_u
        =
        \sum_{u\in\cL_d}\sum_{i\in I_u}p_i^a
        =
        \sum_{i\in I_{m}}p_i^a
        =
        \bar k_m
        =
        \cO(m).
    \]

    Consider the leaf counting tables. For each leaf $g\in\cL_1$, the
    construction evaluates $|\cW_g|=\tcO(1+\sqrt{\bar k_g})$ indices before
    pruning by \cref{lem:leaf-window-bounds}. Hence, the total number of indices
    processed at the leaves is bounded by
    \[
        \sum_{g\in\cL_1}|\cW_g|
        \le
        \tcO\left(
        |\cL_1|+\sum_{g\in\cL_1}\sqrt{\bar k_g}
        \right)
        \le
        \tcO\left(
        |\cL_1|
        +
        \sqrt{
            |\cL_1|
            \sum_{g\in\cL_1}\bar k_g
        }
        \right)
        =
        \tcO\left(
        |U_m|+\sqrt{|U_m|m}
        \right),
    \]
    where we use Cauchy--Schwarz, $\sum_{g\in\cL_1}\bar k_g=\cO(m)$, and
    $|\cL_1|=|U_m|$. By \cref{fact:class-index-range}, we have
    $|U_m|=\cO(B/\sqrt m+1)=\cO(B)$. Moreover, $|U_m|m=\cO(B\sqrt m+m)=\cO(B^2)$
    since $m\le B^2$. Thus the leaf constructions process $\tcO(B)$ indices in
    total.

    We next consider the nonleaf nodes. If either child table is empty, the
    merge returns immediately. Otherwise, the merge processes $\cO(|b_u|)$
    indices in the child tables, convolution array, and output counting table.
    Thus it suffices to sum the bounds on $|b_u|$ over all nonleaf fine-stage
    nodes. For each level with $d\ge2$, \cref{fact:fine-merge-size} gives
    \[
        \sum_{u\in\cL_d}|b_u|
        =
        \tcO\left(
        d\sum_{u\in\cL_d}(\bar k_u+1)
        \right)
        =
        \tcO(dm+|U_m|).
    \]
    If $d_m=1$, there are no nonleaf fine-stage nodes, so the leaf bound already
    proves the lemma. Suppose $d_m>1$. By the choice of $d_m$ and
    \cref{fact:class-index-range}, we have
    $d_m m<2|U_m|\sqrt m=\cO(B+\sqrt m)=\cO(B)$, where the last equality uses
    $\sqrt m\le B$. Since $d\le d_m$ and $|U_m|=\cO(B)$, each nonleaf level
    contributes $\tcO(dm+|U_m|)=\tcO(B)$ indices. There are $\cO(\log B)$
    levels, so the total contribution is $\tcO(B)$. Together with the leaf
    bound, this proves the lemma.
\end{proof}

\paragraph{Coarse-stage table sizes.}
We next bound the total number of indices processed during the coarse stage.
Recall that the coarse-stage merges within a nonempty ordinary class $I_m$ use
spacing $t_m=\Theta(S/\sqrt{r_m})$, where $r_m\le\sqrt m$.

\begin{lemma}
    \label[lemma]{lem:coarse-tree-size}
    For each nonempty ordinary class $I_m$, the coarse stage processes $\tcO(B)$
    indices in total.
\end{lemma}

\begin{proof}
    By \cref{lem:fine-tree-size}, the fine-stage root tables contain $\tcO(B)$
    indices in total. Each conversion maps every input index to one output
    index, so these conversions process $\tcO(B)$ indices.

    We next bound the ranges of the converted indices before pruning. For a
    fine-stage root $v$ covering $[b,b+d_m)$, recall that the represented weight
    of index $(k,\sigma)$ is $r_v(k,\sigma)=s_m(bk+\sigma)$. For any index
    $(k,\sigma)\in\cW_v$, the window radius bounds give
    $|k-\bar k_v|=\cO(\gamma_v)$ and $|\sigma-\bar\sigma_v|=\cO(d_m\gamma_v)$.
    Therefore,
    $\left|r_v(k,\sigma)-s_m(b\bar k_v+\bar\sigma_v)\right|=\cO\bigl(s_m(b+d_m)\gamma_v\bigr)$.
    Note that $v_i\le 2T/(ms_m)+1=\cO(B/\sqrt m+1)$ for every $i\in I_m$.
    Together with \cref{fact:class-index-range}, this gives
    $b+d_m=\cO(B/\sqrt m+1)$. Using $s_m=\Theta(S/\sqrt m)$, $S=T/B$, and
    $m\le B^2$, we obtain $s_m(b+d_m)=\cO(T/m)$. Since
    $\gamma_v=\tcO(\sqrt{\bar k_v+1})$, we thus have that the represented
    weights of the indices in the table for node $v$ lie in an interval of
    length $\tcO\bigl((T/m)\sqrt{\bar k_v+1}\bigr)$. After converting to spacing
    $t_m=\Theta(T/(B\sqrt{r_m}))$, the resulting indices, before pruning, lie in
    an integer interval of length at most
    \[
        \tcO\left(
        \frac{B\sqrt{r_m}}{m}(\sqrt{\bar k_v}+1)+1
        \right).
    \]
    The fine-stage roots have disjoint item sets, so $\sum_v\bar k_v=\cO(m)$ by
    \cref{lem:rounded-class-size}. There are $r_m$ fine-stage roots, so
    $\sum_v\sqrt{\bar k_v}=\cO(\sqrt{r_m m})$ by Cauchy--Schwarz. Summing these
    bounds over the $r_m$ fine-stage roots gives a total interval length of at
    most
    \[
        \sum_v
        \tcO\left(
        \frac{B\sqrt{r_m}}{m}
        \left(\sqrt{\bar k_v}+1\right)+1
        \right)
        =
        \tcO\left(
        \frac{B\sqrt{r_m}}{m}
        \left(\sqrt{r_m m}+r_m\right)+r_m
        \right)
        =
        \tcO(B),
    \]
    where we use $r_m\le\sqrt m$ and $\sqrt m\le B$.

    We next consider the coarse-stage merges. Define the \emph{interval length}
    of a table as the number of integers in the smallest interval containing its
    selected indices, or $0$ if the table is empty. Let $L_r$ be the sum of
    interval lengths at a level with $r$ tables. We have already established
    that $L_{r_m}=\tcO(B)$. For each merge node $u$, let $b_u$ be its
    convolution array. If its child tables have interval lengths $K_L$ and
    $K_R$, then $|b_u|\le K_L+K_R$. Pruning leaves the parent table with
    interval length at most $|b_u|$, so summing over the $r$ merge nodes gives
    $L_r\le\sum_u |b_u|\le L_{2r}$. At every merge level, we thus have
    $\sum_u|b_u|\le L_{2r}\le L_{r_m}=\tcO(B)$. The child tables also contain at
    most $L_{2r}$ indices in total, so each merge level processes $\tcO(B)$
    indices. There are $\cO(\log B)$ levels since $r_m\le B$, giving $\tcO(B)$
    indices in total.

    Finally, the ordinary-class root table has interval length $\tcO(B)$.
    Converting it from spacing $t_m$ to $S$ maps each input index to one output
    index without increasing the interval length, so this conversion also
    processes $\tcO(B)$ indices.
\end{proof}

\paragraph{Total counting-tree size.}
We now show that the total number of indices processed and nodes created during
the construction is $\tcO(\ell)$. We account for the fine and coarse stages in
all ordinary classes, the table for $I_{+}$, and the final merges among the
classes.

\begin{proposition}
    \label[proposition]{prop:tree-size}
    Condition on an initial item-rounding outcome satisfying $|I_+|\le2B^2$. Let
    $M$ be the number of tree nodes plus the total number of indices processed
    during the construction. Then $M=\tcO(B)=\tcO(\ell)$.
\end{proposition}

\begin{proof}
    By \cref{lem:fine-tree-size,lem:coarse-tree-size}, the fine and coarse
    stages process $\tcO(B)$ indices per nonempty ordinary class. Summing over
    the $\cO(\log B)$ ordinary classes gives $\tcO(B)$ indices in total. For
    $I_+$, the construction in \cref{lem:tiny-table} processes $\tcO(B)$
    indices.

    Note that all ordinary-class root tables and the positive-tiny counting
    table use spacing $S$. By the proof of \cref{lem:coarse-tree-size}, each
    ordinary-class root has interval length $\tcO(B)$, and there are only
    $\cO(\log B)$ ordinary classes. Hence the sum of their interval lengths is
    $\tcO(B)$. For $I_{+}$, since $|I_{+}|\le 2B^2$, its represented weights lie
    in $[0,2B^2\tau]=[0,2T]$. Thus, with spacing $S=T/B$, its indices also lie
    in an integer interval of length $\cO(B)$. Therefore, the sum of the
    interval lengths of all tables entering the final tree is $\tcO(B)$. By the
    same interval-length argument as in \cref{lem:coarse-tree-size}, each final
    merge processes $\tcO(B)$ indices. There are $\cO(\log B)$ final merges, so
    they process $\tcO(B)$ indices in total.

    The number of tree nodes is at most the number of processed indices up to
    logarithmic factors, and hence is also $\tcO(B)$. Therefore the total number
    $M$ of tree nodes and processed indices is $\tcO(B)$. Finally, by the choice
    of $B$ in \cref{eq:rounding-resolution}, we have $B=\tcO(\ell)$, which
    proves the proposition.
\end{proof}

\subsection{Mass bounds}
\label{sec:mass-bounds}
The bound in the previous subsection controls the number of indices and nodes
processed by the construction. We next bound the total mass of each \emph{exact}
normalized table. This bound will be used to verify the bounded-mass and
numerical-accuracy requirements of the construction lemmas. To this end, we
first bound the error at each node caused by the random-shift rounding defined
in \cref{eq:random-shift-rounding}. For a node $u$ and a subset
$X\subseteq I_u$, let $E_u(X):= \rho_u(X) - a(X) = r_u(\pi_u(X)) - a(X)$ be the
random-shift rounding error in the subtree rooted at $u$.

\begin{lemma}
    \label[lemma]{lem:shift-rounding-error}
    Condition on the initial item rounding. For every node $u$, every fixed
    subset $X\subseteq I_u$, and every real $t$,
    \[
        \E_{\rm shifts}\left[e^{tE_u(X)}\right]
        \le
        \exp\bigl(\cO(t^2S^2\log B)\bigr).
    \]
    Consequently, for every $x>0$,
    \[
        \Pr_{\rm shifts}\left[|E_u(X)|>x\right]
        \le
        2\exp\left(
        -\Omega\left(\frac{x^2}{S^2\log B}\right)
        \right).
    \]
\end{lemma}
\begin{proof}
    For each random-shift rounding node $v$ in the subtree rooted at $u$, let
    $s_v$ be the spacing after the rounding and let $\Delta_v(X)$ be the
    resulting change in the represented weight of $X\cap I_v$. Since merges only
    add represented weights, we have $E_u(X)=\sum_v \Delta_v(X)$. Consider these
    rounding nodes in bottom-up order. By \cref{lem:random-shift-bounds}, for
    every real $t$,
    \[
        \E\left[e^{t\Delta_v(X)}\mid\text{earlier shifts}\right]
        \le
        \exp\left(\frac{t^2s_v^2}{8}\right).
    \]

    We bound $\sum_v s_v^2$. For an ordinary class $I_{m}$, there are $r_m$
    fine-stage roots, each converted to spacing
    $t_m=S/2^{\ceil{(\log_2r_m)/2}}$. Thus,
    $r_mt_m^2=r_mS^2/2^{2\ceil{(\log_2r_m)/2}}\le S^2$. The conversion of the
    class root to spacing $S$ contributes one additional $S^2$. Hence, each
    ordinary class contributes $\cO(S^2)$ and there are $\cO(\log B)$ ordinary
    classes. The conversion of $I_{+}$ to spacing $S$ contributes one additional
    $S^2$, and there is no rounding during the coarse-stage or final-tree
    merges. Therefore, we have $\sum_v s_v^2=\cO(S^2\log B)$.

    Now, applying the conditional bound successively gives
    \[
        \E_{\rm shifts}\left[e^{tE_u(X)}\right]
        \le
        \exp\left(\frac{t^2}{8}\sum_v s_v^2\right)
        =
        \exp\bigl(\cO(t^2S^2\log B)\bigr).
    \]
    Finally, apply Markov's inequality to $e^{tE_u(X)}$ and $e^{-tE_u(X)}$ with
    $t=\Theta(x/(S^2\log B))>0$. Combining the two tail bounds gives
    \[
        \Pr_{\rm shifts}\left[|E_u(X)|>x\right]
        \le
        2\exp\left(
        -\Omega\left(\frac{x^2}{S^2\log B}\right)
        \right).
    \]
\end{proof}

\begin{lemma}
    \label[lemma]{lem:exact-table-mass}
    Condition on an initial item-rounding outcome satisfying $|I_+|\le2B^2$.
    With probability at least $1-5\cdot10^{-5}$, the total exact normalized
    count of every table used in the construction is at most $\poly(n/\eps)$.
\end{lemma}

\begin{proof}
    For a node $u$ and a fixed subset $X\subseteq I_u$,
    \cref{lem:shift-rounding-error} gives
    \[
        \E_{\rm shifts}\left[e^{-\lam E_u(X)}\right]
        \le
        \exp\bigl(\cO(\lam^2S^2\log B)\bigr)
        \le 2,
    \]
    where the last inequality uses $\log B=\cO(\kap)$ and the bound
    $\lam S\le\kap^{-10}$ from \cref{eq:rounding-scale-bounds}.

    Consider all subsets of $I_u$ without any restriction. By the definition of
    the normalized counts,
    \[
        \sum_{z\in\pi_u(2^{I_u})} q_u^{2^{I_u}}(z)
        =
        \sum_{X\subseteq I_u}
        \frac{e^{-\lam r_u(\pi_u(X))}}{Z_a^u}
        =
        \sum_{X\subseteq I_u}
        Q_a^u(X)e^{-\lam E_u(X)}.
    \]
    Taking expectation over the random shifts and using
    $\sum_{X\subseteq I_u}Q_a^u(X)=1$ gives
    \[
        \E_{\rm shifts}\left[
        \sum_{z\in\pi_u(2^{I_u})} q_u^{2^{I_u}}(z)
        \right]
        \le 2.
    \]

    By \cref{prop:tree-size} and $B=\poly(n/\eps)$, let $M_0=\poly(n/\eps)$ be a
    deterministic upper bound on the number of nodes in the construction. Set
    $P_0:=4\cdot10^4M_0$. For every fixed node $u$, Markov's inequality implies
    \[
        \Pr\left[
        \sum_{z\in\pi_u(2^{I_u})} q_u^{2^{I_u}}(z)>P_0
        \right]
        \le
        \frac{2}{P_0}.
    \]
    There are at most $M_0$ nodes. By a union bound, with probability at least
    $1-2M_0/P_0=1-5\cdot10^{-5}$, the normalized counts of $2^{I_u}$ have total
    mass at most $P_0$ for every node $u$.

    Note that the same bound $P_0$ holds for every family of subsets used during
    the construction, since restricting to a subfamily cannot increase the total
    mass. This concludes the lemma.
\end{proof}

\subsection{Checking the assumptions \& construction time}
\label{sec:construction-validity}
We now verify that the size, mass, and numerical-error requirements of the local
construction lemmas in \cref{sec:local-tables} are satisfied throughout the
construction. Note that the size requirement already follows from
\cref{prop:tree-size}. We prove the remaining requirements by induction from the
leaves to the root, using the bounds established in the previous subsections.

\begin{lemma}
    \label[lemma]{lem:computed-table-bounds}
    Condition on an initial item-rounding outcome satisfying $|I_+|\le2B^2$ and
    on the event in \cref{lem:exact-table-mass}. At every node $u$, the
    construction produces an $(h_u,\cF_{u})$-counting table with $h_u<\nu\le1/4$
    and total mass $\sum_{z\in\cR_{u}}\widetilde q_u(z)\le\poly(n/\eps)$.
\end{lemma}
\begin{proof}
    Let $P_0=\poly(n/\eps)$ be the mass bound from \cref{lem:exact-table-mass}.
    By \cref{prop:tree-size}, let $M_0=\poly(n/\eps)$ be an upper bound on the
    total number of indices processed and nodes created during the construction.
    By \cref{lem:numerical-precision} and $\nu\le\eps/1000$, we have
    $M_0(8\psi/\zeta)<\nu\le1/4$.

    For a node $u$, let $m_u$ be the number of nodes in the subtree rooted at
    $u$. We prove by induction from the leaves to the root that the construction
    produces an $(h_u,\cF_u)$-counting table with $h_u\le m_u(8\psi/\zeta)$ and
    total mass at most $\poly(n/\eps)$. Since $m_u\le M_0$, this error bound
    implies $h_u<\nu\le1/4$.

    For a leaf $u$, including the leaf for $I_+$, \cref{lem:leaf-table} gives
    $h_u\le4\psi/\zeta\le8\psi/\zeta$. Its exact normalized counts have total
    mass at most $1$, so the counting-table guarantee gives
    $\sum_z\widetilde q_u(z)\le e^{h_u}\sum_zq_u^{\cF_{u}}(z)\le e^{1/4}$. Thus
    the claim holds for every leaf.

    The table for $I_+$ with spacing $S$ has error
    $h_u\le8\psi/\zeta\le m_u(8\psi/\zeta)$ by \cref{lem:tiny-table}. Its total
    mass is at most $e^{h_u}P_0=\poly(n/\eps)$ by the counting-table guarantee
    and \cref{lem:exact-table-mass}. Thus the claim also holds for this table.

    Now let $u$ be a remaining nonleaf node and suppose the claim holds for its
    children. The induction hypothesis verifies the numerical-error requirements
    of the local construction lemmas:
    \begin{itemize}
        \item For a fine-stage merge or a merge of tables with the same spacing,
            $h_L+h_R\le(m_L+m_R)(8\psi/\zeta) <\nu\le1/4$.

        \item For a conversion, $h_v\le m_v(8\psi/\zeta) <\nu\le1/4$.
    \end{itemize}
    The induction hypothesis also ensures that each child table has total mass
    at most $\poly(n/\eps)$. Together with the size bound, this allows us to
    apply \cref{lem:fine-merge,lem:coarse-merge,lem:table-rounding}, as
    appropriate, to construct the counting table at $u$.

    Each merge adds $4\psi/\zeta$ to the sum of the errors of its child tables,
    and each conversion adds $4\psi/\zeta$ to the error of its child table.
    Since $m_u=m_L+m_R+1$ for a merge and $m_u=m_v+1$ for a conversion, the
    induction hypothesis gives $h_u\le m_u(8\psi/\zeta)$. Finally, by the
    counting-table guarantee and \cref{lem:exact-table-mass},
    \[
        \sum_z\widetilde q_u(z)
        \le e^{h_u}\sum_zq_u^{\cF_{u}}(z)
        \le e^{1/4}P_0
        =\poly(n/\eps).
    \]
    This completes the induction and proves the lemma.
\end{proof}

To keep the working precision bounded on every execution, we check the total
mass of each counting table immediately after constructing it and abort if this
mass exceeds $4P_0$, where $P_0=\poly(n/\eps)$ is the mass bound from
\cref{lem:exact-table-mass}. Every child table used in a subsequent operation
therefore has total mass at most $4P_0$. The convolution of two child tables has
total mass at most $16P_0^2$, and an exact conversion increases the total mass
by a factor of at most two. Each entry is computed to additive error at most
$\psi$ relative to these operations on the entries of the computed child tables,
so the total additional mass at each node is at most $M_0\psi$. Pruning can only
decrease the total mass. Since $P_0$, $M_0$, and $1/\psi$ are polynomial in
$n/\eps$, these computations and the mass checks use $\cO(\kap)$ bits of
precision. On the event in \cref{lem:exact-table-mass},
\cref{lem:computed-table-bounds} gives total mass at most $e^\nu P_0<2P_0$ at
every node, so the mass checks never cause an abort.

We now bound the total construction time.
\begin{proposition}
    \label[proposition]{prop:tree-time}
    Condition on an initial item-rounding outcome satisfying $|I_+|\le2B^2$ and
    on the event in \cref{lem:exact-table-mass}. Then the tree of counting
    tables can be constructed in $\tcO(n+\ell)$ time.
\end{proposition}

\begin{proof}
    By \cref{lem:computed-table-bounds}, the mass and numerical-error
    requirements of the local construction lemmas are satisfied throughout the
    construction. By \cref{prop:tree-size}, the total number of indices and
    nodes processed during the construction is $\tcO(\ell)$. Each local
    construction runs in near-linear time in the number of indices it processes,
    with $\tcO(1)$ overhead per node. Each table is used as input at most once,
    and checking its total mass takes linear time in its size. Thus the local
    constructions and mass checks take $\tcO(\ell)$ time in total.

    For the preprocessing time, \cref{lem:tilt-preprocessing} gives
    $\tcO(n)$, while \cref{lem:window-center-queries} gives an additional
    $\tcO(|I_m|+|U_m|)$ per nonempty ordinary class.
    Summing over these classes, we have
    $\sum_m|I_m|\le n$ and $\sum_m|U_m|=\tcO(B)$ by
    \cref{fact:class-index-range}, since the values of $m$ are powers of two.
    Thus the preprocessing steps take $\tcO(n+B)=\tcO(n+\ell)$ time.
    Therefore, the total construction time is $\tcO(n+\ell)$.
\end{proof}

\section{The candidate family}
\label{sec:candidate-family}
We now define the \emph{candidate family} using the root table constructed in
\cref{sec:final-table}.
Suppose that the root has an
$(h_{\rm root},\cF_{\rm root})$-counting table with selected index set
$\cR_{\rm root}$.
For every $z\in\cR_{\rm root}$, write
\[
    q(z):=
    q_{\rm root}^{\cF_{\rm root}}(z),
    \qquad
    \widetilde q(z):=\widetilde q_{\rm root}(z),
    \qquad
    r(z):=r_{\rm root}(z)=Sz.
\]
Set $T':=T+\Delta$ and define
\[
    \cH
    :=
    \{z\in\cR_{\rm root}:r(z)\le T'\},
    \qquad
    \cF_{\cH}
    :=
    \{X\in\cF_{\rm root}:\pi_{\rm root}(X)\in\cH\}.
\]
Here, $\cH$ contains the selected root indices with represented weight at
most $T'$, and $\cF_{\cH}$ contains the corresponding subsets.
Note that the root represents the item set $I_{\rm root}:=[n]\setminus I_{0}$,
since the items rounded to zero are handled implicitly.
We therefore define the candidate family by
\[
    \cF
    :=
    \{X\sqcup Y:
    X\in\cF_{\cH},\;
    Y\subseteq I_{0}\}.
\]
Since $I_{\rm root}$ and $I_{0}$ are disjoint, every candidate has a unique
decomposition $X\sqcup Y$ with
$X\in\cF_{\cH}$ and $Y\subseteq I_{0}$.
Thus the number of candidates is
\[
    N := |\cF|
    =
    2^{|I_{0}|}|\cF_{\cH}|.
\]
The next lemma shows that we can approximate $N$ from the computed root table.

\begin{lemma}
    \label[lemma]{lem:root-count-estimate}
    Condition on an initial item-rounding outcome satisfying $|I_+|\le2B^2$
    and on the event in \cref{lem:exact-table-mass}.
    From the $(h_{\rm root},\cF_{\rm root})$-counting table, we can compute
    $\widetilde N$ satisfying
    \[
        \left(1-\frac{\eps}{100}\right)N
        \le
        \widetilde N
        \le
        \left(1+\frac{\eps}{100}\right)N
    \]
    in $\tcO(n+\ell)$ time using $\cO(\kap)$-bit numerical precision.
\end{lemma}

\begin{proof}
    If $\cH=\varnothing$, then $\cF=\varnothing$ and $N=0$, so we return
    $\widetilde N=0$.
    Assume $\cH\ne\varnothing$ and let $r^*:=\max_{z\in\cH}r(z)$.
    Define
    \begin{equation}
        \label{eq:root-count-sums}
        D
        :=
        \sum_{z\in\cH}
        e^{\lam(r(z)-r^*)}q(z),
        \qquad
        \widehat D
        :=
        \sum_{z\in\cH}
        e^{\lam(r(z)-r^*)}\widetilde q(z).
    \end{equation}
    For every $z\in\cH$, the normalized count identity in
    \cref{eq:normalized-count} gives
    $N_{\rm root}^{\cF_{\rm root}}(z)=Z_a^{\rm root}e^{\lam r(z)}q(z)$.
    Each subset represented by $z$ has exactly $2^{|I_{0}|}$ extensions in $\cF$.
    Since $Z_a=2^{|I_{0}|}Z_a^{\rm root}$, summing over $z\in\cH$ gives
    \[
        N
        =
        Z_a\sum_{z\in\cH}e^{\lam r(z)}q(z)
        =
        Z_a e^{\lam r^*}D.
    \]

    The counting-table guarantee gives
    $e^{-h_{\rm root}}D\le\widehat D\le e^{h_{\rm root}}D$.
    Choose $z^*\in\cH$ with $r(z^*)=r^*$.
    Since $z^*$ is a selected root index, \cref{lem:table-pruning} gives
    $D\ge q(z^*)\ge\zeta$.
    On the event in \cref{lem:exact-table-mass}, the procedure in
    \cref{app:root-count} computes $\widetilde D$ such that
    $|\widetilde D-\widehat D|\le\eps\zeta/1000\le(\eps/1000)D$,
    where the second inequality follows from $D\ge\zeta$.
    Since $h_{\rm root}<\nu\le\eps/1000$, we have
    $|\widehat D-D|\le(e^\nu-1)D\le2\nu D$. Hence,
    \[
        |\widetilde D-D|
        \le
        |\widetilde D-\widehat D|+|\widehat D-D|
        \le
        \frac{3\eps}{1000}D.
    \]
    The same finite-precision procedure computes
    $Z_a e^{\lam r^*}$ with relative error at most $\eps/1000$.
    Multiplying this approximation by $\widetilde D$ therefore gives
    $\widetilde N$ satisfying
    \[
        \left(1-\frac{\eps}{100}\right)N
        \le
        \widetilde N
        \le
        \left(1+\frac{\eps}{100}\right)N.
    \]

    Finally, by \cref{app:root-count}, computing the normalizer takes
    $\tcO(n)$ time and evaluating $\widetilde D$ takes $\tcO(|\cH|)$ time.
    Since $|\cH|=\tcO(\ell)$ by \cref{prop:tree-size}, the total running time
    is $\tcO(n+\ell)$. By \cref{app:root-count}, computing $\widetilde N$ uses
    $\cO(\kap)$ bits of precision, and the result has an
    $\cO(\kap)$-bit representation.
\end{proof}

\subsection{Small loss}
\label{sec:feasible-survival}
We now show that the candidate family $\cF$ contains almost all
feasible subsets of the original instance.
A feasible subset can be lost in two ways: it can be removed by index
restrictions during the table construction, or its final represented
weight can exceed $T'$ because of accumulated rounding error.
For the first source of loss, we bound the probability mass of the removed
subsets under $Q_a$ and convert this into a bound on the number of lost
feasible subsets.
For the second, we bound the total rounding error between the original
weight and the represented weight at the root.
We then combine the two bounds to show that only a small fraction of
feasible subsets are lost.

\paragraph{Small probability mass loss}
We first show that only a small amount of probability mass under $Q_a$
is lost during the restriction process. Recall that there are two types of
restriction: window restriction at an ordinary fine-stage node or the
positive-tiny leaf, and pruning.
Let $\cD\subseteq 2^{[n]}$ be the family of subsets removed by
these restrictions during the table construction.

\begin{lemma}
    \label[lemma]{lem:discarded-mass}
    Condition on an initial item-rounding outcome satisfying $|I_+|\le2B^2$.
    For some sufficiently large absolute constant $C_D$, with probability at least
    $1-10^{-3}$ over the random shifts, the event in
    \cref{lem:exact-table-mass} holds and $Q_a(\cD)\le(\eps/n)^{C_D}$.
\end{lemma}

\begin{proof}
    We first bound the mass lost to window restriction, then the mass of subsets
    with large random-shift rounding error $|E_u(X\cap I_u)|$ at some node $u$,
    and finally the mass lost to pruning among subsets with small error at
    every node.
    Recall that $\Delta=C_B^2S\kap^2$ is the error threshold defined in
    \cref{sec:construction-parameters}.
    For a fixed choice of the random shifts, let
    \[
        \cE
        :=
        \{X\subseteq[n]:\exists u,\ |E_u(X \cap I_u)|>\Delta\}.
    \]

    \begin{claim}
        The total $Q_a$-mass lost to window restriction is at most $(1/3)(\eps/n)^{C_D}$.
    \end{claim}

    \begin{proof}
        Window restrictions are applied at ordinary fine-stage nodes and the
        positive-tiny leaf.
        By \cref{lem:leaf-window-bounds,lem:fine-window-bounds},
        the $Q_a^u$-probability that an index lies outside the window at any such
        node $u$ is at most
        $e^{-\Omega(C_B^2\kap)}$.
        Since $Q_a^u$ is the marginal of $Q_a$ on $I_u$, the $Q_a$-mass
        removed by the window restriction at $u$ is also at most
        $e^{-\Omega(C_B^2\kap)}$.
        By \cref{prop:tree-size}, there are only
        $\poly(n/\eps)$ such nodes.
        Hence, by a union bound and our choice of sufficiently large $C_B$,
        the total $Q_a$-mass lost to window restriction is at most
        $\poly(n/\eps)e^{-\Omega(C_B^2\kap)} \le (\eps/n)^{C_D}/3$.
    \end{proof}

    \begin{claim}
        With probability at least $1-10^{-4}$ over the random shifts, we have
        $Q_a(\cE)\le (1/3)(\eps/n)^{C_D}$.
    \end{claim}

    \begin{proof}
        For every fixed subset $X\subseteq[n]$ and node $u$,
        \cref{lem:shift-rounding-error} gives
        \[
            \Pr_{\rm shifts}[|E_u(X\cap I_u)|>\Delta]
            \le
            2\exp\left(
            -\Omega\left(\frac{\Delta^2}{S^2\log B}\right)
            \right)
            \le
            e^{-\Omega(C_B^3\kap^3)},
        \]
        since $\Delta=C_B^2S\kap^2$ and $\log B=\cO(C_B\kap)$.
        By \cref{prop:tree-size}, there are only
        $\poly(n/\eps)$ nodes.
        Hence, by a union bound and our choice of sufficiently large $C_B$,
        for every fixed $X\subseteq[n]$ we have
        \[
            \Pr_{\rm shifts}
            [\exists u:\ |E_u(X\cap I_u)|>\Delta]
            \le
            \frac{10^{-4}}{3}(\eps/n)^{C_D}.
        \]

        By the definition of $\cE$ and linearity of expectation, we have
        $\E_{\rm shifts}[Q_a(\cE)]\le(\eps/n)^{C_D}/(3\cdot10^4)$.
        Markov's inequality therefore gives
        \[
            \Pr_{\rm shifts}\left[
            Q_a(\cE)>\frac13(\eps/n)^{C_D}
            \right]
            \le 10^{-4}.
        \]
    \end{proof}

    \begin{claim}
        On the event in \cref{lem:exact-table-mass}, the total $Q_a$-mass of
        subsets outside $\cE$ that are removed by pruning is at most
        $(1/3)(\eps/n)^{C_D}$.
    \end{claim}

    \begin{proof}
        Consider a node $u$ and a table index removed by pruning.
        For every subset $X\notin\cE$ that is first removed at this index,
        we have $|E_u(X\cap I_u)|\le\Delta$.
        On the event in \cref{lem:exact-table-mass}, all exact normalized
        counts used in the construction have polynomial total mass.
        By \cref{lem:computed-table-bounds}, every computed counting table
        has polynomial total mass and sufficiently small approximation error.
        Thus, the assumptions of \cref{lem:table-pruning} are satisfied at every
        pruning step. This lemma bounds the $Q_a^u$-mass removed at this index
        among subsets with random-shift rounding error of magnitude at most
        $\Delta$ by $6e^{\lam\Delta}\zeta$.
        Since $Q_a^u$ is the marginal of $Q_a$ on $I_u$, the corresponding
        $Q_a$-mass of full subsets is bounded by the same quantity.

        By \cref{prop:tree-size}, there are at most
        $M=\tcO(B)=\poly(n/\eps)$ processed indices at which a subset can first
        be pruned.
        Hence, summing over the index at which each removed subset is first pruned,
        the total $Q_a$-mass lost to pruning outside $\cE$ is at most
        $6e^{\lam\Delta}M\zeta$.
        By \cref{eq:rounding-scale-bounds}, we have $\lam\Delta<1$, and
        $\zeta=(\eps/n)^{C_A}$ by definition.
        Therefore, for sufficiently large $C_A$, this mass is at most
        $6e^{\lam\Delta}M\zeta \le (\eps/n)^{C_D}/3$.
    \end{proof}

    Every subset removed during the construction either fails a
    window restriction, belongs to $\cE$, or lies outside
    $\cE$ and is removed by pruning.
    Therefore, on the event in \cref{lem:exact-table-mass} and the
    good event in the second claim, we have
    \[
        Q_a(\cD)
        \le
        \frac13(\eps/n)^{C_D}
        +
        \frac13(\eps/n)^{C_D}
        +
        \frac13(\eps/n)^{C_D}
        =
        (\eps/n)^{C_D}.
    \]
    The failure probability of the second claim is at most $10^{-4}$.
    By \cref{lem:exact-table-mass}, the other event fails with
    probability at most $5\cdot10^{-5}$.
    Thus, with probability at least $1-10^{-4}-5\cdot10^{-5}>1-10^{-3}$,
    the event in \cref{lem:exact-table-mass} holds and
    $Q_a(\cD)\le(\eps/n)^{C_D}$.
\end{proof}

\paragraph{Small rounding error}
We next bound the total rounding error between the original weight and the
represented weight at the root.
Recall that the root table excludes the items rounded to zero.
For any $X\subseteq[n]$, we therefore define its final represented weight at
the root by
\[
    \rho_{\rm root}(X)
    :=
    r_{\rm root}\bigl(\pi_{\rm root}(X\cap I_{\rm root})\bigr).
\]
Since every $i\in I_0$ has rounded weight $0$, we have
\[
    a(X)=a(X\cap I_{\rm root}).
\]
Note that $|\rho_{\rm root}(X)-w(X)|$ is the total rounding error at the root,
including both the initial item rounding and the random-shift rounding,
whereas $|a(X)-w(X)|$ measures only the initial item-rounding error.
For this analysis, we define the random-shift maps and $\rho_{\rm root}(X)$
by the same rules even if the table construction aborts.
The following lemma bounds both errors.

\begin{lemma}
    \label[lemma]{lem:rounding-concentration}
    For every fixed subset $X\subseteq[n]$ and every $t>0$, we have
    \begin{equation}
        \Pr\big[|\rho_{\rm root}(X)-w(X)|>t\big]
        \le
        2\exp\!\left(
        -\frac{c t^2}
        {S^2(w(X)/T+\kap^2)+St}
        \right)
        \label{eq:root-rounding-tail}
    \end{equation}
    and
    \begin{equation}
        \Pr\big[|a(X)-w(X)|>t\big]
        \le
        2\exp\!\left(
        -\frac{c t^2}
        {S^2(w(X)/T+\kap^2)+St}
        \right)
        \label{eq:item-rounding-tail}
    \end{equation}
    for an absolute constant $c>0$.
\end{lemma}

\begin{proof}
    Fix a subset $X\subseteq[n]$.
    Decompose the root error as
    \[
        \rho_{\rm root}(X)-w(X)
        =
        \underbrace{a(X)-w(X)}_{Y}
        +
        \underbrace{\rho_{\rm root}(X)-a(X)}_{D}.
    \]
    The first term $Y$ is a sum of independent item-rounding errors.
    By \cref{lem:item-rounding}, these errors have mean zero, magnitude at
    most $S$, and total variance at most $S^2w(X)/T$.
    For the second term $D$, condition on the initial item rounding.
    By the definitions above, we have $D=E_{\rm root}(X\cap I_{\rm root})$.
    By \cref{lem:shift-rounding-error} and $\log B=\cO(\kap)$, for every real
    $\theta$ we have
    $\E_{\rm shifts}[e^{\theta D}]\le \exp\bigl(\cO(\theta^2S^2\kap^2)\bigr)$.

    Now apply \cref{cor:mixed-concentration} to $Y+D$ with
    $R=S$ and $\sigma^2=\cO(S^2\kap^2)$.
    Then, for every $t>0$, we have
    \[
        \Pr\!\left[|Y+D|>t\right]
        \le
        2\exp\!\left(
        -\frac{ct^2}
        {S^2(w(X)/T+\kap^2)+St}
        \right)
    \]
    for an absolute constant $c>0$.
    The same argument with $D=0$ gives the probability bound for
    $|a(X)-w(X)|$.
\end{proof}

\paragraph{Small count loss}
We now combine the preceding bounds to show that only a small fraction of
feasible subsets is lost.

\begin{lemma}
    \label[lemma]{lem:feasible-survival}
    With probability at least $1-0.004$, the construction does not abort,
    the event in \cref{lem:exact-table-mass} holds, and
    $|\Sol\setminus\cF|\le \eps |\Sol|/100$.
\end{lemma}

\begin{proof}
    We consider the two ways in which a feasible subset can be lost: a large
    rounding error or removal during the table construction.

    First consider the rounding error.
    Fix a feasible subset $X\in\Sol$.
    By \cref{lem:rounding-concentration}, we have
    \[
        \Pr[|a(X)-w(X)|>\Delta]
        \le
        2\exp\left(
        -\frac{c\Delta^2}
        {S^2(w(X)/T+\kap^2)+S\Delta}
        \right) = 2\exp\left(-\Omega(C_B^2\kap^2)\right)
    \]
    and
    \[
        \Pr[|\rho_{\rm root}(X)-w(X)|>\Delta]
        \le
        2\exp\left(
        -\frac{c\Delta^2}
        {S^2(w(X)/T+\kap^2)+S\Delta}
        \right) = 2\exp\left(-\Omega(C_B^2\kap^2)\right),
    \]
    since $w(X)\le T$ and $\Delta=C_B^2 S\kap^2$.
    Call a feasible subset $X$ \emph{exceptional} if either $|a(X)-w(X)|>\Delta$ or
    $|\rho_{\rm root}(X)-w(X)|>\Delta$.
    Since $\kap=\Theta(\log(n/\eps))$ and $C_B$ is sufficiently large,
    a union bound shows that any fixed feasible subset is exceptional with
    probability at most $\eps/10^7$.
    Hence the expected number of exceptional feasible subsets is at most
    $\eps|\Sol|/10^7$. By Markov's inequality,
    \[
        \Pr\left[
        \#\{\text{exceptional feasible subsets}\}
        >
        \frac{\eps}{1000}|\Sol|
        \right]
        \le
        10^{-4}.
    \]

    Now consider a nonexceptional feasible subset $X$.
    By definition, we have $a(X)\le w(X)+\Delta\le T+\Delta$ and
    $\rho_{\rm root}(X)\le w(X)+\Delta\le T+\Delta=T'$.
    Thus $X$ belongs to $\cF$ if it survives the restriction during table
    construction.
    Let $\cA$ be the family of nonexceptional feasible subsets that are
    removed by a window restriction or pruning.
    By \cref{lem:rounded-normalizer-bound}, we have $Z_a\le C_ZZ_w$
    for some constant $C_Z$ except with probability
    $5\cdot10^{-5}$.
    For every $X\in\cA$, we have $X\in\Sol$ and $a(X)\le T+\Delta$.
    On this event, \cref{lem:rounded-mass-to-count} gives
    \[
        \frac{|\cA|}{|\Sol|}
        \le
        16C_Ze^{\lam\Delta}nQ_a(\cA).
    \]
    By \cref{lem:discarded-mass}, conditional on any initial item-rounding
    outcome satisfying $|I_+|\le2B^2$, the event in
    \cref{lem:exact-table-mass} and the bound $Q_a(\cD)\le(\eps/n)^{C_D}$
    hold with probability at least $1-10^{-3}$ over the random shifts.
    Since $\cA\subseteq\cD$, we have $Q_a(\cA)\le(\eps/n)^{C_D}$ on the same event.
    Combining these bounds and using $\lam\Delta<1$ from
    \cref{eq:rounding-scale-bounds} gives
    $|\cA|/|\Sol|\le 16eC_Zn(\eps/n)^{C_D}$.
    Choosing $C_D$ sufficiently large makes the right-hand side at most
    $\eps/1000$.

    On the intersection of these events with $|I_+|\le2B^2$, the construction
    does not abort by \cref{sec:construction-validity}.
    At most $\eps|\Sol|/1000$ feasible subsets are exceptional.
    Among the nonexceptional feasible subsets, at most
    $\eps|\Sol|/1000$ are removed during table construction.
    Every other feasible subset $X$ survives the restriction during table
    construction and satisfies $\rho_{\rm root}(X)\le T'$, and hence belongs to $\cF$.
    Therefore,
    \[
        |\Sol\setminus\cF|
        \le
        \frac{\eps}{1000}|\Sol|
        +
        \frac{\eps}{1000}|\Sol|
        =
        \frac{\eps}{500}|\Sol|
        <
        \frac{\eps}{100}|\Sol|.
    \]

    Finally, the event $|I_+|>2B^2$ has probability less than $10^{-4}$
    by the bound in \cref{sec:tiny-table}.
    Conditional on $|I_+|\le2B^2$, the event in \cref{lem:discarded-mass}
    fails with probability at most $10^{-3}$.
    The event in \cref{lem:rounded-normalizer-bound} fails with probability
    at most $5\cdot10^{-5}$.
    The bound on the number of exceptional feasible subsets fails with
    probability at most $10^{-4}$.
    Thus, by a union bound, the total failure probability is at most
    $10^{-4}+10^{-3}+10^{-4}+5\cdot10^{-5}<0.004$.
\end{proof}

\subsection{Size of the candidate family}
We next show that the candidate family does not contain too many infeasible
subsets.
For $d\ge1$, define the $d$th excess layer by
\[
    \Sol_{d}
    :=
    \left\{
    X\subseteq[n]:
    T+(d-1)\frac{T}{\ell}
    <
    w(X)
    \le
    T+d\frac{T}{\ell}
    \right\}.
\]
The first excess layer is controlled by
\cref{lem:popular-weight-class}. For all higher layers, a subset can enter $\cF$
only if rounding decreases its represented weight to at most $T'$.
We show that this happens with very small probability.

\begin{lemma}
    \label[lemma]{lem:far-candidate-count}
    With probability at least $1-10^{-3}$,
    $\left|\cF\cap\bigsqcup_{d\ge2}\Sol_{d}\right|\le|\Sol|$.
\end{lemma}

\begin{proof}
    Fix $d\ge2$ and a subset $X\in\Sol_{d}$.
    For $X$ to belong to $\cF$, its represented weight at the root must
    satisfy $\rho_{\rm root}(X)\le T'=T+\Delta$.
    Therefore,
    \[
        w(X)-\rho_{\rm root}(X)
        \ge
        w(X)-T'
        >
        (d-1)\frac{T}{\ell}-\Delta \geq \frac{dT}{4\ell}
    \]
    where the last inequality follows from the fact that $\Delta\ell/T<1/10$ in
    \cref{eq:rounding-scale-bounds}.
    Thus, even if we ignore all window restriction and pruning, we have
    \[
        \Pr[X\in\cF]
        \le
        \Pr\left[
        |\rho_{\rm root}(X)-w(X)|
        >
        \frac{dT}{4\ell}
        \right].
    \]

    Set $t:=dT/(4\ell)$.
    Since $X\in\Sol_{d}$, we have
    $w(X)/T\le1+d/\ell$.
    By \cref{lem:rounding-concentration} and using $S = T/B$, we obtain
    \[
        \Pr[X\in\cF]
        \le
        2\exp\left(
        -\Omega\left(
        \frac{(dB/\ell)^2}
        {\kap^2+1+d/\ell+dB/\ell}
        \right)
        \right).
    \]
    By \cref{eq:rounding-resolution}, we have
    $B/\ell\ge\kap^{C_B}$.
    Hence, for sufficiently large $C_B$, the denominator above is
    $\cO(dB/\ell)$, and therefore
    \[
        \Pr[X\in\cF]
        \le
        2\exp\left(
        -\Omega\left(\frac{dB}{\ell}\right)
        \right)
        \le
        2e^{-1000d\kap}.
    \]
    By \cref{lem:popular-weight-class}, we also have
    $|\Sol_{d}|\le n^d|\Sol|$.
    Hence, by linearity of expectation,
    \[
        \E\left|\cF\cap\bigsqcup_{d\ge2}\Sol_{d}\right|
        \le
        |\Sol|\sum_{d\ge2}2n^d e^{-1000d\kap}
        \le
        (\eps/n)^{100}|\Sol|,
    \]
    using $\kap\ge\log_2(100n/\eps)$.
    Markov's inequality then gives
    \[
        \Pr\left[
        \left|\cF\cap\bigsqcup_{d\ge2}\Sol_{d}\right|
        >
        |\Sol|
        \right]
        \le
        (\eps/n)^{100}
        <
        10^{-3}.
    \]
\end{proof}

Combining the loss bound with the excess-layer bound gives
the two properties needed for sampling: almost all feasible subsets belong
to $\cF$, while $\cF$ is not much larger than $\Sol$.
We formalize these properties in the following proposition.

\begin{proposition}
    \label[proposition]{prop:candidate-guarantees}
    With probability at least $0.99$, the construction does not abort,
    the event in \cref{lem:exact-table-mass} holds, and the candidate
    family $\cF$ satisfies
    \[
        |\Sol\cap\cF|
        \ge
        \left(1-\frac{\eps}{100}\right)|\Sol|,
        \qquad
        N:=|\cF|
        \le
        C_s\frac{n\kap^2}{\ell}|\Sol|
    \]
    for a sufficiently large absolute constant $C_s$.
\end{proposition}

\begin{proof}
    By \cref{lem:feasible-survival}, except with probability $0.004$,
    the construction does not abort, the event in \cref{lem:exact-table-mass}
    holds, and
    $|\Sol\setminus\cF|\le \eps |\Sol|/100$.
    Therefore,
    $|\Sol\cap\cF|=|\Sol|-|\Sol\setminus\cF|\ge\left(1-\eps/100\right)|\Sol|$.

    For the upper bound on $N$, every candidate is either feasible or belongs
    to one of the excess layers. Hence
    \[
        N
        =
        |\cF|
        \le
        |\Sol|
        +
        |\Sol_{1}|
        +
        \left|
        \cF\cap\bigsqcup_{d\ge2}\Sol_{d}
        \right|.
    \]
    By \cref{lem:popular-weight-class}, we have
    $|\Sol_{1}|\le15000nL^2|\Sol|/\ell$, where
    $L:=\lceil\log_2(4n)\rceil\le\kap$.
    By \cref{lem:far-candidate-count}, except with probability $10^{-3}$, we have
    $\left|\cF\cap\bigsqcup_{d\ge2}\Sol_{d}\right|\le|\Sol|$.
    Thus,
    \[
        N
        \le
        \left(
        2+\frac{15000nL^2}{\ell}
        \right)|\Sol|
        \le
        C_s\frac{n\kap^2}{\ell}|\Sol|
    \]
    for a sufficiently large absolute constant $C_s$, since $L\le\kap$ and
    $\ell<8n$.
    By a union bound, these events hold simultaneously with
    probability at least $1-0.004-10^{-3}>0.99$.
\end{proof}

\section{Sampling candidates}
\label{sec:candidate-sampling}
To approximate the number of feasible subsets in the original instance, we use a
sampling-to-count framework: we estimate the fraction of feasible candidates, namely
$|\cF\cap\Sol|/|\cF|$. To estimate this fraction, we sample candidates from $\cF$ and
test their feasibility using their original weights. Here, we use the tree constructed
in \cref{sec:final-table} to sample from a distribution close to uniform on $\cF$.

To achieve a near-linear-time algorithm, we need a near-linear-time sampling procedure.
To that end, we will directly generate the original weights of samples without
explicitly constructing the samples.

\paragraph{Definitions \& Phases}
Recall the popular-weight parameter $\ell$ from \cref{lem:popular-weight-class}, which
is a power of two. We call an item $i$ \emph{light} if $w_i\le T/\ell$ and \emph{heavy}
otherwise. Let $L\subseteq[n]$ be the set of light items. Recall that, for
$m\in\{2,4,\ldots,B^2\}$, the ordinary classes are $I_m:=\{i\in[n]:T/m<w_i\le 2T/m\}$.
If $m\le\ell$, then every item in $I_{m}$ is heavy. Otherwise, since both $m$ and $\ell$
are powers of two, we have $m\ge 2\ell$, and hence every item in $I_{m}$ is light. Thus,
every leaf in the ordinary classes consists entirely of either light items or heavy
items. Let $\cL$ be the set of leaves in the tree, including the leaf corresponding to
$I_{+}$. Partition the leaves according to the weight classes from which they are
constructed. Let $\cL_l$ consist of the ordinary leaves in $I_m$ with $m>\ell$, together
with the leaf corresponding to $I_{+}$, and let $\cL_h$ consist of the ordinary leaves
in $I_m$ with $m\le\ell$. Thus, $\cL_l$ and $\cL_h$ are the light and heavy leaves,
respectively. For any subset $X\subseteq[n]$, define its \emph{leaf subset-size vector}
by
\[
    \mathbf{k}(X):=\bigl(|X\cap I_g|\bigr)_{g\in\cL}.
\]

The procedure has three main phases.
\begin{enumerate}
    \item \textbf{Backtracking.} We backtrack through the counting tree to produce a
        subset-size vector $\mathbf{k}=(k_g)_{g\in\cL}$, called a
        \emph{compressed sample}. Note that we \emph{do not} determine which items are
        selected at this stage.

    \item \textbf{Batched sampling.} Independently of backtracking, we generate, in a
        batch, the original weights $w(Y)$ of pairwise-independent
        \emph{uniformly random} subsets $Y\subseteq L$. For each corresponding subset
        $Y$, we also compute the vector
        $\mathbf{H}:=(H_g)_{g\in\cL_l}=\bigl(|Y\cap I_g|\bigr)_{g\in\cL_l}$.

    \item \textbf{Repair.} Given a compressed sample $\mathbf{k}$ and a vector
        $\mathbf{H}$ corresponding to a subset $Y$ from batched sampling, we modify $Y$
        within each light leaf $g\in\cL_l$ to have the requested size $k_g$, updating
        the original weight. For each heavy leaf $g\in\cL_h$, we directly sample a
        uniform subset of $I_g$ with size $k_g$ and add its original weight to the
        sample's total.
\end{enumerate}
After the repair, we obtain the original weight $w(X)$ of the resulting candidate $X$
and can test whether $w(X)\le T$.

In the following subsections, we discuss the three phases more formally and then analyze
the resulting sampler in \cref{sec:uniform-sampling}.

\subsection{Backtracking}
\label{sec:backtracking}
The following lemma shows that backtracking produces a compressed sample whose
distribution is close to that of the leaf subset-size vector of a uniformly random
candidate.

\begin{lemma}
    \label[lemma]{lem:backtracking-sampler}
    Condition on the tree construction in \cref{sec:final-table} not aborting and on the
    event in \cref{lem:exact-table-mass}. Assume $\cF\ne\varnothing$. Let $\cP$ be the
    distribution of $\mathbf{k}(X)$ when $X\sim\operatorname{Unif}(\cF)$. Then there is
    a procedure that produces a vector $\mathbf{k}=(k_g)_{g\in\cL}$ whose distribution
    $\widetilde{\cP}$ satisfies $d_{\mathrm{TV}}(\widetilde{\cP},\cP)\le\tcO(\ell\nu)$.
    The procedure takes $\tcO(\ell)$ time.
\end{lemma}

\begin{proof}
    We describe the backtracking procedure as follows. Recall that $\cH$ is the selected
    index set that defines $\cF$, and that $r^*$ is the largest represented weight among
    the indices in $\cH$. We choose a root index $z\in\cH$ with probability proportional
    to $e^{\lam(r(z)-r^*)}\widetilde q_{\rm root}(z)$. We then recursively choose
    predecessor indices according to the type of node.
    \begin{itemize}
        \item Suppose $u$ is a merging node with children $L$ and $R$, and index $z$ has
            been selected at $u$. Say that child indices $x$ and $y$ are
            \emph{compatible} with $z$ if they merge to form $z$ under the corresponding
            merge rule defined in \cref{sec:local-tables}.\footnote{At a fine-stage
                merging node, if $x=(k_L,\sigma_L)$, $y=(k_R,\sigma_R)$, and $z=(k,\sigma)$,
                compatibility means $k=k_L+k_R$ and $\sigma=\sigma_L+\sigma_R+ek_R$, where
                $e$ is the width of the interval covered by the left child; see
                \cref{eq:fine-merge}. At a coarse-stage or final merging node, compatibility
                means $x+y=z$.} Among all pairs of selected child indices $(x,y)$ that are
            compatible with $z$, choose $(x,y)$ with probability proportional to
            $\widetilde q_L(x)\widetilde q_R(y)$. We then recursively backtrack from $x$
            and $y$.
        \item Suppose $u$ is a spacing conversion node with child $v$, and index $z$ has
            been selected at $u$. Among all selected child indices $x$ that are mapped
            to $z$ under $\phi_v$ in \cref{eq:rounded-index}, choose $x$ with
            probability proportional to $e^{-\lam(r_u(z)-r_v(x))} \widetilde q_v(x)$. We
            then continue backtracking from $x$.
        \item At a leaf $g$, the selected index specifies a subset size $k_g$. We record
            $k_g$ and stop along this branch.
    \end{itemize}
    The procedure returns $\mathbf{k}:=(k_g)_{g\in\cL}$.

    Consider the same procedure using the exact normalized counts. We show that its
    output has distribution $\cP$. The items in $I_{0}$ can be ignored: every subset in
    $\cF_{\cH}$ has exactly $2^{|I_{0}|}$ extensions to $\cF$, all with the same leaf
    subset-size vector. For every $z\in\cH$, we have
    \[
        e^{\lam(r_{\rm root}(z)-r^*)}q_{\rm root}^{\cF_{\rm root}}(z)
        = \frac{e^{-\lam r^*}}{Z_a^{\rm root}}N_{\rm root}^{\cF_{\rm root}}(z).
    \]
    Note that the factor $e^{-\lam r^*}/Z_a^{\rm root}$ does not depend on $z$. Hence
    the root index is chosen in proportion to the number of subsets it represents. For a
    merging node $u$, a compatible pair $(x,y)$ is chosen with probability proportional
    to
    \[
        q_L^{\cF_{L}}(x)q_R^{\cF_{R}}(y)
        = \frac{e^{-\lam r_u(z)}}{Z_a^u}N_L^{\cF_{L}}(x)N_R^{\cF_{R}}(y),
    \]
    and for a spacing conversion, a predecessor $x$ is chosen with probability
    proportional to
    \[
        e^{-\lam(r_u(z)-r_v(x))}q_v^{\cF_{v}}(x)
        = \frac{e^{-\lam r_u(z)}}{Z_a^u}N_v^{\cF_{v}}(x).
    \]
    In both cases, the common factor also cancels upon normalization. Thus, conditioned
    on the current index, exact backtracking chooses each predecessor index or pair of
    indices in proportion to the number of subsets it represents. Together with the root
    selection and the observation about $I_{0}$, this shows that $\mathbf{k}$ has
    distribution $\cP$.

    We now bound the error introduced by using the computed normalized counts. On the
    event in \cref{lem:exact-table-mass}, \cref{lem:computed-table-bounds} implies that
    every entry in a computed counting table differs from the corresponding exact entry
    by a factor $e^{\pm\nu}$. Therefore, the root and spacing-conversion weights differ
    from their exact values by a factor $e^{\pm\nu}$, while the merging-node weights
    differ by a factor $e^{\pm2\nu}$. After normalization, these multiplicative errors
    change the distribution used at each backtracking choice by only $\cO(\nu)$ in total
    variation. Each weighted choice can be implemented with an additional $\cO(\nu)$
    total-variation error in $\tcO(1)$ time per weight. Finally, the backtracking
    procedure iterates over $\tcO(\ell)$ table entries in total and makes at most
    $\tcO(\ell)$ randomized choices by \cref{prop:tree-size}. Hence, coupling the exact
    and implemented backtracking procedures and summing these errors gives
    $d_{\mathrm{TV}}(\widetilde{\cP},\cP) = \tcO(\ell\nu)$, and the running time is
    $\tcO(\ell)$.
\end{proof}

\subsection{Batched sampling \& repair}
\label{sec:batch-sampling}
The next lemma gives a way to generate, in a batch, the weights of $N_s$
pairwise-independent uniformly random subsets of $[m]$, without explicitly constructing
the subsets. Given a partition of $[m]$ into groups, it also computes, for each sample,
how many items are selected from each group.

\begin{lemma}
    \label[lemma]{lem:batch-weight-sums}
    Let $b_1,\ldots,b_m$ be item weights and let $N_s>1$ be a power of two. The weights
    of $N_s$ pairwise-independent uniformly random subsets $Y_1, \ldots, Y_{N_s}$ of
    $[m]$ can be generated in $\cO(m+N_s\log N_s)$ time. Moreover, given an item and a
    sample index, we can determine whether the item is selected in that sample in
    $\cO(\log N_s)$ time. Finally, if the $m$ items are partitioned into $D$ groups
    $G_1,\ldots,G_D$, then for each sample $Y_j$ we can compute the vector
    $\bigl(|Y_j\cap G_g|\bigr)_{g\in[D]}$. Computing these vectors for all $N_s$ samples
    takes $\tcO(m+D N_s)$ total additional time.
\end{lemma}
\begin{proof}
    Write $N_s=2^d$. We identify the samples with labels $u\in\bF_2^d$. For every item
    $i$, independently choose a uniformly random seed
    $(a_i^*,c_i)\in\bF_2^d\times\bF_2$. For each sample index $u\in\bF_2^d$, define the
    membership indicator of item $i$ by
    \[
        B_i(u):=\1\{\langle a_i^*,u\rangle+c_i=1\pmod 2\},
    \]
    and define the corresponding sample subset by
    \[
        Y_u:=\{i\in[m]:B_i(u)=1\}.
    \]
    For a fixed $u$, each $B_i(u)$ is a fair bit, and these bits are independent over
    $i$ because the seeds $(a_i^*,c_i)$ are independent. Hence $Y_u$ is a uniformly
    random subset of $[m]$. Now fix distinct $u,v\in\bF_2^d$. Since $(u,1)$ and $(v,1)$
    are distinct nonzero vectors in $\bF_2^{d+1}$, they are linearly independent.
    Therefore, for a uniform seed $(a_i^*,c_i)\in\bF_2^{d+1}$,
    \[
        \bigl(B_i(u),B_i(v)\bigr)
        = \bigl(\langle (a_i^*,c_i),(u,1)\rangle,
        \langle (a_i^*,c_i),(v,1)\rangle\bigr)
    \]
    is uniform on $\bF_2^2$. Since the seeds are independent across items, $Y_u$ and
    $Y_v$ are independent uniformly random subsets.

    It remains to compute the weights of all $N_s$ subsets efficiently. For each
    $a\in\bF_2^d$, group together all items whose seed satisfies $a_i^*=a$, and define
    their signed total weight by
    \[
        A(a):=\sum_{i:a_i^*=a}(-1)^{c_i}b_i.
    \]
    Its Walsh--Hadamard transform is defined by
    \[
        \widehat{A}(u)
        = \sum_{a\in\bF_2^d}(-1)^{\langle a,u\rangle}A(a)
        = \sum_{i=1}^m(-1)^{\langle a_i^*,u\rangle+c_i}b_i.
    \]
    For the sample $Y_u$, an unselected item contributes $+b_i$ to $\widehat{A}(u)$ and
    a selected item contributes $-b_i$. Therefore, the weight of $Y_u$ is
    \[
        \sum_{i\in Y_u}b_i
        = \frac{\sum_{i=1}^m b_i-\widehat{A}(u)}{2}.
    \]

    Generating and storing the $m$ seeds takes $\cO(m)$ time. Constructing the array $A$
    takes $\cO(m+N_s)$ time, and the Walsh--Hadamard transform takes $\cO(N_s\log N_s)$
    time by \cref{lem:walsh-hadamard}. Thus the total running time is
    $\cO(m+N_s\log N_s)$. Moreover, we can determine whether item $i$ is selected in
    $Y_u$ by evaluating $B_i(u)$ from the stored seed $(a_i^*,c_i)$ in $\cO(\log N_s)$
    time.

    Finally, suppose the items are partitioned into groups $G_1,\ldots,G_D$. For each
    group $G_g$, apply the same construction with unit weights and the same seeds:
    \[
        A_g(a):=\sum_{\substack{i\in G_g\\a_i^*=a}}(-1)^{c_i},
        \qquad
        \widehat{A}_g(u)=\sum_{i\in G_g}(-1)^{\langle a_i^*,u\rangle+c_i}.
    \]
    Then $|Y_u\cap G_g|=(|G_g|-\widehat{A}_g(u))/2$. Constructing all arrays $A_g$ takes
    $\cO(m+D N_s)$ time in total, and the $D$ transforms take $\cO(D N_s\log N_s)$ time
    by \cref{lem:walsh-hadamard}. Hence, the vectors
    $\bigl(|Y_u\cap G_g|\bigr)_{g\in[D]}$ for all $N_s$ samples can be computed in total
    additional time $\tcO(m+D N_s)$.
\end{proof}

We now provide a general repair procedure for changing the size of a uniformly random
subset so that the resulting subset is uniform among all subsets of a requested size.
\begin{lemma}
    \label[lemma]{lem:uniform-subset-repair}
    Let $Y$ be a uniformly random subset of a set of $m$ items, and fix
    $k\in\{0,\ldots,m\}$. Suppose $H:=|Y|$ is given and membership in $Y$ can be checked
    in $\tcO(1)$ time. Starting from $Y$, there is a procedure that adds or removes
    exactly $|H-k|$ items and produces a uniformly random subset of size $k$. The
    expected running time of the procedure is $\tcO\bigl(\sqrt{m}+|k-m/2|+1\bigr)$.
\end{lemma}

\begin{proof}
    If $m=0$, the claim is immediate, so assume $m\ge1$. Let $d:=|H-k|$. If $d=0$, no
    change is needed. Suppose $d>0$. The \emph{available} items are those in $Y$ when
    $H>k$ (for removal) and those outside $Y$ when $H<k$ (for addition). All other items
    are \emph{unavailable}. Let $A$ denote the number of available items. Thus,
    \[
        A=\begin{cases}
            H, & H>k,\\
            m-H, & H<k.
        \end{cases}
    \]
    To choose the $d$ available items, we inspect the $m$ items in a uniformly random
    order, adding each available item to $Y$ or removing it from $Y$, as appropriate,
    until $d$ items have been changed.

    Conditional on $Y$, the procedure selects a uniformly random subset of the available
    items with size $d$. Since $Y$ is uniformly random and the procedure treats all $m$
    items symmetrically while always producing a subset of size $k$, the resulting
    subset is uniform among all subsets of size $k$.

    For the running time, let $R$ be the number of items inspected by the procedure,
    with $R=0$ when $d=0$. First condition on $Y$ with $d>0$. The procedure stops at the
    $d$th available item. Let $G_0$ be the number of unavailable items encountered
    before the first available item, let $G_r$ be the number of unavailable items
    encountered between the $r$th and $(r+1)$st available items for $1\leq r<A$, and let
    $G_A$ be the number of unavailable items encountered after the last available item.
    Then
    \[
        G_0+\cdots+G_A=m-A,
        \qquad\text{and}\qquad
        R=d+\sum_{r=0}^{d-1}G_r.
    \]

    Since the ordering is uniformly random, every possible $(G_0,\ldots,G_A)$ is equally
    likely. By symmetry and the identity $G_0+\cdots+G_A=m-A$, we have
    $\E[G_r\mid Y]=(m-A)/(A+1)$ for every $r\in\{0,\ldots,A\}$. Consequently,
    \[
        \E[R\mid Y]
        = d+\sum_{r=0}^{d-1}\E[G_r\mid Y]
        = d+d\frac{m-A}{A+1}
        = \frac{d(m+1)}{A+1}.
    \]
    If $d>0$ and $m/4\le H\le3m/4$, then $A\ge m/4$, so $\E[R\mid Y]\leq4d$. This bound
    also holds when $d=0$. We also always have $R\leq m$. Hence, splitting according to
    whether $H\in[m/4,3m/4]$, we have
    \[
        \E[R]\leq 4\E[|H-k|]+m\Pr\left[H\notin[m/4,3m/4]\right].
    \]
    Since $Y$ is a uniformly random subset of the $m$ items, we have
    $H\sim\operatorname{Bin}(m,1/2)$. Hence, by Chebyshev's inequality,
    $\Pr[H\notin[m/4,3m/4]]\leq 4/m$. Also, we have
    $\E[|H-m/2|]\leq\sqrt{\Var(H)}=\sqrt m/2$. Using the triangle inequality,
    $|H-k|\leq |H-m/2|+|k-m/2|$, and combining the above inequalities, we obtain
    \[
        \E[R]
        \leq 4\E\left[\left|H-\frac{m}{2}\right|\right]
        +4\left|k-\frac{m}{2}\right|+4
        \leq 2\sqrt m+4\left|k-\frac{m}{2}\right|+4.
    \]
    Finally, generating the random ordering lazily and checking membership in $Y$ takes
    $\tcO(1)$ time per item. Therefore, the expected running time is
    $\tcO\bigl(\sqrt{m}+|k-m/2|+1\bigr)$.
\end{proof}

\subsection{Uniform sampling}
\label{sec:uniform-sampling}
We now combine the preceding techniques to compute the original weights of
$N_s = \Theta\bigl(n\kap^2/(\ell \eps^2)\bigr)$ sampled candidates in a batch, where
$N_s>1$ is chosen to be a power of two.

\paragraph{Sampling.}
Our sampling procedure is the following:
\begin{enumerate}
    \item We use \cref{lem:backtracking-sampler} to independently generate $N_s$
        compressed samples $\mathbf{k}^{(1)},\ldots,\mathbf{k}^{(N_s)}$.
    \item We apply \cref{lem:batch-weight-sums} to the light items $L$ with their
        original weights, using the partition of $L$ into the light leaves
        $(I_g)_{g\in\cL_l}$ and the additional group $I_{0}$. This generates, in a
        batch, the original weights $w(Y^{(1)}),\ldots,w(Y^{(N_s)})$ of $N_s$
        pairwise-independent uniformly random subsets
        $Y^{(1)},\ldots,Y^{(N_s)}\subseteq L$. For each $Y^{(j)}$, the lemma also
        computes its leaf subset-size vector restricted to the light leaves,
        \[
            \mathbf{H}^{(j)}:=(H_g^{(j)})_{g\in\cL_l}
            = \bigl(|Y^{(j)}\cap I_g|\bigr)_{g\in\cL_l}.
        \]
        No cardinality is needed for $I_{0}$, since it will not be repaired.

    \item For each sample $j$ and each light leaf $g\in\cL_l$, we apply
        \cref{lem:uniform-subset-repair} with $Y=Y^{(j)}\cap I_g$, $H=H_g^{(j)}$, and
        $k=k_g^{(j)}$. This changes exactly $|H_g^{(j)}-k_g^{(j)}|$ item memberships,
        and we update the sample's original weight after each change.

    \item For each sample $j$ and each heavy leaf $g\in\cL_h$, we directly sample a
        uniformly random subset of $I_g$ with size $k_g^{(j)}$ and add its original
        weight to the sample's total.
\end{enumerate}
The batched-sampling randomness is independent of the backtracking randomness. The
repair and heavy-item sampling use fresh randomness, independently across leaves and
samples and independently of both.

\paragraph{Analysis.}
We first bound the number and sizes of the light leaves. We then show that repairing the
light items for each sample takes expected $\tcO(\ell)$ time. Lastly, we show that each
compressed sample requests $\tcO(\ell)$ heavy items, which can be sampled in total
$\tcO(\ell)$ time.

\begin{lemma}
    \label[lemma]{lem:light-leaf-bounds}
    Condition on the tree construction in \cref{sec:final-table} not aborting. Then
    $|\cL_l|=\tcO(\sqrt{\ell})$ and $\sum_{g\in\cL_l}\sqrt{|I_g|}=\tcO(\ell)$.
\end{lemma}

\begin{proof}
    Consider a nonempty ordinary light class $I_{m}$, so $m>\ell$. Note that every item
    in $I_{m}$ has weight greater than $T/m$. Since all items in this class are light,
    the guarantee of $\ell$ in \cref{lem:popular-weight-class} gives
    \[
        |I_{m}|\frac{T}{m}<\sum_{i\in I_{m}}w_i<\frac{T}{2},
    \]
    and hence $|I_{m}|<m/2$. Recall that $U_m$ is the interval of rounded weight indices
    used for $I_{m}$. By \cref{fact:class-index-range}, the number of leaves in $I_{m}$
    is $|U_m|=\cO(B/\sqrt{m}+1)$. Let $G_m$ be the set of leaves in $I_{m}$, so
    $|G_m|=|U_m|$. The leaves in $I_{m}$ partition the items of the class, so
    $\sum_{g\in G_m}|I_g| = |I_{m}|$. By Cauchy--Schwarz,
    \[
        \sum_{g\in G_m}\sqrt{|I_g|}
        \le\sqrt{|U_m|\sum_{g\in G_m}|I_g|}
        = \sqrt{|U_m|\,|I_{m}|}
        = \cO \left(\sqrt{B\sqrt{m}+m}\right).
    \]
    Let $M_\ell:=\{m\in\{2,4,\ldots,B^2\}:m>\ell,\ I_m\ne\varnothing\}$ be the set of
    indices of nonempty ordinary light classes. Therefore, summing over $m\in M_\ell$
    and using $\sqrt{B\sqrt m+m}\le \sqrt{B}\,m^{1/4}+\sqrt m$, we have
    \[
        \sum_{\substack{g\in\cL_l\\g\text{ is an ordinary leaf}}}\sqrt{|I_g|}
        \le\cO\left(
        \sum_{m\in M_\ell}\sqrt{B}\,m^{1/4}+\sum_{m\in M_\ell}\sqrt m
        \right)
        = \cO(B).
    \]
    Similarly, the number of ordinary light leaves is
    \[
        \sum_{m\in M_\ell}|U_m|
        \le\sum_{m\in M_\ell}\cO\left(\frac{B}{\sqrt m}+1\right)
        = \cO\left(\frac{B}{\sqrt\ell}+\log B\right)
        = \tcO(\sqrt{\ell}),
    \]
    where we use $B=\tcO(\ell)$. The leaf corresponding to $I_{+}$ is the only
    additional light leaf. Since the tree construction in \cref{sec:final-table} does
    not abort, we have $|I_{+}|\le 2B^2$, so this leaf contributes at most $\cO(B)$ to
    the sum of $\sqrt{|I_g|}$. Therefore,
    \[
        |\cL_l|=\sum_{m\in M_\ell}|U_m|+1=\tcO(\sqrt{\ell}),
    \]
    and
    \[
        \sum_{g\in\cL_l}\sqrt{|I_g|}
        = \sum_{\substack{g\in\cL_l\\g\text{ is an ordinary leaf}}}\sqrt{|I_g|}
        +\sqrt{|I_{+}|}
        = \cO(B)=\tcO(\ell).
    \]
\end{proof}

We next show that, for each sample $j$, the subsets $Y^{(j)}\cap I_g$ in all light
leaves can be repaired to match the compressed sample $\mathbf{k}^{(j)}$ in expected
total time $\tcO(\ell)$.

\begin{lemma}
    \label[lemma]{lem:light-repair-time}
    Condition on the tree construction in \cref{sec:final-table} not aborting. Fix
    $j\in[N_s]$ and the corresponding compressed sample $\mathbf{k}^{(j)}$. For every
    light leaf $g\in\cL_l$, the uniformly random subset $Y^{(j)}\cap I_g$ can be
    repaired into a uniformly random subset of $I_g$ with size $k_g^{(j)}$ by changing
    exactly $|H_g^{(j)}-k_g^{(j)}|$ item memberships. All such repairs can be performed
    in expected total time $\tcO(\ell)$.
\end{lemma}
\begin{proof}
    For each light leaf $g\in\cL_l$, we apply \cref{lem:uniform-subset-repair} with
    $m=|I_g|$, $Y=Y^{(j)}\cap I_g$, and $k=k_g^{(j)}$. Indeed, by
    \cref{lem:batch-weight-sums} and independence from backtracking, $Y^{(j)}\cap I_g$
    remains a uniformly random subset of $I_g$ after fixing $\mathbf{k}^{(j)}$. Thus,
    $Y^{(j)}\cap I_g$ can be repaired into a uniformly random subset of $I_g$ with size
    $k_g^{(j)}$ by changing exactly $|H_g^{(j)}-k_g^{(j)}|$ item memberships.

    The same lemma bounds the expected time for this repair by
    \[
        \tcO\left(\sqrt{|I_g|}+\left|k_g^{(j)}-\frac{|I_g|}{2}\right|+1\right).
    \]

    \begin{claim}
        \[
            \sum_{g\in\cL_l}\left|k_g^{(j)}-\frac{|I_g|}{2}\right|=\tcO(\ell).
        \]
    \end{claim}

    \begin{proof}
        Recall that the tilted mean subset size at leaf $g$ is $\bar k_g=|I_g|p_g$,
        where $p_g=1/(1+e^{\lam a_g})$. Since $p_g\leq 1/2$, we have
        $\bar k_g\leq |I_g|/2$, so the triangle inequality gives
        \[
            \left|k_g^{(j)}-\frac{|I_g|}{2}\right|
            \leq |k_g^{(j)}-\bar k_g|+\left(\frac{|I_g|}{2}-\bar k_g\right).
        \]
        Since $k_g^{(j)}$ is a selected leaf index, the leaf-window restriction in
        \cref{eq:leaf-window} gives $|k_g^{(j)}-\bar k_g|\leq \tcO(\sqrt{|I_g|}+1)$.
        Summing over $g\in\cL_l$ and applying \cref{lem:light-leaf-bounds} gives
        \[
            \sum_{g\in\cL_l}|k_g^{(j)}-\bar k_g|
            \leq\tcO\left(\sum_{g\in\cL_l}\sqrt{|I_g|}+|\cL_l|\right)
            = \tcO(\ell).
        \]

        It remains to bound the total difference between the uniform and tilted means.
        Define $h(x):=1/2-1/(1+e^x)$. Since $h(0)=0$ and
        $0\leq h'(x)=e^x/(1+e^x)^2\leq 1/4$ for every $x\geq0$, we have
        $0\leq h(x)\leq x/4$ for $x\geq0$. Substituting $x=\lam a_g$ gives
        $0\leq 1/2-p_g\leq\lam a_g/4$. Consequently,
        \[
            \sum_{g\in\cL_l}\left(\frac{|I_g|}{2}-\bar k_g\right)
            = \sum_{g\in\cL_l}|I_g|\left(\frac12-p_g\right)
            \leq\frac{\lam}{4}\sum_{g\in\cL_l}|I_g|a_g.
        \]
        For the ordinary light items, \cref{lem:item-rounding} gives $a_i\leq 2w_i$,
        while their total original weight is less than $T/2$ by
        \cref{lem:popular-weight-class}. Thus, they contribute less than $T$ to the last
        sum. The leaf corresponding to $I_{+}$ contributes at most
        $|I_{+}|\tau \leq 2B^2\tau=2T$. Therefore,
        \[
            \sum_{g\in\cL_l}\left(\frac{|I_g|}{2}-\bar k_g\right)
            \leq\frac{3\lam T}{4}\leq 6\ell\kap=\tcO(\ell),
        \]
        where we use $\lam T\leq8\ell\kap$ from \cref{lem:tilt-computation}.

        Combining the two bounds proves the claim.
    \end{proof}

    By linearity of expectation, the repairs over all light leaves take expected total
    time
    \[
        \tcO\left(
        \sum_{g\in\cL_l}\sqrt{|I_g|}
        +\sum_{g\in\cL_l}\left|k_g^{(j)}-\frac{|I_g|}{2}\right|+|\cL_l|
        \right)
        = \tcO(\ell),
    \]
    where the last equality follows from \cref{lem:light-leaf-bounds} and the claim.
    Lastly, the subsets $Y^{(j)}\cap I_g$ and the random orderings are independent
    across light leaves, so the repaired subsets are also independent.
\end{proof}

For heavy leaves, the tilted inclusion probabilities may be far from $1/2$, so repairing
could require changing many item memberships. We therefore sample the heavy items
directly. The next lemma shows that every compressed sample requests only $\tcO(\ell)$
heavy items in total, which can be sampled in $\tcO(\ell)$ time.

\begin{lemma}
    \label[lemma]{lem:heavy-sampling-time}
    Fix a compressed sample $\mathbf{k}=(k_g)_{g\in\cL}$. Then
    $\sum_{g\in\cL_h}k_g=\tcO(\ell)$. Moreover, for each heavy leaf $g\in\cL_h$, we can
    sample a uniformly random subset of $I_g$ with size $k_g$, independently across the
    heavy leaves, in total time $\tcO(\ell)$.
\end{lemma}

\begin{proof}
    Heavy items belong to the ordinary classes $I_{m}$ with $m\le\ell$. For each such
    class $I_m$, let $G_m$ be its set of leaves. Then
    \[
        \sum_{g\in G_m}\bar k_g
        = \sum_{g\in G_m}|I_g|p_g
        = \sum_{i\in I_{m}}p_i^a
        = \E_{X\sim Q_a}\bigl[|X\cap I_{m}|\bigr]
        = \cO(m)
    \]
    by \cref{lem:rounded-class-size}. Since $m$ ranges over powers of two from $2$ to
    $\ell$, we have
    \[
        \sum_{g\in\cL_h}\bar k_g
        = \cO\left(\sum_{m\le\ell}m\right)=\cO(\ell).
    \]
    At each heavy leaf $g$, the leaf window in \cref{eq:leaf-window} gives
    $k_g\le\bar k_g+\tcO(\sqrt{\bar k_g}+1)$. By \cref{fact:class-index-range}, each
    nonempty ordinary class $I_{m}$ has $\cO(B/\sqrt{m}+1)$ leaves. Thus, the number of
    heavy leaves is bounded above by
    \[
        |\cL_h|\le\sum_{m\le\ell}\cO\left(\frac{B}{\sqrt m}+1\right)
        = \cO(B+\log\ell)=\tcO(\ell).
    \]
    By Cauchy--Schwarz, we then obtain the desired bound
    \[
        \sum_{g\in\cL_h}k_g
        \le\sum_{g\in\cL_h}\bar k_g
        +\tcO\left(\sum_{g\in\cL_h}\sqrt{\bar k_g}+|\cL_h|\right)
        \le\cO(\ell)
        +\tcO\left(\sqrt{|\cL_h|\sum_{g\in\cL_h}\bar k_g}+|\cL_h|\right)
        = \tcO(\ell).
    \]

    At each heavy leaf $g$, we sample a uniformly random subset of $I_g$ with size $k_g$
    in $\tcO(k_g+1)$ time. Therefore, the total time over all heavy leaves is
    \[
        \tcO\left(\sum_{g\in\cL_h}k_g+|\cL_h|\right)=\tcO(\ell).
    \]
    Using independent randomness for different leaves gives independent uniformly random
    subsets across the heavy leaves.
\end{proof}

Combining the preceding lemmas gives the following guarantee for the sampling procedure.

\begin{proposition}
    \label[proposition]{prop:candidate-sampling}
    Condition on the tree construction in \cref{sec:final-table} not aborting and on the
    event in \cref{lem:exact-table-mass}. Assume $\cF\ne\varnothing$. Given the tree of
    counting tables returned by \cref{prop:tree-time}, there is a randomized procedure
    that runs in expected time $\tcO(n+N_s\ell)$ and outputs
    $\widetilde W^{(1)},\ldots,\widetilde W^{(N_s)}$ satisfying the following
    distributional guarantee. Let $\widetilde{\cW}$ denote the joint distribution of
    $\bigl(\widetilde W^{(1)},\ldots,\widetilde W^{(N_s)}\bigr)$. Then there are
    pairwise-independent random candidates $X^{(1)},\ldots,X^{(N_s)}$, each uniformly
    distributed over $\cF$, such that
    $d_{\mathrm{TV}}(\widetilde{\cW},\cW)\leq N_s\tcO(\ell\nu)$, where $\cW$ denotes the
    joint distribution of $\bigl(w(X^{(1)}),\ldots,w(X^{(N_s)})\bigr)$.
\end{proposition}
\begin{proof}
    Fix the constructed tree throughout the proof. For each $j\in[N_s]$, the procedure
    in \cref{lem:backtracking-sampler} generates a compressed sample
    $\mathbf{k}^{(j)}=(k_g^{(j)})_{g\in\cL}$ in $\tcO(\ell)$ time. Using independent
    randomness, we generate all $N_s$ compressed samples in $\tcO(N_s\ell)$ time. For
    the light items, \cref{lem:batch-weight-sums} computes, in a batch, the original
    weights $w(Y^{(1)}),\ldots,w(Y^{(N_s)})$ of pairwise-independent uniformly random
    subsets $Y^{(1)},\ldots,Y^{(N_s)}\subseteq L$. It also computes
    $H_g^{(j)}=|Y^{(j)}\cap I_g|$ for every $j\in[N_s]$ and $g\in\cL_l$. The total time
    is $\tcO(n+N_s|\cL_l|)=\tcO(n+N_s\ell)$ by \cref{lem:light-leaf-bounds}. By
    \cref{lem:light-repair-time}, the light-item repairs take expected $\tcO(\ell)$ time
    per sample. By \cref{lem:heavy-sampling-time}, the heavy items can be sampled in
    $\tcO(\ell)$ time per sample. Therefore, the total expected running time is
    $\tcO(n+N_s\ell)$.

    Whenever an item is added or removed during the repair, its original weight is added
    to or subtracted from the computed weight, and the original weights of the sampled
    heavy items are added directly. Hence each $\widetilde W^{(j)}$ is the exact
    original weight of the resulting candidate.

    It remains to analyze the joint distribution. Recall that $\cP$ denotes the
    distribution of $\mathbf{k}(X)$ for $X\sim\operatorname{Unif}(\cF)$. Fix a vector
    $\mathbf{k}=(k_g)_{g\in\cL}$ such that $\Pr[\mathbf{k}(X)=\mathbf{k}]>0$. Membership
    in $\cF$ depends only on the leaf subset-size vector, not on which particular items
    are selected within each leaf. Hence, conditional on $\mathbf{k}(X)=\mathbf{k}$, for
    every leaf $g$, the set $X\cap I_g$ is a uniformly random subset of $I_g$ with size
    $k_g$, independently across the leaves. Moreover, $X\cap I_{0}$ is a uniformly
    random subset of $I_{0}$, independent of these choices. For every $g\in\cL_l$,
    \cref{lem:light-repair-time} shows that after the repair, the selected items in
    $I_g$ form a uniformly random subset of $I_g$ with size $k_g$. By
    \cref{lem:heavy-sampling-time}, the same holds for every $g\in\cL_h$. These subsets
    are independent across leaves, and the choices in $I_{0}$ remain uniform and
    independent. Therefore, after fixing $\mathbf{k}$, the resulting candidate has the
    same distribution as $X$ conditional on $\mathbf{k}(X)=\mathbf{k}$.

    Now let $\mathbf K^{(1)},\ldots,\mathbf K^{(N_s)}$ be independent random vectors,
    each distributed according to $\cP$, chosen independently of the batched-sampling,
    repair, and heavy-item randomness. For each $j$, use $\mathbf K^{(j)}$ as the
    requested leaf subset sizes, repair the light leaves, sample the heavy leaves, and
    keep the uniform choices in $I_{0}$. Let $X^{(j)}$ be the resulting candidate. By
    the preceding argument, $X^{(j)}\sim\operatorname{Unif}(\cF)$ for every $j\in[N_s]$.
    For distinct $j,j'\in[N_s]$, the vectors $\mathbf K^{(j)}$ and $\mathbf K^{(j')}$
    are independent by construction, and $Y^{(j)}$ and $Y^{(j')}$ are independent by
    \cref{lem:batch-weight-sums}. We also use independent repair and heavy-item
    randomness for the two samples. Therefore, $X^{(j)}$ and $X^{(j')}$ are independent.
    Thus $X^{(1)},\ldots,X^{(N_s)}$ are pairwise-independent uniformly random candidates
    from $\cF$.

    Finally, for every $j$, the total-variation distance between the distributions of
    the actual compressed sample $\mathbf{k}^{(j)}$ and the ideal compressed sample
    $\mathbf K^{(j)}$ is $\tcO(\ell\nu)$ by \cref{lem:backtracking-sampler}. Couple
    these pairs independently across $j$ and independently of the batched-sampling,
    repair, and heavy-item randomness, so that
    $\Pr[\mathbf{k}^{(j)}\neq\mathbf K^{(j)}]\leq\tcO(\ell\nu)$. Use the same batched
    subsets $Y^{(1)},\ldots,Y^{(N_s)}$ and the same repair and heavy-item randomness in
    the actual and ideal procedures. Whenever $\mathbf{k}^{(j)}=\mathbf K^{(j)}$, the
    resulting candidates agree. By a union bound, the probability that the two candidate
    vectors differ is at most $N_s\tcO(\ell\nu)$. Since taking the weight is
    deterministic, we obtain
    $d_{\mathrm{TV}}(\widetilde{\cW},\cW)\leq N_s\tcO(\ell\nu)$.
\end{proof}

\section[Proof of the main theorem]{Proof of \cref{thm:knapsack-fpras}}
\label{sec:main-proof}

\begin{proof}[Proof of \cref{thm:knapsack-fpras}]
    Compute $\ell\in[2,8n)$ using \cref{lem:popular-weight-class} and
    $\lam\ge0$ using \cref{lem:tilt-computation}. Perform the initial item
    rounding and construct the tree of counting tables using \cref{prop:tree-time}.
    If the tree construction aborts, return $0$.
    The root table defines the candidate family $\cF \subseteq 2^{[n]}$ as described
    in \cref{sec:candidate-family}.
    If the selected root index set $\cH$ is empty, return $0$.
    By \cref{prop:candidate-guarantees}, with probability at least $0.99$,
    we have
    \[
        |\cF\cap\Sol|
        \ge
        \left(1-\frac{\eps}{100}\right)|\Sol|,
        \qquad
        |\cF|
        \le
        C_s\frac{n\kap^2}{\ell}|\Sol|,
    \]
    for a sufficiently large absolute constant $C_s$.
    On this event, the tree construction does not abort, $|I_+|\le2B^2$,
    and the event in \cref{lem:exact-table-mass} holds.
    Condition on this event and fix the resulting preprocessing outcome for
    the sampling analysis below.
    Using \cref{lem:root-count-estimate}, compute $\widetilde N$ such that
    \[
        \left(1-\frac{\eps}{100}\right)|\cF|
        \le
        \widetilde N
        \le
        \left(1+\frac{\eps}{100}\right)|\cF|.
    \]

    Enlarge $C_s$ if necessary, and let $A_0 := C_sn\kap^2/\ell$.
    Let $N_s$ be the smallest power of two satisfying $N_s\ge C_sA_0/\eps^2$.
    Since the empty set is always feasible, $|\Sol|\ge1$.
    Hence, $|\cF|\ge |\cF \cap \Sol| \ge (1 - \eps/100)|\Sol| > 0$.
    Thus, a uniformly random candidate from $\cF$ is feasible with probability
    \[
        p:=
        \frac{|\cF\cap\Sol|}{|\cF|}
        \ge
        \frac{1-\eps/100}{A_0}.
    \]
    Let $X^{(1)},\ldots,X^{(N_s)}$ be the pairwise-independent uniformly random
    candidates from $\cF$ guaranteed by \cref{prop:candidate-sampling}, and
    let $F_j:=\1\{w(X^{(j)})\le T\}$.
    Run the sampling procedure in \cref{prop:candidate-sampling} to generate
    the original weights
    $\widetilde W^{(1)},\ldots,\widetilde W^{(N_s)}$.
    The variables $F_j$ are pairwise-independent Bernoulli random
    variables with mean $p$ and variance $p(1-p)$.
    Hence, the variance of the sample mean is
    $p(1-p)/N_s \leq p/N_s$.
    By Chebyshev's inequality,
    \[
        \Pr\left[
        \left|
        \frac{1}{N_s}
        \sum_{j=1}^{N_s}F_j
        -p
        \right|
        >
        \frac{\eps}{10}p
        \right]
        \le
        \frac{p/N_s}{(\eps p/10)^2}
        =
        \frac{100}{N_s\eps^2p}
        \le
        \frac{100}{C_s(1-\eps/100)}
        \le
        \frac{1}{1000},
    \]
    where we use $N_s\ge C_sA_0/\eps^2$, $\eps<1$, and a sufficiently large $C_s$.
    Let $E$ be the event that $|(1/N_s)\sum_{j=1}^{N_s}F_j-p|\le\eps p/10$.

    By \cref{prop:candidate-sampling}, the weight samples
    $\widetilde W^{(1)},\ldots,\widetilde W^{(N_s)}$ can be coupled with
    $w(X^{(1)}),\ldots,w(X^{(N_s)})$
    so that $\widetilde W^{(j)}=w(X^{(j)})$ for every $j$ except with probability at
    most
    $N_s\,\tcO(\ell\nu)\le10^{-3}$,
    where the inequality follows from our choice of $\nu$ in
    \cref{app:numerical-parameters}.
    Define
    \[
        \widetilde F_j:=\1\{\widetilde W^{(j)}\le T\},
        \qquad
        \widetilde p
        :=
        \frac{1}{N_s}
        \sum_{j=1}^{N_s}\widetilde F_j.
    \]
    Observe that on the coupling event, we have $\widetilde F_j=F_j$ for every $j \in [N_s]$.
    Hence, when both the coupling event and the event $E$ occur, we have
    \[
        1-\frac{\eps}{10}
        \le
        \frac{\widetilde p}{p}
        \le
        1+\frac{\eps}{10}.
    \]
    Also, by the guarantees of $\widetilde N$ and $\cF$, we have
    \[
        1-\frac{\eps}{100}
        \le
        \frac{\widetilde N}{|\cF|}
        \le
        1+\frac{\eps}{100},
        \qquad
        \text{and}
        \qquad
        1-\frac{\eps}{100}
        \le
        \frac{|\cF \cap \Sol|}{|\Sol|}
        \le
        1.
    \]
    Define $\widetilde F:=\widetilde N\widetilde p$.
    Since $|\cF|p=|\cF \cap \Sol|$ and $\eps < 1$, we have
    \[
        1-\eps
        \le
        \left(1-\frac{\eps}{100}\right)^2
        \left(1-\frac{\eps}{10}\right)
        \le
        \frac{\widetilde F}{|\Sol|}
        =
        \frac{\widetilde N}{|\cF|}
        \frac{\widetilde p}{p}
        \frac{|\cF \cap \Sol|}{|\Sol|}
        \le
        \left(1+\frac{\eps}{100}\right)
        \left(1+\frac{\eps}{10}\right)
        \le
        1+\eps.
    \]
    This gives the desired approximation guarantee
    \[
        (1-\eps)|\Sol|
        \le
        \widetilde F
        \le
        (1+\eps)|\Sol|.
    \]

    For the total running time, computing $\ell$ and $\lam$ takes $\tcO(n)$ time
    by \cref{lem:popular-weight-class,lem:tilt-computation}.
    Computing the initial item rounding takes $\tcO(n)$ time.
    Constructing the tree of counting tables and computing $\widetilde N$ takes
    $\tcO(n+\ell)$ time by
    \cref{prop:tree-time,lem:root-count-estimate}.
    The sampling procedure in \cref{prop:candidate-sampling} and feasibility testing
    take expected time $\tcO(n+N_s\ell)$\footnote{We stop the algorithm and return
        $0$ if its running time exceeds a sufficiently large constant times the
        $\tcO(n+N_s\ell)$ bound.
        Conditioned on the event in \cref{prop:candidate-guarantees}, this occurs with
        additional probability at most $0.001$ by Markov's inequality.}.
    Since $N_s = \tcO(A_0/\eps^2) = \tcO(n/(\ell\eps^2))$
    and $\ell\in[2,8n)$, the total running time with this cutoff is bounded by
    \[
        \tcO(n+\ell+N_s\ell)
        =
        \tcO\left(
        n+\ell+\frac{n}{\eps^2}
        \right)
        =
        \tcO(n/\eps^2).
    \]

    Finally, the event in \cref{prop:candidate-guarantees} fails with probability at
    most $0.01$.
    Conditioned on that event holding, failure of $E$ and failure of the coupling
    each have probability at most $0.001$.
    Hence, by the union bound, the total failure probability is at most
    $0.02<1/3$,
    which proves \cref{thm:knapsack-fpras}.
\end{proof}

\appendix
\section{Proof of Corollary~\ref{cor:mixed-concentration}}
\label{app:mixed-rounding}

\begin{proof}
    By \cref{thm:bernstein}, we have
    $\E e^{\theta Y}\le e^{C\theta^2V}$ whenever
    $|\theta|R\le c_0$, for absolute constants $C,c_0>0$.
    Conditioning on $Y$ and using the conditional MGF bound gives
    \[
        \E e^{\theta(Y+D)}
        \le\exp\!\left(C\theta^2V+\frac{\theta^2\sigma^2}{2}\right)
        \le e^{C'\theta^2(V+\sigma^2)}
    \]
    for $|\theta|R\le c_0$, where $C'>0$ is an absolute constant.
    For $t>0$ and $0<\theta\le c_0/R$, Markov's inequality gives
    \[
        \Pr[Y+D\ge t]
        \le\exp\!\left(-\theta t+C'\theta^2(V+\sigma^2)\right).
    \]
    If $V+\sigma^2=0$, both $Y$ and $D$ vanish almost surely, so the claim is immediate.
    Otherwise, choose
    \[
        \theta=\min\left\{\frac{t}{2C'(V+\sigma^2)},\frac{c_0}{2R}\right\}.
    \]
    If the first term attains the minimum, the exponent is
    $-t^2/(4C'(V+\sigma^2))$; otherwise, it is at most $-c_0t/(4R)$.
    Both cases give the bound $\exp(-ct^2/(V+\sigma^2+Rt))$
    for an absolute constant $c>0$.
    Applying the same argument to $-(Y+D)$ and adding the two tail probabilities
    proves \cref{cor:mixed-concentration}.
\end{proof}

\section{Numerical implementation}
\label{app:numerics}

\subsection{Proof of Lemma~\ref{lem:tilt-computation}}
\label{app:tilt-derivative}
For the derivative evaluations in \cref{lem:tilt-computation}, recall
$v_i=w_i/T$ and $Y=8\ell\kap$ from its proof.
Before the binary search, compute approximations $\widetilde v_i\in[0,1]$
satisfying $|v_i-\widetilde v_i|\le 1/(1024n(Y+1)^2)$.
Computing these approximations takes $\tcO(n)$ time.

For $0\le y\le Y$ and $0\le v\le1$, let
$g_y(v):=v/(1+e^{yv})$. Direct differentiation gives
$|g_y'(v)|\le 1+y/4\le Y+1$.
Hence, replacing $v_i$ by $\widetilde v_i$ in \cref{eq:tilt-derivative}
changes the derivative by at most
\[
    \sum_i|g_y(v_i)-g_y(\widetilde v_i)|
    \le n(Y+1)\cdot\frac{1}{1024n(Y+1)^2}
    =\frac{1}{1024(Y+1)}.
\]
At each binary search midpoint, evaluate $(1+e^{y\widetilde v_i})^{-1}$
to absolute error at most $1/(256n(Y+1))$.
Multiply the resulting probabilities by $\widetilde v_i$, rounding each
product to absolute error at most $1/(256n(Y+1))$ using a common
rounding spacing, and sum exactly. These numerical operations add at most
$1/(128(Y+1))$ error.
Together with the ratio error, the derivative estimate therefore has
absolute error less than $1/(32(Y+1))$, as required by the binary search.

All arguments have magnitude at most $Y=\poly(n/\eps)$, and every inverse
tolerance above is polynomial in $n/\eps$. Thus each derivative evaluation
uses $\cO(\kap)$ bits of numerical precision and costs $\tcO(n)$ time.
The ratio approximations are used only for numerical evaluation;
all guarantees remain statements about the original weights.

\subsection{Common numerical setup}
\label{app:numerical-parameters}

\paragraph{Numerical parameters.}
We now fix the numerical tolerances that were kept symbolic in the main
text. Choose a sufficiently large constant $C_M$ and set
\[
    M_0:=\left(\frac{n}{\eps}\right)^{C_M},
\]
so that, by \cref{prop:tree-size}, $M_0$ bounds the total number of nodes,
computed table entries, and convolution-array entries. Set
\begin{equation}
    \label{eq:numerical-tolerances}
    \nu:=\left(\frac{\eps}{n}\right)^{C_\nu},
    \qquad
    \psi:=\frac{\zeta\nu}{10^4M_0},
    \qquad
    \eta:=\min\left\{\psi,\frac{1}{nB^4\kap^4}\right\},
\end{equation}
where $C_\nu$ is a sufficiently large constant to satisfy every inverse-polynomial
accuracy requirement in the main text, including $\nu\le\eps/1000$ and
the total-variation budget for all sampled candidates.

\begin{lemma}
    \label[lemma]{lem:numerical-precision}
    The parameters in \cref{eq:numerical-tolerances} satisfy
    $\psi\le\zeta/4$, $\eta\le\psi$, and
    \[
        M_0\frac{4\psi}{\zeta}
        <\frac{\nu}{20}<\frac14.
    \]
    Moreover,
    \[
        \log(1/\zeta)+\log(1/\nu)+\log(1/\psi)
        +\log(1/\eta)+\log M_0
        =\cO(\kap).
    \]
    Hence all numerical tolerances used in the construction require only
    $\cO(\kap)$ bits of precision.
\end{lemma}

\begin{proof}
    The inequalities follow directly from the definitions. Since
    $\zeta^{-1},\nu^{-1},M_0,B,\kap$ are polynomially bounded in $n/\eps$,
    so are $\psi^{-1}$ and $\eta^{-1}$. Hence every displayed logarithm is
    $\cO(\log(n/\eps))=\cO(\kap)$.
\end{proof}

\paragraph{Short integer coordinates and rounding exponents.}
All represented weights are integer multiples of $\tau=T/B^2$.
Since every ratio between an input and output spacing is a power of two,
the rounding map in \cref{eq:random-shift-rounding} can be stored and its
preimages computed exactly using $\cO(\kap)$-bit integer coordinates.

Write $y=\lam T$. Since $y$ and $a_i/\tau$ have $\cO(\kap)$ bits, so do
the item exponents $\lam a_i=y(a_i/\tau)/B^2$ used in the shared
preprocessing in \cref{sec:table-preprocessing}.
For a rounding correction from $s'k$ to $sj$ under
\cref{eq:random-shift-rounding}, write $sj-s'k=d\tau$,
where $|d|\le s/\tau\le B$.
Then $-\lam(sj-s'k)=-yd/B^2$ is also an $\cO(\kap)$-bit number, with absolute value
at most $\lam S<1/10$.
Using the polynomial bounds assumed in \cref{lem:table-rounding}, the grouped sums
can therefore be evaluated to additive error $\psi$ using
$\cO(\kap)$-bit arithmetic.

\subsection{Proof of Lemmas~\ref{lem:tilt-preprocessing}
    and~\ref{lem:binomial-evaluation}}
\label{app:bernoulli-evaluation}

\begin{proof}
    Write $x_i=\lam a_i$ and $\ell_i=\ln(1+e^{-x_i})$.
    Precompute nonnegative approximations to $p_i^a=(1+e^{x_i})^{-1}$, $\ell_i$,
    and $\ln(j!)$ for $0\le j\le n$, each to additive error $\eta/(100n)$,
    using prefix sums of logarithms for the factorials.
    Since $\ln Z_a=\sum_i\ell_i$, summing the approximations to $\ell_i$ gives
    an approximation to $\ln Z_a$ with additive error at most $\eta/100$.
    For a query $(i,M,k)$, we have
    \[
        \ln\!\left(\binom Mk (p_i^a)^k(1-p_i^a)^{M-k}\right)
        =\ln(M!)-\ln(k!)-\ln((M-k)!)-kx_i-M\ell_i.
    \]
    Evaluating its exponential to additive error $\eta/10$ and rounding
    to spacing at most $\eta/10$ gives a nonnegative approximation with
    total additive error at most $\eta$.
    The preprocessing takes $n\poly(\kap)$ time, and each query takes
    $\poly(\kap)$ time, using $\cO(\kap)$-bit arithmetic; see
    \cref{app:numerical-parameters}.
\end{proof}

\subsection{Proof of Lemma~\ref{lem:window-center-queries}}
\label{app:window-centers}

\begin{proof}
    Store two prefix arrays indexed by integers $t$ from $\min U_m$ to
    $\max U_m+1$:
    \[
        P(t):=\sum_{\substack{i\in I_m\\v_i<t}}\widetilde p_i^a,
        \qquad
        R(t):=\sum_{\substack{i\in I_m\\v_i<t}}v_i\widetilde p_i^a.
    \]
    Grouping items by their indices and taking prefix sums costs
    $\tcO(|I_m|+|U_m|)$ time. For a query interval $[b,b+d)\subseteq U_m$, return
    \[
        \widetilde{k}(b,d)=P(b+d)-P(b),\qquad
        \widetilde{\sigma}(b,d)=R(b+d)-R(b)-b\widetilde{k}(b,d).
    \]
    These are the desired sums with $p_i^a$ replaced by $\widetilde p_i^a$.
    Since $|\widetilde p_i^a-p_i^a|\le\eta$ and $0\le v_i-b<d$ for items in
    the query interval, the errors are at most $|I_m|\eta$ and $d|I_m|\eta$,
    respectively.
    All probabilities are stored with a common rounding spacing, so we compute
    the prefix sums and query formulas exactly using $\cO(\kap)$-bit arithmetic.
    Each query takes $\poly(\kap)$ time.
\end{proof}

\subsection{Proof of Lemma~\ref{lem:window-approximation}}
\label{app:window-endpoints}

\paragraph{Window centers.}
By \cref{lem:tilt-preprocessing}, for every item $i$ we have
$|\widetilde p_i^a-p_i^a|\le\eta$.
For a leaf $g$, we use $\widetilde{k}_g:=|I_g|\widetilde p_g$.
For a fine-stage node $u$ covering an index interval $[b,b+d)\subseteq U_m$,
the procedure in \cref{lem:window-center-queries} computes
$\widetilde{k}_u$ and $\widetilde{\sigma}_u$ satisfying
\[
    \widetilde{k}_u=\sum_{i\in I_u}\widetilde p_i^a,
    \qquad
    \widetilde{\sigma}_u=\sum_{i\in I_u}(v_i-b)\widetilde p_i^a.
\]

\begin{proof}
    We first bound the errors in the window centers.
    For every leaf or fine-stage node $u$,
    \[
        |\widetilde{k}_u-\bar k_u|
        \le\sum_{i\in I_u}|\widetilde p_i^a-p_i^a|
        \le n\eta.
    \]
    For a fine-stage node covering $[b,b+d)$, since
    $0\le v_i-b<d$,
    \[
        |\widetilde{\sigma}_u-\bar\sigma_u|
        \le\sum_{i\in I_u}(v_i-b)|\widetilde p_i^a-p_i^a|
        \le dn\eta.
    \]
    We next bound the effect of the error in $\bar k_u$ on the square-root term.
    For $x,y\ge0$,
    \[
        \left|\sqrt{(x+1)\kap}-\sqrt{(y+1)\kap}\right|
        =\sqrt{\kap}\,\frac{|x-y|}{\sqrt{x+1}+\sqrt{y+1}}
        \le\frac{\sqrt{\kap}}{2}|x-y|.
    \]
    Therefore, if
    $\widetilde\gamma_u:=C_B^2(\sqrt{(\widetilde{k}_u+1)\kap}+\kap)$, then
    $|\widetilde\gamma_u-\gamma_u|\le(C_B^2\sqrt{\kap}/2)n\eta$.

    For a leaf, replacing the ideal endpoints $\bar k_g\pm\gamma_g$ by
    $\widetilde{k}_g\pm\widetilde\gamma_g$ changes either endpoint by at most
    $n\eta(1+C_B^2\sqrt{\kap}/2)$.
    For a fine-stage node, the subset-size endpoints obey the same bound.
    The residual endpoints are $\bar\sigma_u\pm d\gamma_u$, so their change is
    at most
    $dn\eta+d(C_B^2\sqrt{\kap}/2)n\eta
    =dn\eta(1+C_B^2\sqrt{\kap}/2)$.
    By \cref{fact:class-index-range}, every fine-stage index interval has
    $d\le|U_m|=\cO(B)$.
    Thus every fine-stage endpoint error caused by the approximate
    probabilities is at most
    $\cO(Bn\eta(1+C_B^2\sqrt{\kap}))$.
    By \cref{eq:numerical-tolerances,eq:rounding-resolution}, we have
    $\eta\le1/(nB^4\kap^4)$ and $B\ge\ell\kap^{C_B}$, so all endpoint errors
    above are smaller than $1/16$.

    It remains to evaluate the square-root terms numerically.
    We compute each value $\sqrt{(\widetilde{k}_u+1)\kap}$ to additive error
    at most $1/(B^2\kap)$.
    Since $d=\cO(B)$, each square-root term is multiplied by at most
    $\cO(C_B^2B)$ in an endpoint. Thus its numerical error contributes only
    a constant amount to each endpoint.

    We expand each computed interval by a sufficiently large fixed constant
    in both directions, then round its lower endpoint downward and its upper
    endpoint upward.
    The resulting window contains the ideal window and differs from it by
    only a constant number of integer indices in each coordinate.
    Computing each window takes $\poly(\kap)$ time using
    $\cO(\kap)$-bit arithmetic.
\end{proof}

\subsection{Proof of Lemma~\ref{lem:root-count-estimate}}
\label{app:root-count}

\begin{proof}
    Assume $\cH\ne\varnothing$, as the empty case is handled in the main proof.
    Let $D$ and $\widehat D$ be the shifted positive sums in
    \cref{eq:root-count-sums}, using the exact and computed root entries,
    respectively.
    As in the main proof, $D\ge\zeta$ and
    $\widehat D/D\in[e^{-\nu},e^\nu]$.
    All multipliers belong to $(0,1]$, and the computed root table has total
    mass at most $2P_0$, where $P_0$ is the polynomial mass bound from
    \cref{lem:exact-table-mass}.
    Evaluate each multiplier and round each product using a common spacing to
    absolute error at most $\eps\zeta/[4000(|\cH|+1)(P_0+1)]$, then sum exactly.
    The result $\widetilde D$ satisfies
    $|\widetilde D-\widehat D|\le\eps\zeta/1000$.

    For $r^*=\max_{z\in\cH}r(z)$, compute $\lam r^*$ exactly from
    $\lam=y^*/T$ and $r^*\in\tau\bZ$, where $\tau=T/B^2$.
    The shared approximation $\widetilde L_a$ from \cref{lem:tilt-preprocessing} gives
    $\ln Z_a+\lam r^*$ to absolute error at most $\eta$.
    Since $\eta\le\eps/4000$ by \cref{eq:numerical-tolerances}, exponentiating
    to relative error $\eps/4000$ gives an approximation to $Z_a e^{\lam r^*}$
    with relative error at most $\eps/1000$.
    Combining it with $\widetilde D$, using $D\ge\zeta$ and
    $\nu\le\eps/1000$, gives the claimed relative error $\eps/100$.

    The shifted exponents have magnitude at most
    $\lam(T+\Delta)=\cO(n\kap)$ by \cref{lem:tilt-computation} and
    \cref{eq:rounding-scale-bounds}; the normalizer exponent is also polynomially
    bounded since $\ln Z_a\le n\ln2$.
    All inputs and inverse tolerances are polynomially bounded, so the
    arithmetic uses $\cO(\kap)$ bits, including guard bits.
    The normalizer preprocessing costs $\tcO(n)$, and the positive sum costs
    $\tcO(|\cH|)$.
\end{proof}

\bibliographystyle{alphaurl}
\bibliography{ref.bib}
\end{document}